\documentclass[11pt]{article}

\usepackage{setspace}
\usepackage[margin=1.25in]{geometry}

\usepackage[english]{babel}

\usepackage{amsmath}
\usepackage{amsfonts}
\usepackage{amssymb}
\usepackage{amsthm}
\usepackage{graphicx}
\usepackage{tikz-cd}
\usepackage{mathrsfs}
\usepackage{xfrac}
\usepackage{url}
\usepackage{color}
\usepackage[colorlinks=true, citecolor=blue]{hyperref}
\usepackage{enumitem}
\usepackage[usestackEOL]{stackengine}
\usepackage{accents}
\usepackage{bbm}
\usepackage{authblk}

\numberwithin{equation}{section}
\def\a{\alpha}   
\def\b{\beta}   

\def\be{\begin{equation}}
\def\ee{\end{equation}}
\def\ba#1\ea{\begin{align}#1\end{align}}
\def\no{\nonumber\\ }
\def\ra{\rangle}
\def\la{\langle}
\def\lla{\langle\!\langle}
\def\rra{\rangle\!\rangle}

\def\pu{\partial_u}

\def\ang{\hat r}

\def\veps{\varepsilon}
\def\epsF{\eps_{\!\wh\scri_+}}
\def\mc{\varphi}
\def\gc{\zeta}
\def\dom{\textrm{Dom}}
\def\ran{\textrm{Ran}}
\def\bfpartial{\boldsymbol{\partial}}
\def\bPsi{\mathbf{\Psi}}
\def\Exp{\textrm{Exp}}

\newcommand{\ca}[1]{\mathcal{#1}}
\newcommand{\bb}[1]{\mathbb{#1}}
\newcommand{\fr}[1]{\mathfrak{#1}}
\newcommand{\scr}[1]{\mathscr{#1}}

\newcommand{\wt}[1]{\widetilde{#1}}

\newcommand{\wh}[1]{\widehat{#1}}
\newcommand{\ol}[1]{\overline{#1}}
\newcommand{\un}[1]{\underline{#1}}

\newcommand{\temph}[1]{\text{\emph{#1}}}

\newtheorem{definition}{Definition}
\newtheorem{theorem}{Theorem}
\newtheorem{lemma}{Lemma}

\newtheorem{assumption}{Assumption}

\graphicspath{{Figures/}}

\newcommand{\barray}{\begin{array}}
\newcommand{\earray}{\end{array}}
\newcommand{\bea}{\begin{eqnarray}}
\newcommand{\eea}{\end{eqnarray}}

\newcommand{\bit}{\begin{itemize}}
\newcommand{\eit}{\end{itemize}}
\newcommand{\bd}{\begin{description}}
\newcommand{\ed}{\end{description}}

\newcommand{\re}{\mathrm{Re}}
\newcommand{\im}{\mathrm{Im}}

\def\la{\langle}
\def\ra{\rangle}

\def\w{\wedge}

\newcommand{\sgn}{\mathrm{sgn}}
\newcommand{\tr}{{\rm Tr}}

\renewcommand{\a}{\alpha} 
\renewcommand{\b}{\beta} 
  
\renewcommand{\d}{\delta}  
\newcommand{\eps}{\epsilon}

  \renewcommand{\l}{\lambda}
       \let\r=\rho \let\om=\omega
 \newcommand{\s}{\sigma}  
     
\let\G=\Gamma    \let\L=\Lambda 
 \let\Om=\Omega

\newcommand{\norm}[1]{|\!|#1|\!|}

\usepackage{slashed}

\usepackage{pgf}
\makeatletter
\newcommand*{\pgfunderleftarrow}{%
  \@ifstar
    {\let\ifpgf@depth\iftrue\mathpalette\@pgfunderleftarrow}
    {\let\ifpgf@depth\iffalse\mathpalette\@pgfunderleftarrow}%
}
\newcommand*{\@pgfunderleftarrow}[2]{%
  #2%
  \edef\pgf@math@fam{\the\fam}%
  \pgfpicture
    \pgfsetbaseline{0pt}
    \pgf@relevantforpicturesizefalse      
    \pgfsetroundcap                       
    \pgfsetarrowsend{to}
    \pgfutil@tempdima=0.28pt%
    \advance\pgfutil@tempdima by.8\pgflinewidth%
    \pgfutil@tempdima-4\pgfutil@tempdima
    \sbox\pgfutil@tempboxa{$\m@th\fam\pgf@math@fam#1#2$}%
    \advance\pgfutil@tempdima-\dp\pgfutil@tempboxa
    \pgfutil@tempdimb\wd\pgfutil@tempboxa
    \pgfpathmoveto{\pgfqpoint{0pt}{\pgfutil@tempdima}}%
    \pgfpathlineto{\pgfqpoint{-\pgfutil@tempdimb}{\pgfutil@tempdima}}%
    \pgfusepath{stroke}
    \ifpgf@depth
      \pgf@relevantforpicturesizetrue
      \pgfpathmoveto{\pgfqpoint{0pt}{-\pgfutil@tempdimb}}%
      \pgfusepath{use as bounding box}%
    \fi
  \endpgfpicture
}
\makeatother

\usepackage{manfnt}
\reversemarginpar

\DeclareFontFamily{U}{matha}{\hyphenchar\font45}
\DeclareFontShape{U}{matha}{m}{n}{
      <5> <6> <7> <8> <9> <10> gen * matha
      <10.95> matha10 <12> <14.4> <17.28> <20.74> <24.88> matha12
      }{}
\DeclareSymbolFont{matha}{U}{matha}{m}{n}
\DeclareMathSymbol{\oright}       {2}{matha}{"69}

\usepackage{pifont}

\usepackage{mathrsfs}
\newcommand{\scri}{{\mathscr{I}}} 
\newcommand*{\scrip}{\ensuremath{\mathscr{I}^{+}}} 

\title{{\huge Quantization of gravitational modes at null infinity}\\{\LARGE\makebox[\textwidth][c]{Part I: A regular representation with non-superselected memory}}
\vspace{5mm}
}
\date{December 18, 2026}
\author[1]{Rodrigo Andrade e Silva\thanks{randradeesilva@perimeterinstitute.ca}}
\affil[1]{\it \small Perimeter Institute for Theoretical Physics, Waterloo, ON, Canada}

\begin{document}
\begin{titlepage}
\maketitle
\thispagestyle{empty}

\begin{abstract}
We address the \emph{quantum gravitational memory problem}, understood as the question of whether it is possible to construct a quantum theory of radiative gravitational modes at null infinity, on a separable Hilbert space, in which memory is not superselected. Conventional approaches to quantizing the Ashtekar-Streubel phase space have led to memory superselection, despite ordinary classical processes generically producing memory effects. Adopting a group-theoretic approach to quantization, we construct a quantum theory in which \emph{memory is not superselected}. The Hilbert space is separable and carries a strongly continuous, irreducible, unitary representation of the Weyl algebra associated with proper \emph{shear-news functions}. Crucially, these include \emph{Goldstone probes}, i.e., proper observables that do not commute with memory. We prove that no regular state on this Weyl algebra can be invariant under global time translations. Our construction employs a particular class of Goldstone probes to split the algebra of linear observables into two commuting sectors: a \emph{neutral sector}, parametrized by functions that vanish in the far past and far future, and an \emph{endpoint sector}, spanned by memory observables and the selected Goldstone probes. We show that all such splittings yield unitarily equivalent representations if and only if the memory covariance operator in the Fock vacuum is trace-class. In this case, the Hilbert space admits an intuitive realization in terms of wavefunctions over the space of square-integrable memory configurations, taking values in a conventional Fock space for the neutral sector.
\end{abstract}

\end{titlepage}

\tableofcontents
\newpage

\section{Introduction}
\label{SecIntro}

An important step towards a quantum description of gravitational scattering
is to understand the radiative degrees of freedom at null infinity and their
asymptotic quantum state space \cite{Ashtekar:1981sf,Ashtekar84book}. By the \emph{quantum gravitational memory problem} we refer to the question of whether it is possible to construct a separable Hilbert space for these degrees of freedom
in which memory is a well-defined quantum observable that is not superselected. 
In asymptotically flat spacetimes, the radiative gravitational modes are described by asymptotic \emph{shears} at null infinity, which are assumed to approach well-defined limits in the far past and far future (i.e., as the retarded time goes to minus or plus infinity). But those limits need not coincide: their difference is directly related to the \emph{gravitational memory} \cite{Strominger:2014pwa}.
Standard attempts to quantize the radiative phase space have
led to memory superselection, identified as a source of infrared divergences in
constructions of the S-matrix \cite{Ashtekar:2018lor,Prabhu:2022zcr}.
In this paper we will show that it is actually possible to construct a quantum theory of radiative gravitational degrees of freedom in which memory is \emph{not superselected}.

Classically, the gravitational memory is intimately related to the \emph{displacement memory effect} \cite{Zeldovich:1974gvh,Braginsky:1985vlg,Christodoulou:1991cr},
whereby a gravitational wave passing through an arrangement of freely falling test particles, initially at rest relative to one another in the far region of spacetime, can leave a lasting imprint on their spatial configuration. That is, while the particles may undergo complicated relative motions during the passage of the wave, their relative velocities eventually return to zero (to leading order in $1/r$), but their final separations need not coincide with their initial ones \cite{Hollands:2016oma,Satishchandran:2019pyc}.
Standard dynamical processes emitting gravitational waves with finite energy, such as compact-object mergers or scattering, generically produce memory effects \cite{Favata2009,Favata2011}. In this respect, the gravitational memory is quite different from other quantities for which superselection may be physically justifiable, such as the total electric charge in electrodynamics. While no localized physical process can change the total electric charge of the universe \cite{StrocchiWightman1974}, different possible outcomes of local dynamical processes in the bulk may produce gravitational radiation with different memories at null infinity. Since such processes are ultimately quantum mechanical, it seems natural to demand that the quantum theory of the radiative modes be capable of accommodating genuine superpositions of different memory configurations, in the sense that their relative phases could, in principle, be probed by gravitational observables.

Whether such superpositions have physical significance depends crucially on the algebra of observables chosen for quantization \cite{WickWightmanWigner1952,Giulini2009}.
The gravitational modes at null infinity, $\scri$, are described by the Ashtekar-Streubel phase space \cite{Ashtekar:1981hw,Ashtekar:1981bq}. The degrees of freedom are encoded in the asymptotic shear, $\sigma_{ab}$, which is a symmetric, spatial and traceless tensor at $\scri$. The symplectic form is given by 
\be
\Om
= - \frac{1}{16\pi}
\int_\scri\!\eps_\scri\,
\d\s_{ab}\curlywedge \d N^{ab}\,,
\ee
where the \emph{news} is defined by $N_{ab} = 2\pu\sigma_{ab}$, with $u$ being the affine time parameter, and $\eps_\scri$ is the volume element on $\scri$. The boundary conditions are that the news vanishes as $u\to \pm\infty$, while the shear approaches purely electric limits \cite{silva2026algebra}. 
Our quantization philosophy, following Isham~\cite{Isham1984,Isham1989}, is that one should take a transitive group of symplectomorphisms on the phase space and construct the quantum theory based on a regular, irreducible, unitary, projective representation of this group. 
Similarly, one can take a complete subalgebra of classical observables as the basis for quantization, provided that this algebra exponentiates to a transitive group of symplectomorphisms. Selecting suitable observables is particularly delicate in infinite-dimensional phase spaces, since not all (smooth) functions have well-defined Poisson brackets. The reason is that the symplectic form is typically only \emph{weakly} non-degenerate, implying that not all smooth functions can be associated with a symplectic flow on the phase space. Those functions which admit smooth Hamiltonian vector fields are called \emph{proper observables}, and it is only on the set of proper observables that the symplectic form induces a Poisson-algebraic structure \cite{NeebSahlmannThiemann2014}. 
Consequently, they play a fundamental role in quantization.

In \cite{silva2026algebra}, we
characterized the full algebra of proper gravitational observables on the Ashtekar-Streubel phase space, and identified a number of reasons why conventional quantization attempts inevitably leave memory superselected. 
A key result is that \emph{shear-news functions}, 
\be\label{shearnewsintro}
\G_{\lambda, \a} := \int_\scri\!\eps_\scri \left( \lambda^{ab}\sigma_{ab} + \alpha^{ab} N_{ab} \right) \,,
\ee
defined with smearings $\lambda^{ab}$ and $\a^{ab}$ taken from the spaces of news and shears, respectively, are proper observables if and only if the smearings satisfy the \emph{dual constraint},
\be\label{dualconstraintintro}
-\frac{1}{2} \int_{-\infty}^{+\infty}\!du\, \lambda^{ab} = \a^{ab}_+ - \a^{ab}_- \,,
\ee
where $\a^{ab}_\pm := \lim_{u\to\pm\infty}\a^{ab}$.
In particular, smearings of the news with $u$-independent, purely electric $\a_{ab}$ satisfy the dual constraint and provide proper observables measuring the gravitational memory.
Crucially, we also showed that the so-called ``Goldstone mode'', usually identified with one of the limiting endpoint values of the shear (or their average), and
conjectured to be the
canonical partner of memory \cite{He:2014laa,AlessioArzano2019,Campiglia:2021bap}, is not a proper observable. Being outside the algebra of proper observables, this raises the question of whether the memory turns out to be central. If that were the case, memory superselection would be unavoidable: memory would be proportional to the identity in any irreducible (complex) representation of the algebra.
Nevertheless, we found that there is an infinite
family of \emph{Goldstone probes}, constructed from integrals of shear and news
over null infinity, that do not commute with the memory. 
In particular, a proper shear-news function is a Goldstone probe\footnote{A structurally similar variable was
introduced in electromagnetism in
\cite{FlanaganShehzad2023},
as part of a choice of phase-space coordinates that
symplectically separates ``hard modes'' from a
memory-conjugate pair.
(See also \cite{ChenMyersRaclariu2025,AraujoRegadoEtAl2025}
for related discussions.)
A similar analysis was carried out for gravity
on finite null hypersurfaces in
\cite{Chandrasekaran:2023vzb}.
I have become aware that Eanna Flanagan, Laurent
Freidel and Eirini Telali are currently working on
a quantization of the Ashtekar-Streubel phase space,
in the context of electromagnetism. Their paper, which may have
some overlap with the present one, is expected to
appear on \emph{arXiv} soon.}
if and only if
\be\label{Gconditionintro}
\a^{ab}_+ \ne \a^{ab}_- \,.
\ee
Memory is therefore not central
in the observable algebra and need not be superselected on purely algebraic
grounds.

Conventional approaches to quantization (see, e.g., \cite{Ashtekar84book,Ashtekar:2018lor,Prabhu:2024zwl}) have largely excluded those Goldstone probes.
In particular, any quantization based on an algebra generated by proper bulk smearings of either the shear \emph{or} the news alone necessarily excludes them, thereby leaving memory superselected whenever it can be realized as a quantum observable \cite{silva2026algebra}.
In fact, according to condition \eqref{Gconditionintro}, a Goldstone probe must have $\lambda^{ab} \ne 0$, in view of the dual constraint \eqref{dualconstraintintro}, so they cannot be constructed by smearings over $\scri$ of the shear alone, nor by smearings of the news alone.
An alternative approach attempts to apply the standard Fock quantization, based on splitting the fields into their positive and negative frequency components, but it leads to a similar predicament. 
The difficulty arises from the infrared singularities in the Fourier transform of functions with unequal endpoint limits.
Indeed, consider the shear-news functions $\G_\a := \G_{-2\pu\a,\a}$, which provide a complete parametrization of linear observables on the (reduced) phase space, with $\a^{ab}$ allowed to have non-vanishing endpoint limits.
A formal application of this prescription would assign to the 1-particle states, $|\a\ra := \G_\a|\Om\ra$, a squared norm of the form
\be
\la\a|\a\ra \sim \int_0^\infty\frac{dk}{k} \int_S \eps_S\, \big| \wh{\pu\a}{}^{ab}(k) \big|^2  \,,
\ee
where $\eps_S$ is the volume element on the unit sphere and the ``hat'' indicates the Fourier transform.
This norm has an infrared logarithmic divergence when $\wh{\pu\a}{}^{ab}(0) \ne 0$, which occurs precisely when $\a^{ab}_+ \ne \a^{ab}_-$ \cite{Ashtekar:2014zsa}. 
One is therefore forced to restrict the space of functions by imposing $\a^{ab}_+ = \a^{ab}_-$, again removing the very observables required to avoid memory superselection.
In fact, as we will show, the difficulty with the conventional Fock construction reflects a more general obstruction: the Weyl algebra associated with the shear-news functions admits no regular state invariant under global time translations.
Along a different line, several works have sought to incorporate memory into the quantum theory by treating the conventional Goldstone mode as an observable canonically conjugate to memory and postulating the corresponding quantum commutation relations.\footnote{See, e.g., \cite{BekaertDonnayHerfray2025}, where the Goldstone mode is defined in terms of the average of the two endpoint shears. For the action of the shear zero-mode on states labeled by soft charges, see \cite{Laddha:2020kvp} and, in an extended phase space, \cite{Campiglia:2021bap}. Related treatments of the Goldstone mode in the celestial literature include \cite{Donnay:2018neh,Himwich:2020rro,Freidel:2022skz}.} In this case the issue is not that memory is central. Rather, since the conventional Goldstone mode is not a proper observable, the proposed commutation relations cannot be justified by the Poisson algebra induced by the Ashtekar–Streubel symplectic form. For a different objection to the introduction of a Goldstone operator, based on the representation theory of the BMS group, see \cite{Donnay:2026urd}.

The memory problem is also manifest in the quantum description of scattering processes. 
In particular, it arises in attempts to construct an infrared-finite $S$-matrix. 
The ``in'' Hilbert space may be taken to describe the possible states of asymptotic fields at past null infinity $\scri^-$ (and typically also at past timelike infinity, $i^-$), while the ``out'' Hilbert space would similarly describe the possible states of fields at future null infinity $\scri^+$ (and future timelike infinity, $i^+$). The $S$-matrix is then, presumably, the unitary map relating these two descriptions, $S: \ca H_\text{in} \to \ca H_\text{out}$ \cite{Prabhu:2022zcr,Strominger:2013jfa}. 
Since the gravitational field would propagate through the bulk spacetime and interact with quantum fields (including itself) along the way, scattering should be capable of producing outgoing superpositions of different memories. 
Attempting to construct the $S$-matrix in the conventional Fock framework, with superselected memory, reveals the problem concretely: infrared divergences ensue \cite{Ashtekar:2018lor,Weinberg:1965nx}. 
More formally, different memory sectors carry \emph{unitarily inequivalent} representations of the conventional news algebra \cite{Prabhu:2024zwl}.
This has motivated the development of an algebraic formulation of scattering theory which does not presuppose the existence of a unitary $S$-matrix between fixed Hilbert space representations of the asymptotic observable algebras \cite{Prabhu:2022zcr,Prabhu:2024lmg}.
While this could, in principle, ultimately be the required solution, we believe that a Hilbert space formulation would be a preferable outcome, were it possible.
Another possibility is to construct direct integrals of inequivalent memory representations over Lorentz orbits, as in \cite{Prabhu:2024zwl}. While this construction yields separable Hilbert spaces accommodating different memory configurations and allows for a unitary implementation of the BMS group, the considered news observables still act within the individual memory sectors. In particular, such a construction does not address the quantization of the Goldstone probes.

We should note that the memory problem, in the way formulated in this paper, also occurs in other field theories, such as in electrodynamics \cite{Prabhu:2022zcr,Bieri:2013hqa}. Also, while solving the memory problem might provide a natural route towards constructing an infrared-finite scattering theory, it is not a prerequisite.
In particular, the infrared problem in quantum electrodynamics (with massive charged particles) can be circumvented, for the purposes of scattering theory, by the Faddeev–Kulish construction \cite{KulishFaddeev1970}, in which asymptotic charged particles are dressed with suitable clouds of soft photons.\footnote{See also the earlier work of Chung~\cite{Chung1965}. For the conditions on the dressing required for infrared finiteness, see \cite{Kapec:2017tkm,HiraiSugishita2021,HiraiSugishita2023}.} Although this construction accommodates radiation with nontrivial memory, it does so by correlating the memory of the electromagnetic field with the asymptotic charged-particle configurations \cite{Prabhu:2022zcr,OertelMoultPasterski2026}. It does not, in itself, provide a quantization of the radiative system in which memory is not superselected. 
The extension of the Faddeev–Kulish construction to Yang–Mills theory or nonlinear gravity, however, faces further obstructions \cite{Prabhu:2022zcr}.\footnote{For perturbative constructions of dressed states, see \cite{GonzoEtAl2021} in non-Abelian gauge theory and \cite{WareSaotomeAkhoury2013,Choi:2017bna} in gravity.}
Solving the memory problem itself thus remains a promising route towards building an infrared-finite scattering framework in gravity.

The quantum theory constructed in this paper is based on a strongly continuous, irreducible, unitary representation of the Weyl algebra associated with the complete linear subalgebra of proper shear-news functions.
Our approach employs a generalization of the Fock construction, where we construct a complex structure on the space of smearing parameters labeling the shear-news functions, compatible with the symplectic form \cite{Ashtekar:1980yw,Derezinski2006}. 
To obtain such a complex structure, we use a choice of Goldstone probe ``representatives'' to split the algebra into two sectors: the \emph{neutral sector}, parametrized by smearings that vanish as $u\to\pm\infty$, and the \emph{endpoint sector}, spanned by memory observables and the chosen family of conjugate Goldstone probes.\footnote{See footnote~\ref{softhardfn} for an explanation of why we do not adopt the more conventional terminology of ``hard'' and ``soft'' sectors.}
The conventional frequency decomposition can then be employed on the neutral sector, while a compatible complex structure is constructed separately on the endpoint sector.
Since there is no preferred choice of such Goldstone probe representatives at the classical level, we also investigate the dependence of the quantum theory on this choice, establishing necessary and sufficient conditions for different representatives, within the family considered here, to yield unitarily equivalent representations.
Namely, the operator characterizing the vacuum
fluctuations of memory must be trace-class.
In this case, the resulting Hilbert space admits a particularly intuitive realization in terms of wavefunctions over the space of memory configurations, taking values in a conventional Fock space for the neutral sector. In this realization, memory observables act by multiplication, while the unitary transformations generated by Goldstone probes translate the memory configurations within a single, separable Hilbert space.

Mathematically, our approach has precedents in the
context of electromagnetic and scalar fields, for
which similar infrared problems arise. In asymptotic
electrodynamics, Herdegen employed quasi-invariant
measures to construct regular representations of the
asymptotic field algebra
\cite{Herdegen1998,Herdegen2025}. Related constructions
were developed by Derezi\'nski and Meissner for the
massless scalar field in two spacetime dimensions
\cite{DerezinskiMeissner2006}, and more recently by
Fredenhagen, Prohazka and Tiefenbacher in the context
of Carrollian scalar field theories
\cite{Fredenhagen2026}. In the present work, we place
particular emphasis on the physical and conceptual
foundations of quantization, especially on the question
of which algebra of classical observables should be
quantized.

In Part~II of this series of papers
\cite{AndradeNullInfinityII}, we will investigate
to what extent the proposed quantization satisfies
further physical requirements, such as
admitting a regular, unitary implementation of the
BMS group of asymptotic symmetries
\cite{BMS,Sachs:1962wk,Sachs:1962zza}, positive
energy (or, more generally, a future light cone
condition for the joint spectrum of the generators
of translations), and supporting sufficiently many
states with a regular ultraviolet structure.
We will briefly anticipate some of
these results in the Discussion section.

\subsection{Summary}
\label{subsecSummary}

We will now proceed with a brief summary of the paper.

In Sec.~\ref{SecClassical}, we review the classical theory of
radiative gravitational modes at $\scri$, and the pertinent results of \cite{silva2026algebra}.
In Sec.~\ref{SecASPhaseSpace}, we describe the
Ashtekar-Streubel phase space in the Newman-Penrose formalism,
specifying the boundary conditions and the topology on the
space of shears, $\ca F$. In particular, we assume that the shear has purely electric limits as $u\to\pm\infty$.
In Sec.~\ref{SecProperObservables}, we recall the non-local
``dual constraint'' that the smearings $\l$ and $\a$ must
satisfy for a \emph{shear-news function} $\G_{\l,\a}$ to be a proper observable, and give
the Poisson brackets between such observables.
In Sec.~\ref{SecMemoryGoldstone}, we recall how the Goldstone
mode, despite failing to be a proper observable, can be
indirectly measured by \emph{Goldstone probes}, which are proper observables that do not commute
with memory.
In Sec.~\ref{SecCompleteLinearAlgebra}, we consider the
complete Heisenberg subalgebra $\scr U$, consisting of the
shear-news functions $\G_\a:=\G_{\pu\a,\a}$, with $\a\in\ca F$,
together with the constant function $1$. We introduce the
notion of a \emph{complete-exponentiable} subalgebra by
requiring, in addition to completeness (i.e., separation of
points of the phase space), that the group of
symplectomorphisms it generates have dense orbits in the phase space.
The two smaller ``one-sided'' subalgebras
$\scr U_\pm$ are merely complete, while $\scr U$ is complete-exponentiable (in fact,
the group it generates acts transitively on the phase space).
In Sec.~\ref{SecTimeTranslations}, we describe how the total
Bondi flux generates global time translations, which act as
automorphisms of $\scr U$.

In Sec.~\ref{SecGenAspQuant}, we formulate the quantization
problem in terms of representations of the Weyl algebra
associated with $\scr U$.
In Sec.~\ref{SubsecGenReq}, we list and motivate five
requirements for what we would regard as a fully successful
quantization. In this paper we address the first two, concerning the
representation of the observable algebra and its dependence on
auxiliary structures.
In Sec.~\ref{subsecFock}, we review the Fock construction,
emphasizing that the usual decomposition into positive and
negative frequencies is only a particular way of introducing a
complex structure on the space of smearings, compatible with
the symplectic form.
In Sec.~\ref{SubsecNoTIFock}, we ask whether such a complex
structure on $\ca F$ could be selected by demanding that the
Fock vacuum be invariant under global time translations. We
show that no such complex structure exists. In fact, we prove
that any state on the Weyl algebra invariant under even a
single non-trivial global time translation is necessarily
non-regular along \emph{every} direction $\a$ with
$\a_+\ne\a_-$, i.e., precisely those corresponding to
Goldstone probes. (The proof, given in
App.~\ref{PTheoremNoRegTIstate}, assumes neither Fock
quantization nor positivity of the energy.) Consequently, in
any regular representation admitting a strongly continuous
unitary implementation of global time translations, the
Hamiltonian cannot have any normalizable eigenstates. As we
illustrate with the example of a free particle on the line,
this is perfectly consistent with energy positivity.

In Sec.~\ref{SecQuantumRep}, we construct a Fock representation
of the Weyl algebra associated with $\scr U$.
In Sec.~\ref{SubsecSympSplit}, we introduce the notion of a
\emph{Goldstone section}, i.e., a continuous linear choice of a
smearing $\a$ for each prescribed value of $\a_+-\a_-$. For
example, given $\a_+-\a_-=\gc$, we can take $\a=\chi\gc$, where
$\chi$ is a smooth real function of $u$ equal to $0$ at
sufficiently early times and to $1$ at sufficiently late times.
We use such Goldstone $\chi$-sections to split the algebra into
a \emph{neutral sector}, parametrized by smearings that vanish
at both endpoints, and an \emph{endpoint sector}, spanned by
the memory observables and the selected Goldstone probes. A
subtlety here is that, even if $\a_+=\a_-=0$, $\G_\a$ need not
commute with the selected Goldstone probes. We show how to
subtract from $\G_\a$ a memory observable (i.e., a shear-news function with $u$-independent smearing parameter) so as to make the two
sectors symplectically orthogonal.
In Sec.~\ref{SubsecNeutral}, we show that, on the neutral
sector alone, there exists a unique time-translation-invariant
complex structure compatible with the symplectic form. It is
given by the Hilbert transform, $J_0=\scr H$, corresponding to
the usual split into positive and negative frequencies.
In Sec.~\ref{subsecEndpoint}, motivated by the Fock
quantization of the harmonic oscillator, we construct a family
of complex structures on the endpoint sector, parametrized by a
positive operator $C$ which determines the vacuum fluctuations
of the memory. Different choices of $C$ can lead to unitarily
inequivalent representations.
In Sec.~\ref{SubsecSchrodinger}, assuming that $C$ is
trace-class, we give a Schr\"odinger realization of the
endpoint Hilbert space in terms of complex-valued wavefunctions $\Psi(m)$ of memory variables, with a Gaussian measure of covariance $2\pi C$. 
The space of memory variables (the domain of the wavefunctions) is given by square-integrable, purely electric spin-2 functions $m$ on the sphere.
Memory observables $M_\mc$ act by multiplication, while the Goldstone probes $G_\gc$
generate translations in memory variables. We show that the space of labels
$\gc$ for the Goldstone probe observables, obtained by completion in the Fock construction, coincides
precisely with the Cameron-Martin space of the measure (i.e.,
the directions along which translations can be implemented
unitarily).
In Sec.~\ref{subsecFullRep}, we combine the two sectors, so
that wavefunctions now take values in the neutral Fock
space. We prove that this gives a strongly continuous,
irreducible, unitary representation of the Weyl algebra on a
separable Hilbert space, in which memory is not superselected.
In fact, given any non-trivial memory observable, we can shift
its probability distribution by an arbitrary amount using the
unitary group generated by a suitable Goldstone probe.

In Sec.~\ref{SecChangeGsec}, we show that, for fixed $J_0$ and
$C$, all admissible choices of Goldstone $\chi$-section lead to
unitarily equivalent representations if and only if $C$ is
trace-class.
In Sec.~\ref{subsecTraceCneed}, we establish the necessity of
this condition directly from the Shale-Stinespring criterion,
independently of the Schr\"odinger realization.
In Sec.~\ref{subsecUnitaryGchange}, we prove its
sufficiency by explicitly constructing the unitary intertwiner
for any pair of such sections. In the wavefunction realization, it acts at each $m$ as a
displacement of the neutral fields accompanied by a phase
quadratic in $m$. This phase, which would be
immaterial for the neutral and memory observables, is in
general essential for obtaining the correct transformation of
the Goldstone probes, precisely because they are sensitive to
relative phases between different memories. We also point out
that the intertwiner does not in general map one Fock vacuum
into the other, even though both give the same probability
distribution for the memory.

In Sec.~\ref{SecDiscussion}, we conclude by exploring
the physical implications of our main results, 
discussing the relation of our construction to others in the literature and
commenting on some of the results to be presented in Part II.
The technical proofs of the lemmas and theorems stated throughout the text are given in
Apps.~\ref{AppProofLemm} and~\ref{AppProofTheo}, respectively.

\par\medskip
\begingroup
\setlength{\fboxsep}{10pt}
\setlength{\fboxrule}{0.5pt}
\noindent\fbox{%
\begin{minipage}{\dimexpr\linewidth-2\fboxsep-2\fboxrule\relax}
{\bf\emph{Note.}} In App.~\ref{AppNotation} we include
a quick reference guide to the main \emph{notation and
conventions} used throughout the paper. In particular,
we use units where $\hbar = G = c = 1$. Also, we adopt
the opposite sign convention for the symplectic form
compared to \cite{silva2026algebra}, which
implies different overall signs for the brackets and
symmetry generators.
\end{minipage}%
}
\par
\endgroup
\medskip

\section{The classical system}
\label{SecClassical}

The classical radiative gravitational degrees of freedom at null infinity are characterized by asymptotic shears and described by the Ashtekar-Streubel phase space. In \cite{silva2026algebra} we revisited the classical theory with boundary conditions for the shear that allow for non-trivial memory and characterized the full algebra of proper observables. In this section, we offer a brief review of these results, for they will serve as the starting point for quantization. 
As mentioned in the \emph{note} at the end of Sec.~\ref{subsecSummary}, we adopt here an opposite sign convention for the symplectic form, compared to \cite{silva2026algebra}, which accordingly implies different overall signs for the brackets and symmetry generators.

We restrict attention to future null infinity, $\scrip$, and denote it simply by $\scri$. In a standard Bondi completion, $\scri$ has topology $\bb R\times S^2$ and its points will be written as $x=(u,\ang)$, where $u$ is a complete affine parameter along the null generators and $\ang\in S^2$. We use coordinates $(u,\theta,\phi)$ on $\scri$, where $(\theta,\phi)$ are standard coordinates on the sphere. The corresponding future-pointing null vector is $n=\pu$, and the spatial metric is $q=d\theta^2 + \sin^2\theta d\phi^2$. The radiative gravitational degrees of freedom are encoded in the asymptotic shear, $\s_{ab}$, which is a symmetric, spatial and trace-free tensor on $\scri$.\footnote{In Bondi coordinates, the shear is related to the first subleading component of the angular part of the metric, $g_{AB} = r^2 q_{AB} -2r \sigma_{AB} + O(1)$. \cite{Madler:2016xju}} The news is defined as twice its $u$-derivative, $N_{ab}=2\pounds_n\s_{ab}$. At early and late retarded times, it is assumed that the news vanishes and the shear approaches purely electric configurations \cite{He:2014laa},
\ba\label{ASbc}
\lim_{u\to\pm\infty}N_{ab}&=0,\no
\lim_{u\to\pm\infty}\s_{ab}
&=D_{\langle a}D_{b\rangle}\varsigma_\pm,
\ea
where $\varsigma_\pm$ are real smooth functions on the sphere, $D$ is the spatial covariant derivative associated with the unit round metric on the sphere, and $D_{\langle a}D_{b\rangle}$ is the trace-free part of $D_aD_b$. The difference between the two endpoint shears defines the displacement memory \cite{Christodoulou:1991cr},
\be\label{DisplacementMemory}
M
:= 2D^aD^b\s_{ab}\Big|^{+\infty}_{-\infty}
=(D^2+2)D^2(\varsigma_+-\varsigma_-).
\ee
The precise boundary conditions and topology of the phase space will be described in the next subsection.

\subsection{The Ashtekar-Streubel phase space}
\label{SecASPhaseSpace}

The Ashtekar-Streubel radiative phase space is equipped with the symplectic form \cite{Ashtekar:1981hw,Ashtekar:1981bq}
\be\label{ASsymplecticTensor}
\Om
= - \frac{1}{8\pi}
\int\!\eps_\scri\,
\d\s^{ab}\,\pounds_n\d\s_{ab},
\ee
where exterior products in field space are implicit and
$\eps_\scri=du\w\eps_S$, with $\eps_S = \sin\theta d\theta \wedge d\phi$.\footnote{In the original formulation, the phase space was described in terms of classes of equivalence of connections on $\scri$, giving it an affine structure \cite{Ashtekar:2014zsa}. The present formulation is equivalent, where those classes of equivalence are parametrized by the shear in the chosen Bondi frame. The phase space then acquires a vector space structure, whose zero corresponds to vanishing shear in the $u$ foliation.}
In this paper, an integral with unspecified limits means integration over the entire domain.

It will be convenient to use the Newman-Penrose parametrization employed in \cite{silva2026algebra}. Choosing a complex dyad $(m^a,\bar m^a)$ on the sphere, with $m_a m^a = \bar m_a \bar m^a = 0$ and $m_a \bar m^a = 1$, we write
\ba\label{ComplexShearNews}
\s_{ab}
&=-\bar\s m_am_b-\s\bar m_a\bar m_b,\\
N_{ab}
&=2Nm_am_b+2\bar N\bar m_a\bar m_b.
\ea
In this manner, $\s$ and $N$ are complex variables with spin weights $2$ and $-2$, respectively \cite{Newman:1966ub,Freidel:2021dfs} (i.e., under a complex rotation of the basis, $m^a \mapsto e^{i\psi}m^a$, they change as $\s \mapsto e^{2i\psi}\s$ and $N \mapsto e^{-2i\psi}N$). 
In these variables, the symplectic form reads
\be\label{ASsymplecticComplex}
\Om
=- \frac{1}{4\pi}\re\!
\int\!\eps_\scri\,\d N\,\d\s,
\ee
where the news is given by
\be\label{NewsShearConstraint}
N = - \pu\bar\s
\ee
It is possible to think of the phase space as parametrized only by the shear, where condition \eqref{NewsShearConstraint} is seen as the defining condition for the news, or to consider an enlarged kinematical phase space where the shear and news are a priori independent conjugate variables, but condition \eqref{NewsShearConstraint} is seen as a second-class constraint. As shown in \cite{silva2026algebra}, the two perspectives lead to equivalent characterizations of the algebra of proper observables, and here we will take the first perspective.

The decomposition of spin-weighted variables into electric and magnetic parts is defined as follows.  If $\eta$ is a spin-$s$ function, it can always be written as $\eta=\eth^s\zeta$, for some complex scalar $\zeta$. The electric part of $\eta$ is $\eth^s(\re\zeta)$, while its magnetic part is $\eth^s(i\im\zeta)$ \cite{GoldbergEtAl1967,Winicour:2014ska}. In particular, we denote the space of smooth purely electric spin-$2$ functions on the sphere by
\be\label{ElectricSpace}
\ca E:=\eth^2 C^\infty(S^2,\bb R).
\ee
We take its topology to be the one inherited from the standard real Fr\'echet topology on $C^\infty(S^2,\bb R)$. (More precisely, the quotient topology induced by $\eth^2: C^\infty(S^2,\bb R)\to \ca E$.)
The endpoint condition in \eqref{ASbc} is therefore expressed as $\lim_{u\to\pm\infty}\sigma\in\ca E$. 

The boundary conditions must be supplemented by fall-off assumptions that ensure finiteness of the symplectic form and the relevant fluxes, stability under the BMS symmetries, and a sufficiently regular approach to the endpoints in the angular directions. We list those conditions in \cite{silva2026algebra}, but as in that paper we assume a specific topology for the space of shears. Fixing an arbitrarily small number $\varepsilon>0$, the space of shears is
\ba\label{F0Definition}
\ca F :=\Big\{
 f\in C^\infty(\scri,\bb C_2);&\,\, \text{\emph{such that }} \sup_\scri
\left|
(1+u^2)^{\frac{k+\varepsilon}{2}}
\pu^k\scr D f
\right|<\infty\no
&\quad \text{\emph{for all} }k\geq1,
\,
\scr D\in\mathrm{words}(\eth,\bar\eth) \text{\emph{ and }} f_\pm \in \ca E
\Big\},
\ea
where
\be\label{EndpointDefinition}
f_\pm(\ang):=
\lim_{u\to\pm\infty}f(u,\ang),
\ee
with the limits taken in $C^\infty(S^2)$. Here $C^\infty(\scri,\bb C_s)$ denotes smooth complex spin-$s$ functions, and $\mathrm{words}(\eth,\bar\eth)$ denotes all finite strings of $\eth$ and $\bar\eth$ (e.g., $\scr D = \eth^2\bar\eth\eth$, including $\scr D = 1$).\footnote{Note that in \cite{silva2026algebra} this space was called $\ca F_0$, while $\ca F_1 := \pu \ca F_0$ was used to denote the space of news. Here, since we will only need to refer to $\ca F = \ca F_0$, we omit the label ``$0$''.} 
This space is inspired by the original choice of Ashtekar and Streubel \cite{Ashtekar:1981bq}, except that we have $k$ starting from $1$ instead of $0$, thus allowing for non-trivial memory.
Accordingly, $\s\in\ca F$, so the difference between the shear and either endpoint limit falls off at least as fast as $|u|^{-\veps}$, while the news falls off at least as fast as $|u|^{-1-\veps}$.
For technical reasons that will become apparent in the quantization, we will further assume that
\be\label{vepsassump}
0<\veps < 1
\ee
The natural topology on $\ca F$ is generated by the increasing sequence of seminorms
\be\label{F0Seminorms}
\norm{f}_n
:= \sum_{\scr D}^{|\scr D|\leq n}
\sup_{S^2}|\scr D f_-| +
\sum_{k\geq1,\scr D}^{k+|\scr D|\leq n}
\sup_\scri
\left|
(1+u^2)^{\frac{k+\varepsilon}{2}}
\pu^k\scr D f
\right|\,,\,\,\, n\geq1.
\ee
With this topology, $\ca F$ is a Fr\'echet space. Note that it is a \emph{real vector space}, despite being parametrized by complex spin-weighted functions. In particular, note that multiplying an element of $\ca F$ with non-vanishing endpoints by a generic complex number would not preserve the electric boundary condition.

The phase space, parametrized by the complex spin-$2$ shears, is then
\be\label{ReducedPhaseSpaceF0}
\ca P\simeq \ca F,
\ee
with the real Fr\'echet topology above and the weakly non-degenerate symplectic form \eqref{ASsymplecticComplex}.

\subsection{Algebra of proper observables}
\label{SecProperObservables}

In a finite-dimensional symplectic manifold, every smooth function determines a Hamiltonian vector field. This need not be true in an infinite-dimensional phase space, where the symplectic form is generally only weakly non-degenerate: the map from tangent vectors to one-forms is injective, but need not be surjective \cite{NeebSahlmannThiemann2014}. It is therefore necessary to distinguish smooth functions from those that generate (smooth) symplectic flows on the phase space. These functions possessing smooth symplectic flows are called \emph{proper observables}, and only the set of proper observables inherit a (Poisson) algebraic structure from the symplectic form \cite{silva2026algebra}.

The observables of primary interest to our quantization are the \emph{shear-news functions}
\be\label{ShearNewsFunction}
\G_{\l,\a}
:=\re
\int\!\eps_\scri\,
\big(\bar\l\s+\a N\big),
\ee
where $\l$ and $\a$ are smooth spin-$2$ functions belonging, respectively, to $\pu\ca F$ and $\ca F$.
These functions are proper observables if and only if 
\be\label{DualConstraint}
\int_{-\infty}^{+\infty}\!du\,\l
=\a_+-\a_-.
\ee
where $\alpha_\pm$ is defined as in \eqref{EndpointDefinition}.
We refer to this non-local relation between the shear and news smearing parameters as the \emph{dual constraint}.

For two such proper observables, their Poisson bracket is
\be\label{ShearNewsDiracBracket}
\{\G_{\l,\a},\G_{\l',\a'}\}
= 2\pi\re\int\!\eps_\scri\,
\Big[
\bar\l'\big(\L+\a+\a_-\big) -\a'\big(\bar\l+\pu\bar\a\big)
\Big].
\ee
where
\be\label{LambdaPrimitive}
\L(u,\ang)
:=\int_{-\infty}^{u}\!du'\,
\l(u',\ang).
\ee
The expression is antisymmetric once the dual constraints for the primed and unprimed smearings are used. 
In \cite{silva2026algebra} a similar dual constraint appears in the classification of general, non-linear proper observables, and their brackets are evaluated.

\subsection{Memory and Goldstone probes}
\label{SecMemoryGoldstone}

The displacement memory is related to the difference $\s_+-\s_-$ between the asymptotic shears according to \eqref{DisplacementMemory}. Smearing it with any real smooth function $\xi$ on the sphere yields a proper observable
\be\label{MemoryObservable}
M_\mc
:= -\re
\int_{S}\!\eps_S\,
\bar\mc\,
(\s_+-\s_-) =\re
\int\!\eps_\scri\,
\mc\,N
=\G_{0,\mc} \,,
\ee
where $\mc = \eth^2\xi \in \ca E$.
In fact, note that $(\lambda,\alpha) = (0,\mc)$ satisfies the dual constraint since $\mc$ is $u$-independent.

The complementary endpoint information is often described by choosing $\s_+$, $\s_-$, or their sum as a Goldstone mode \cite{He:2014laa,BekaertDonnayHerfray2025}. None of these endpoint fields defines a proper observable. More strongly, the only smooth functionals of $(\s_+,\s_-)$ that coincide on-shell with proper observables are functionals of the memory mode $\s_+-\s_-$ itself (see Theorem~1 of \cite{silva2026algebra}). Thus the Goldstone mode cannot consistently be adjoined to the proper algebra as a preferred canonical coordinate.

This does not make memory central. A Goldstone probe is a proper observable whose value is sensitive to a $u$-independent shift of the shear, and hence to the endpoint information complementary to memory. Equivalently, a proper observable is a Goldstone probe precisely when it fails to commute with at least one memory observable. For the shear-news family, one finds
\be\label{ProbeMemoryBracket}
\{M_\mc,\G_{\l,\a}\}
=4\pi\re
\int_{S}\!\eps_S\,
\bar\mc\,
(\a_+-\a_-).
\ee
Consequently, $\G_{\l,\a}$ is a Goldstone probe if and only if $\a_+\neq\a_-$. There is an infinite family of such probes, but no canonical member singled out by the classical symplectic structure.

The mixed shear-news character of these observables is essential. For a pure shear smearing, $\a=0$, the dual constraint requires $\int du\,\l=0$. For a pure news smearing, $\l=0$, it requires $\a_+=\a_-$. Neither family can therefore contain Goldstone probes. This explains, at the classical level, why an algebra built only from shear observables or only from news observables makes memory appear central: it omits the proper observables that probe the complementary endpoint directions.

\subsection{Complete linear subalgebras}
\label{SecCompleteLinearAlgebra}

For quantization, it is useful to identify a linear subalgebra that retains all the information about the classical state. 
In \cite{silva2026algebra}, we called a subalgebra \emph{complete} if it separates points of the physical phase space. The over-completeness of the labels $(\l,\a)$ can be removed on-shell: every proper shear-news function is equivalent to one with $\l=\pu\a$. More explicitly,
\be\label{SingleLabelEquivalence}
\G_{\l,\a}
\doteq
\G_{\pu\b,\b},
\qquad
\b=\frac12(\L+\a+\a_-).
\ee
We therefore define
\be\label{GammaAlphaDefinition}
\G_\a
:=\G_{\pu\a,\a}\,,
\qquad
\a\in\ca F.
\ee
The family $\{\G_\a\}_{\a\in\ca F}$ separates points of $\ca P$. Compactly supported smearings determine the $u$-dependence of the shear, while smearings with unequal endpoint values distinguish the remaining $u$-independent electric configuration.

The brackets close within this family,
\be\label{CompleteLinearBracket}
\{\G_\a,\G_\b\}
=\om(\a,\b),
\ee
where
\be\label{LabelSymplecticForm}
\om(\a,\b)
:=4\pi\re
\int\!\eps_\scri\,
\big(
\bar\a \pu\beta - \b \pu\bar\a
\big).
\ee
The 2-form $\om$ is continuous and non-degenerate on the real Fr\'echet space $\ca F$. Thus the complete linear observable algebra is equivalently encoded by the real topological symplectic space $(\ca F,\om)$.

Adjoining the constant observable, we obtain the classical Heisenberg algebra
\be\label{ClassicalHeisenbergAlgebra}
\scr U
:=\big\{
\G_\a+a 1\,;
\ \a\in\ca F, a\in\bb R
\big\},
\ee
where $1$ denotes the constant function on phase space ($p\mapsto 1$) and the product is given by the Poisson brackets 
\be
(\G_\a+a 1) * (\G_\b+b 1) := \{ \G_\a+a 1, \G_\b+b 1\} = \omega(\a,\b)
\ee
We will omit the function $1$ henceforth, and write simply $\G_\a+a$ for elements of $\scr U$.
Elements of $\scr U$ will sometimes be denoted simply by the pair $(\a,a)\in \ca F \times \bb R$, representing the observable $\G_\a + a$.
The product would then read
\be\label{HeisenAlgAbs}
(\a,a) * (\b,b) = (0, \omega(\a,\b))
\ee
Notice that the smearing functions in \eqref{ClassicalHeisenbergAlgebra} need not vanish at either endpoint. This is precisely what allows $\scr U$ to contain both memory observables and Goldstone probes.

There are also two smaller complete subalgebras which are also natural. Defining
\be\label{OneSidedSpaces}
\ca F_+
:=\{\a\in\ca F\,;\ \a_-=0\},
\qquad
\ca F_-
:=\{\a\in\ca F\,;\ \a_+=0\},
\ee
we set
\be\label{OneSidedAlgebras}
\scr U_\pm
:=\big\{
\G_\a+a\,;
\ \a\in\ca F_\pm,
\ a\in\bb R
\big\}.
\ee
We call $\scr U_\pm$ the ``one-sided algebras''. They are proper, non-dense subalgebras of $\scr U$ and, despite not containing memory observables, remain point-separating. 
In particular, memory observables can be approximated arbitrarily well within these subalgebras (and their brackets recovered uniformly from those approximants) \cite{silva2026algebra}.

According to our quantization philosophy, we regard as essential that the subalgebra used in the quantization should exponentiate to a transitive group of symplectomorphisms of the phase space \cite{Isham1984}. 
In infinite dimensions, it is reasonable to relax transitivity and demand only that the orbits of the group action are dense in the phase space.
Completeness, in the sense of
point separation, is not sufficient to guarantee
this property. We therefore introduce the notion
of \emph{complete-exponentiable} subalgebras:
\begin{definition}\label{DefCompleteSubalg}
A subalgebra of proper observables is said to be ``complete-exponentiable'' if it is complete (i.e., point-separating) and exponentiates to a group of symplectomorphisms whose orbits are dense in the phase space.
\end{definition}
\noindent
The vector field $X_{(\a,a)}$ generated by $\Gamma_\a + a$ acts on $\sigma \in \ca F$ as
\be
X_{(\a,a)}\sigma = -4\pi\a
\ee
The exponential of $\scr U$ thus acts on the phase space as
\be
\Exp(\a,a)\sigma = \sigma - 4\pi\a
\ee
Note that the central elements $(0,a)$ act trivially. This action is compatible with the abstract exponentiation of the Heisenberg algebra \eqref{HeisenAlgAbs} into the Heisenberg group,
\be\label{HeisenGroupAbs}
\Exp(\a,a) \Exp(\b,b) = \Exp\left(\a + \b,a + b + \frac{1}{2}\om(\a,\b)\right) \,.
\ee
The action is transitive on the phase space if and only if $\a \in \ca F$. Thus, the subalgebra $\scr U$ is complete-exponentiable, while the one-sided subalgebras $\scr U_\pm$ are not (since they are not able to change one of the endpoint values).
We will therefore take $\scr U$ as the principal classical input for quantization.

\subsection{Time translations and Bondi flux}
\label{SecTimeTranslations}

Global time translations act on $\scri$ as
\be
(u,\ang) \mapsto (u+t,\ang)
\ee
and consequently on the shear as
\be\label{FiniteTimeTranslationsFields}
(T_t\s)(u,\ang)
:=\s(u+t,\ang),
\ee
This is a one-parameter family of symplectomorphisms on the phase space. The shear-news functions transform as
\be
T_t^*\G_\a = \G_\a \circ T_t
\ee
Since $\G_\a \circ T_t = \G_{T_{-t}\a}$, this induces a corresponding dual action on the labels
\be\label{FiniteTimeTranslationsLabels}
(\ca T_t\a)(u,\ang) := (T_{-t}\a)(u,\ang) = \a(u-t,\ang)
\ee
Accordingly, it acts as an automorphism of the algebra $\scr U$, $(\alpha,a)\mapsto (\ca T_t\a,a)$. 

Global time translations are generated by the \emph{total Bondi flux} on $\scri$ \cite{Ashtekar:1981bq,Ashtekar:2014zsa},
\be\label{BondiFlux}
H:= F_1
=\frac{1}{4\pi}
\int\!\eps_\scri\,N\bar N
\ee
The notation $F_1$ refers to the charge $F_T$ associated with supertranslations with parameter $T = 1$.
Notice that the Bondi flux is non-negative, understood physically as the fact that energy can only escape through $\scri^+$. 

The symplectic flow of $H$ acts infinitesimally on the shear as $\delta_1\sigma = \pu\sigma$, and its action on the complete linear observables is
\be\label{BondiFluxAction}
\{H,\G_\a\} =
\G_{\pu\a}
\ee
This is compatible with the induced infinitesimal action on the label $\alpha$, since  $\{H,\G_\a\} = -\frac{d}{dt}\G_{\ca T_t\a}$. 
Note that the memory, $M_\mc = \G_\mc$, is invariant under translations, as expected.

\section{General aspects of quantization}
\label{SecGenAspQuant}

We take the viewpoint that quantization amounts to identifying a transitive group of symplectomorphisms of the classical phase space, and constructing a unitary, irreducible, projective, strongly continuous representation of such group \cite{Isham1984,Isham1989}. Equivalently, given a complete-exponentiable Poisson algebra of proper observables (see Definition~\ref{DefCompleteSubalg}), the Hilbert space of the quantum theory must carry a self-adjoint, irreducible representation of such an algebra. 
As it is well-known even for finite-dimensional systems, one should not attempt to quantize the full algebra of observables, to avoid Groenewold-van Hove obstructions \cite{Groenewold1946,VanHove1951,Gotay1999}. Instead, one focuses on a ``minimal'' complete-exponentiable subalgebra, like the Heisenberg algebra of $q$, $p$ and $1$ in the case of a two-dimensional linear phase space. 

For the radiative degrees of freedom at null infinity, we will take the Heisenberg algebra of shear-news functions, $\scr U$, as the basis of quantization. The Hilbert space $\ca H$ of the quantum theory must carry an irreducible representation of 
\be\label{QuantHeisen}
[\G_\a, \G_\b] = i \omega(\a,\b)
\ee
where $\G_\a$ are self-adjoint operators corresponding to the classical observables $\G_\a$, with $\a \in \ca F$. The classical unit-valued observable (i.e., the constant function $1$) is represented by the identity operator on $\ca H$, omitted on the right-hand side of \eqref{QuantHeisen}.
Since the operators $\G_\a$ may be unbounded, it is often difficult to make sense of \eqref{QuantHeisen} a priori, since such an operator equation is only well-defined in a suitable domain possibly depending on $\a$ and $\b$. 
Instead, it is more convenient to work directly at the level of the Heisenberg group defined by the Weyl operators
\be\label{Weyldef}
W_\a := e^{-i\G_\a}
\ee
By Stone's theorem \cite{ReedSimon1980}, it follows from the presumed self-adjointness of $\G_\a$ that $W_\a$ are bounded unitary operators on $\ca H$. Consequently, $W_\a$ are defined on the entire Hilbert space. 
By a formal application of Baker-Campbell-Hausdorff formula, it follows from \eqref{QuantHeisen} that $W_\a$ should satisfy the \emph{Weyl algebra},
\be\label{Weylalg}
W_\a W_\b = e^{-i\omega(\a,\b)/2} W_{\a+\b}
\ee
In fact, from the group-theoretic perspective of quantization, this is the natural starting point. 
That is, instead of attempting to (formally) justify \eqref{Weylalg} from \eqref{QuantHeisen}, one considers the Heisenberg group of symplectomorphisms generated by the (classical) algebra $\scr U$, given in \eqref{HeisenGroupAbs}, and constructs the quantum theory directly in terms of representations of the group.
Those irreducible, unitary representations of the Heisenberg group, with the central elements $\Exp(0,a)$ represented by multiples of the identity $e^{-ia} 1$,
are 
equivalent to the irreducible, unitary representations of the Weyl algebra \eqref{Weylalg}, satisfying the conditions
\be\label{Weylalgcond}
W_0 = 1\,,\quad W_\a^\dag = W_{-\a}
\ee
We demand that the representation of the Weyl algebra is \emph{strongly continuous} as a map from $\scr U$ into the space of bounded unitary operators on $\ca H$,\footnote{A representation of a Lie group $G$ on a Hilbert space $\ca H$, $g \mapsto U(g)$, is said to be \emph{strongly continuous} if, for each fixed vector $\psi \in \ca H$, a sequence $g_n$ converging to $g$ in the topology of $G$ implies that $U(g_n)\psi$ converges to $U(g)\psi$ in the norm topology of $\ca H$, i.e., $|U(g_n)\psi - U(g)\psi|\to 0$.}
\be
(\a,a) \mapsto e^{-ia}W_\a
\ee
Then, $\G_\a$ are defined as the self-adjoint generators of the one-parameter subgroups $s \mapsto W_{s\a}$,
\be
\G_\a := i\frac{d}{ds} W_{s\a} \Big|_{s = 0}
\ee
and they automatically satisfy \eqref{QuantHeisen} on the appropriate domain (see Theorem~5 of \cite{Derezinski2006} for the commutation relations as quadratic forms).

\subsection{What is a successful quantization?}
\label{SubsecGenReq}

In view of the general discussion above, we consider a quantization of the Ashtekar-Streubel phase space to be \emph{fully successful} if it satisfies the following requirements:
\begin{enumerate}
\item The separable Hilbert space $\ca H$ carries a strongly continuous, unitary, irreducible representation of the Weyl algebra associated with $\scr U$. Under a certain condition discussed below, $\scr U$ may be replaced by another complete-exponentiable subalgebra.

\item Any auxiliary structures introduced in the construction of the representation must be physically justified, or the representation should be insensitive to such structures.

\item The representation should admit a suitable class of states with regular ultraviolet behavior, as characterized by an appropriate null analogue of the Hadamard condition.

\item The Hilbert space must admit a strongly continuous, unitary implementation of the classical Bondi-Metzner-Sachs (BMS) action. Projective implementations are also accepted.

\item The generator of global time translations should be non-negative. Additionally, if the 4-dimensional global translation subgroup remains abelian, the joint spectrum of its generators should be contained in the (closed) future light cone.
\end{enumerate}
A few comments are in order. 

Requirement 1 reflects our perspective that quantization should be based on groups of symmetries, rather than on ``coordinates'' on phase space. 
In principle, any complete-exponentiable subalgebra of observables provides a suitable basis for quantization. 
As explained in \cite{e2023quantization}, it is reasonable to demand that the notion of ``classical completeness'' is compatible with ``quantum completeness'', in the sense that if a classical subalgebra $\scr A$ has any complete-exponentiable subalgebras $\scr A_i$, then an admissible representation of $\scr A$ must restrict to an irreducible representation of each $\scr A_i$. The simplest way to satisfy this condition is to consider ``minimal'' subalgebras, which contain no complete-exponentiable proper subalgebras.
Since the Ashtekar-Streubel phase space can be naturally realized as a vector space, linear observables (i.e., shear-news functions) provide a natural preferred class of observables for quantization.
As mentioned before, we will therefore focus on the subalgebra $\scr U$.
Since memory observables are non-central elements of $\scr U$, they cannot be superselected in a regular representation of this algebra. 
More generally, complete-exponentiability of a subalgebra implies that no non-trivial memory observable belongs to its commutant: any function commuting with a complete-exponentiable subalgebra must be constant on phase space.
Thus, insofar as memory observables can be regularly realized as self-adjoint operators in a representation of such a subalgebra, they will not be superselected.

Requirement 2 concerns the possibility of artificial structures making their way into the quantization. As we shall see, the Fock quantization that we will develop introduces two structures beyond the classical theory, related to a choice of polarization: $(i)$ a Goldstone-probe representative (used to define a symplectic split between ``neutral'' and ``endpoint'' modes), and $(ii)$ a certain positive operator on $\ca E$ (used to define the vacuum covariance of ``memory fluctuations''). The first structure is arguably artificial since all Goldstone probes are on equal footing at the classical level, and there is no reason to expect that any single one of them should acquire special status in the quantization---ideally, quantizations based on different choices of Goldstone-probe representatives should lead to unitarily equivalent representations. On the other hand, one could argue that the second structure might be fundamental, in the sense that quantum fluctuations of the memory are not necessarily encoded in classical radiative phase space.
We will discuss to what extent this constitutes genuine additional quantum data that needs to be introduced.
In particular, it may be necessary to refer to the full bulk theory to provide this additional data.

Requirement 3 concerns whether the theory admits enough states with a good UV structure. That is usually diagnosed from the singular behavior of correlation functions between localized fields at points that approach each other. It would be unreasonable to ``cure'' the IR issues of the theory in the presence of memory, if that can only come at the cost of spoiling the UV regularity of the theory. The ultimate goal of constructing these radiative Hilbert spaces at $\scri^-$ and $\scri^+$ is to allow a singularity-free formulation of the S-matrix, which is a map between these ``in'' and ``out'' spaces determined by bulk dynamics---since bulk states are assumed to be Hadamard, it is essential that the boundary states are compatible with their UV structure.\footnote{For constructions of bulk Hadamard states from states at null infinity, see \cite{Moretti2008} for a scalar field and \cite{BeniniDappiaggiMurro2014} for radiative observables in linearized gravity.}
While several formulations of the Hadamard condition on null surfaces have been investigated in the literature \cite{GerardWrochna2016,Prabhu:2022zcr,Prabhu:2024zwl}, the precise condition that should be imposed on gravitational states at null
infinity, in view of their relation to bulk Hadamard states, is not yet settled.
We will discuss some of these formulations in Part II \cite{AndradeNullInfinityII}.

Requirement 4 reflects the expectation that the classical asymptotic symmetry group, BMS, survives quantization. Note that we are not requiring that there exists a ``vacuum state'' which is invariant under BMS. Rather, we only demand that the
group can be realized unitarily in the quantum theory, possibly up to central extensions.
More specifically, if the action of $g\in \text{BMS}$ on the classical algebra is $\G_\a + a \mapsto \G_{\a g} + c_g(\a) + a$, where $c_g(\a)$ is a (phase space) constant arising from the supertranslations, we want to have unitary operators acting on the quantized Weyl algebra as 
\be
U(g)^\dag W_\a U(g) = e^{-i c_g(\a)}W_{\a g}
\ee
for all $\a \in \ca F$ and $g\in \text{BMS}$. The composition law should be $U(g_1)U(g_2) = e^{i\theta(g_1,g_2)}U(g_1g_2)$, for some real cocycle $\theta(g_1,g_2)$.
One could ask whether there exists a vacuum state that is invariant under some subgroup of BMS---for example, under global translations,
which form a distinguished normal proper subgroup of BMS \cite{Sachs:1962zza}. 
As we shall see, there is a fundamental obstruction to the existence of such states. Namely, the Weyl algebra associated with $\scr U$ does not admit any regular state invariant under global time translations. Consequently, in a quantization satisfying Requirement 1, there
can be no normalizable time-translation-invariant states. This result is independent of the particular representation of the Weyl algebra and, in particular, is not restricted to
Fock quantizations.
As will be discussed below, the absence of a normalizable translation-invariant vacuum is not inconsistent with energy positivity, nor does it reveal an intrinsic flaw in the quantization of the Ashtekar-Streubel phase space. It does, however, raise an important question concerning the relation between the asymptotic quantum theory and a bulk theory admitting a normalizable vacuum.

Requirement 5 concerns energy positivity. The classical generator of global time translations is the total Bondi flux, given in \eqref{BondiFlux}, which is non-negative. It is reasonable to assume that the quantum generator of global time translations is a \emph{non-negative} self-adjoint operator $H$. If requirement 4 is satisfied, such a property would hold in all reference frames. That is, if $g \mapsto U(g)$ is a unitary implementation of BMS, the spectrum of $U(g)^\dag HU(g)$ would be independent of $g$, and thus non-negative in every reference frame provided it is non-negative in one frame.
Note that, classically, ``non-negative energy in every reference frame'' is equivalent to the property that the 4-momentum (i.e., the set of charges associated with the 4-dimensional global translations subgroup) is future-pointing and timelike or null (i.e., $H \ge 0$ and $H^2 - |\vec P|^2 \ge 0$). But this is not automatically true after quantization.
If global translations remain commutative at the quantum level (i.e., no central anomaly appears), it is reasonable to demand an analogous quantum condition. Namely, that the joint spectrum of $(H, \vec P)$ is contained in the (closed) future light cone of $\bb R^4$, equipped with the Minkowski metric  (cf.\ the spectrum condition in Minkowski spacetime~\cite{Wightman1956}). 

In the present paper, we will construct a quantum theory that fully satisfies Requirement 1. This quantum theory satisfies Requirement 2 in a partial sense. More specifically, the representation is independent of the change of the Goldstone probe representative, within a natural class of such representatives, provided that the memory covariance operator is trace-class; but the choice of the memory covariance must be regarded as genuine new data. 
In Part~II \cite{AndradeNullInfinityII} we will
address the remaining three requirements. As we
will briefly discuss in Sec.~\ref{SecDiscussion},
the main obstacle to a fully successful quantization
arises in connection with Requirement~4, more
specifically with the unitary implementation of
Lorentz boosts.

\subsection{Fock quantization and complex structures}
\label{subsecFock}

A natural framework for quantizing free field theories is Fock quantization. 
Usually it involves decomposing the fields into their positive and negative frequency parts, with respect to a global choice of time, and defining a (normalizable) vacuum state by the requirement that it is annihilated by the negative frequency component and defining 1-particle states by acting on the vacuum with the positive frequency components.
The $n$-particle states are defined as symmetrized (or, in the fermionic case, anti-symmetrized) tensor products of $n$ 1-particle states. The full Hilbert space is then given by the direct sum over all $n$-particle subspaces (including the vacuum). 
More formally, one must work with properly smeared fields and formulate the frequency decomposition in terms of the smearing parameters.
In our setting, this would be phrased in terms of decomposing the label $\alpha$ of $\Gamma_\alpha$ into their positive and negative frequencies with respect to $u$.  

However, this standard approach only works if the set of $\alpha$'s is restricted to certain spaces of functions that vanish as $u\to\pm\infty$. The Fourier transform, defined by
\be
\wh f(k) := \frac{1}{\sqrt{2\pi}} \int\!du\, e^{-iku} f(u)
\ee
would then be sufficiently regular so as to allow a split between positive and negative frequency components. As we have seen, such restriction on the space of $\alpha$'s would be inadmissible since the corresponding algebra of shear-news functions would no longer be complete.
Instead, we must consider $\alpha \in \ca F$, where the Fourier transform gives
\be\label{FourierTransDist}
\wh\alpha(k) = \sqrt{\frac{\pi}{2}}(\alpha_+ + \alpha_-) \delta(k) + \frac{\alpha_+ - \alpha_-}{i\sqrt{2\pi}} \text{P.V.}\frac{1}{k} + \wh\alpha_\text{reg}(k)
\ee
where $\text{P.V.}$ denotes the principal value, $\delta$ the Dirac delta, and
\be
\wh\alpha_\text{reg}(k) := \frac{\wh{\pu\a}(k) - \wh{\pu\a}(0)}{ik}
\ee
is the regular part of $\wh\a$.
Thus, the Fourier transform of $\alpha \in \ca F$ contains distributional singularities which prevent a well-defined split of $\ca F$ into its positive and negative frequency parts. These ``infrared'' singularities at $k=0$ are precisely what cause memory superselection if one insists on applying this standard Fock quantization. 
In fact, insisting on constructing the Fock space based on this split would lead to the 1-particle norm
\be
\la\a|\a\ra \sim \int_0^\infty\!dk\,k |\wh\a(k)|^2 \sim \int_0^{k_0}\frac{dk}{k}\, |\a_+ - \a_-|^2 + \temph{``finite part''}
\ee
where $k_0$ is any positive frequency \cite{Ashtekar:2018lor}.
Thus, the norm would not be defined for all $\a\in\ca F$. The only solution, in this situation, would involve restricting to $\a_+ = \a_-$, thereby removing all Goldstone probes and making memory observables central.

It has long been known that this Fourier-based decomposition into positive and negative frequencies is merely a particular realization of Fock quantization. More generally, Fock quantization should be understood geometrically as the introduction of a \emph{complex structure} on the phase space (or, in our language, on the space of smearings), compatible with the symplectic form, in the sense that together they define a \emph{K\"ahler structure} \cite{Ashtekar:1980yw,Derezinski2006}. The construction goes as follows. Considering the algebra $\scr U$, the shear-news operators $\G_\a$ are labeled by $\a \in \ca F$. The commutator between these operators is given by \eqref{QuantHeisen}, which defines a symplectic form $\omega$ on $\ca F$. Thus,
\be
(\ca F, \omega)
\ee
is a (real) symplectic space. Let $J$ be a complex structure on $\ca F$. That is, $J :\ca F \to \ca F$ is a continuous (real-)linear map satisfying
\be
J^2 = - \text{I}
\ee
where $\text{I}: \ca F \to \ca F$ is the identity map on $\ca F$. The complex structure $J$ is said to be \emph{compatible} with $\omega$ if 
\be
\mu(\a, \b) := \omega(\a, J\b)
\ee
is a positive-definite symmetric bilinear form on $\ca F$. 
It is necessary that $J$ is a symplectomorphism, since
\be
\omega(J\a,J\b) = \mu(J\a,\b) = \mu (\b,J\a) = \omega(\b,J^2\a) = -\omega(\b,\a) = \omega(\a,\b)
\ee
The set $(\ca F, \omega, J)$ defines a \emph{K\"ahler space}. 

Assuming that such a $J$ exists, define the \emph{annihilation} and \emph{creation} operators by
\be\label{aadagdef}
a_\a := \frac{\G_\a + i \G_{J\a}}{\sqrt{2}}\,\,,\quad a_\a^\dag := \frac{\G_\a - i \G_{J\a}}{\sqrt{2}}
\ee
Notice that while $a_\a$ and $a_\a^\dag$ are complex operators, they are built only out of proper observables: $J$ is a real map on $\ca F$, in the sense of preserving its real vector space structure, so $J\a \in \ca F$ is a legitimate label for $\G$.
From \eqref{QuantHeisen} we find
\ba
[a_\a, a_\b^\dag] &= \omega(\a, J\b) + i \omega(\a,\b) \no
&= \mu(\a, \b) + i \omega(\a,\b) \label{aadagCR}
\ea
and
\be
[a_\a, a_\b] = [a_\a^\dag, a_\b^\dag] = 0
\ee
Define the \emph{Fock vacuum} state $|\Om\ra$ such that
\be
a_\a|\Om\ra = 0 \,,\,\, \text{\emph{for all }} \a\in\ca F
\ee
and
\be
\la\Om|\Om\ra = 1 \,.
\ee

The \emph{regular 1-particle states} are then defined by
\be
|\a\ra := a_\a^\dag|\Om\ra \,,\,\, \text{\emph{for all }} \a\in\ca F
\ee
Using \eqref{aadagCR}, we conclude that
\be
\la\a|\b\ra = \la\Om|a_\a a_\b^\dag|\Om\ra = \mu(\a, \b) + i \omega(\a,\b)
\ee
This defines an inner product on the space of regular 1-particle states, which is positive-definite since $\la\a|\a\ra = \mu(\a, \a) \ge 0$.
Moreover, we see from \eqref{aadagdef} that
\be
a_{J\a}^\dag = i a_\a^\dag
\ee
so $J$ naturally defines an operator on this space,
\be\label{Ji}
J|\a\ra := |J\a\ra = a_{J\a}^\dag|\Om\ra = i a_\a^\dag |\Om\ra = i|\a\ra
\ee
which is simply ``multiplication by $i$''. 
The \emph{1-particle Hilbert space}, denoted by $\wt{\ca F}$, is then defined as the (real) completion of $\ca F$ in the norm
\be
|\!| \a |\!|_\mu^2 := \la\a|\a\ra = \mu(\a, \a)
\ee
which has a natural complex structure defined by $J$. That is, since $J$ has a unique bounded extension to $\wt{\ca F}$,\footnote{As $\mu$ is invariant under $J$, $\mu(J\a,J\b) = \mu(\a,\b)$, we have $|\!|J\a|\!|_\mu =|\!|\a|\!|_\mu$. Consequently, if $\a_n$ is a Cauchy sequence with respect to $|\!|\cdot|\!|_\mu$, $J\a_n$ is also a Cauchy sequence. Its extension therefore exists and is unique, given by $J(\lim_{n\to\infty}\a_n) := \lim_{n\to\infty} J\a_n$. The extension is bounded with norm $1$, because $|\!|J\a|\!|_\mu =|\!|\a|\!|_\mu$.} from \eqref{Ji} it must act globally as multiplication by $i$, so we can \emph{define} complex scalar multiplication by
\be
(a + ib) |\a\ra := |(a+bJ)\a\ra
\ee
for all $a,b\in \bb R$ and $\a \in \wt{\ca F}$, giving $\wt{\ca F}$ the desired complex Hilbert space structure.
As an operator
\be
J^2 = -1
\ee
where $1$ is the identity on $\wt{\ca F}$.
For notational simplicity, when the context is clear, we may write $|\a\ra$ just as $\a$, and then $J\a = i\a$.\footnote{This is compatible with the usual convention for complex inner products, where the second entry is linear and the first is antilinear:
\ba
\la \a| i\b\ra &= \la\a|J\b \ra = \mu(\a,J\b) + i\omega(\a,J\b) = i\left( \mu(\a,\b) + i\omega(\a,\b)\right) = i\la\a|\b\ra \no
\la i\a| \b\ra &= \la J\a|\b \ra = \mu(J\a,\b) + i\omega(J\a,\b) = - i\left( \mu(\a,\b) + i\omega(\a,\b)\right) = -i\la\a|\b\ra \nonumber
\ea}

Multi-particle states are defined by acting with multiple creation operators on the vacuum. In particular, $n$-particle states are given by
\be
|\a_1,\a_2,\ldots, \a_n\ra := a_{\a_1}^\dag a_{\a_2}^\dag\cdots a_{\a_n}^\dag |\Om\ra
\ee
The commutativity of creation operators among themselves gives the $n$-particle Hilbert space a \emph{symmetrized} tensor product structure, which we denote by
\be
\wt{\ca F}^n_{\otimes_\text{sym}} 
\ee
We find from \eqref{aadagCR} that inner products on $\wt{\ca F}^n_{\otimes_\text{sym}}$ are computed by ``Wick contractions''. For example,
\be
\la \a_1, \a_2|\b_1,\b_2\ra = \la \a_1|\b_1\ra \la \a_2 | \b_2\ra + \la \a_1|\b_2\ra \la \a_2 | \b_1\ra
\ee
It is also useful to write down the action of creation and annihilation operators on $n$-particle states. We have
\ba
a_\b^\dag |\a_1,\a_2,\ldots, \a_n\ra &= |\b, \a_1,\a_2,\ldots, \a_n\ra \label{adagaction}\\
a_\b |\a_1,\a_2,\ldots, \a_n\ra &= \la \b|*\ra |\a_1,\a_2,\ldots, \a_n\ra \label{aaction}
\ea
where $\la\b| *\ra$ is an operator from $\wt{\ca F}^n_{\otimes_\text{sym}}$ to $\wt{\ca F}^{n-1}_{\otimes_\text{sym}}$ which acts, for example, on $3$-particle states by
\be
\la \b|*\ra |\a_1,\a_2,\a_3\ra := \la \b|\a_1\ra |\a_2,\a_3\ra + \la \b|\a_2\ra |\a_1,\a_3\ra + \la \b|\a_3\ra |\a_1,\a_2\ra
\ee
The full Hilbert space is then given by the direct sum over all $n$-particle states (and the vacuum),
\be\label{FullHilbertGen}
\ca H := \bb C \oplus \wt{\ca F} \oplus \wt{\ca F}^2_{\otimes_\text{sym}} \oplus \cdots = \bigoplus_{n\ge 0} \wt{\ca F}^n_{\otimes_\text{sym}}
\ee
where $\wt{\ca F}^0_{\otimes_\text{sym}} := \bb C$ is identified with the vacuum space, and naturally $\wt{\ca F}^1_{\otimes_\text{sym}} = \wt{\ca F}$.

The shear-news operator can be expressed in terms of the creation and annihilation operators as
\be\label{Shearnewsadaga}
\G_\a = \frac{a_\a^\dag + a_\a}{\sqrt{2}}
\ee
By an application of the Baker-Campbell-Hausdorff formula, the Weyl operator can then be written as
\be
W_\a = e^{-i\G_\a} = e^{-|\!|\a|\!|_\mu^2/4} e^{-ia_\a^\dag/\sqrt{2}} e^{-ia_\a/\sqrt{2}}
\ee
so its vacuum expectation value is purely Gaussian, determined only by $\mu$,
\be\label{Wvacuumcorr}
\la\Om| W_\a |\Om\ra = e^{-|\!|\a|\!|_\mu^2/4}
\ee
In fact, $\mu$ is the only information beyond $\omega$ appearing in the quantization. Using the commutation relations, all the $n$-point vacuum correlations of shear-news functions is determined by that information, encoded in the 2-point correlator
\be
\la\Om|\G_\a \G_\b|\Om\ra = \frac{1}{2} (\mu(\a,\b) + i \omega(\a,\b))
\ee
This is characteristic of \emph{quasifree representations} (or, in the algebraic language, GNS representations constructed from a quasifree state) \cite{Derezinski2006}. 
It is worth mentioning that, from this perspective, the assumption of $J$ being a continuous map from $\ca F$ into itself is unnecessarily restrictive. Instead of supplying the complex structure, one might directly supply $\mu$, satisfying the inequality
\be
|\omega(\a,\b)|^2 \le \mu(\a,\a) \mu(\b,\b)
\ee
As before, one can complete $\ca F$ into $\wt{\ca F}$ with respect to the norm induced from $\mu$. The representation is irreducible if $\mu$ defines a \emph{pure vacuum state}, in which case $\mu$ and $\omega$ define a complex structure $J$ on $\wt{\ca F}$, giving it a complex Hilbert space structure \cite{KhavkineMoretti2015}. The important point is that $J$ needs not to descend to a map on $\ca F$. We will not consider this possibility in this paper, but allow it in Part II \cite{AndradeNullInfinityII}.

To summarize, the Fock quantization associated with the algebra $\scr U$ is based on \emph{finding a complex structure $J$ on $\ca F$ compatible with $\omega$}, which then defines a positive-definite symmetric form $\mu$ on $\ca F$. The (real) completion with respect to the associated norm yields $\wt{\ca F}$, which has a natural complex Hilbert space structure derived from $J$. The 1-particle Hilbert space is then identified with $\wt{\ca F}$, from which the full Hilbert is constructed as a direct sum over all multi-particle tensor product spaces.
A Fock quantization is ``fully successful'' if it is possible to choose $J$ such that all properties 1-5 listed in Sec.~\ref{SubsecGenReq} are satisfied.

\subsection{On the (non)existence of translation-invariant states}
\label{SubsecNoTIFock}

A natural question is whether a preferred Fock vacuum could be selected by the requirement that it is translation invariant, as it is customary to demand for a standard quantum field theory in the Minkowski bulk. The BMS group of asymptotic symmetries at null infinity contains a natural 4-dimensional subgroup of global translations. In particular, global time translations are described classically in Sec.~\ref{SecTimeTranslations}. 
We will show here that there is no complex structure $J$ on $\ca F$ which defines a time-translation invariant Fock vacuum. 
In fact, we will show that the result extends
well beyond Fock quantization, revealing that
the Weyl algebra associated with $\scr U$ admits no regular
time-translation-invariant state.
We will argue that this result is not fundamentally problematic from the internal perspective of the radiative degrees of freedom at null infinity, although it may potentially lead to difficulties in connecting this asymptotic theory with the bulk theory, say in the construction of a S-matrix.

The Hamiltonian generating global time translations is given by the total Bondi flux.
The quantization of relation \eqref{BondiFluxAction} gives
\be\label{Hcom}
[H, \G_\a] = i\G_{\pu\a}
\ee
Assuming that $H$ is a self-adjoint operator, its exponential
\be
U(t) := e^{-iHt}
\ee
is unitary and generates finite time translations. It acts on shear-news functions by
\be
U^\dag(t)\G_\a U(t) = \G_{\ca T_t\a}
\ee
where $\ca T_t\a = T_{-t}\a$.
Similarly, on Weyl operators, 
\be\label{TimeTransW}
U^\dag(t)W_\a U(t) = W_{\ca T_t\a}
\ee
This is the natural quantization of the symplectomorphism induced by $(u,\ang) \mapsto (u+t,\ang)$. In fact, the existence of a strongly continuous curve of unitary operators $t\mapsto U(t)$ satisfying \eqref{TimeTransW} is the defining condition for a regular unitary implementation of global time translations. 

Now suppose that the Fock vacuum is invariant, up to a phase, under time translations,
\be
U(t)|\Om\ra = e^{i\theta(t)}|\Om\ra
\ee
It follows from \eqref{TimeTransW} and the vacuum Weyl dispersion \eqref{Wvacuumcorr} that
\be
e^{-|\!|\a|\!|_\mu^2/4} = \la\Om| W_\a |\Om\ra = \la\Om|U^\dag(t) W_\a U(t) |\Om\ra = \la\Om| W_{\ca T_t\a} |\Om\ra = e^{-|\!|\ca T_t\a|\!|_\mu^2/4}
\ee
Thus, the norm must be translation invariant
\be
|\!|\ca T_t\a|\!|_\mu = |\!|\a|\!|_\mu
\ee
for all $t\in\bb R$. 
Applying this to $\a + \b$,
\be
\mu(\ca T_t(\a+\b), \ca T_t(\a+\b)) = \mu(\a+\b, \a+\b)
\ee
and using the bilinearity and symmetry of $\mu$ gives
\be
\mu(\ca T_t\a, \ca T_t\b) = \mu(\a,\b)
\ee
showing that $\mu$ must be translation invariant.
Now, expressing this relation in terms of $\omega$ and using the fact that $\ca T_t$ is a symplectomorphism, yields
\be
\omega(\a, \ca T_{-t}J\ca T_t\b) = \omega(\a, J\b)
\ee
Finally, using the non-degeneracy of $\omega$ implies
\be
J\ca T_t = \ca T_t J
\ee
revealing that the complex structure must itself be translation invariant.
Differentiating in $t$ yields
\be
[J, \pu] = 0
\ee
as a relation on $\ca F$.

Note that the invariance of $J$ implies that the submanifold of $\ca F$ fixed by translations must be invariant under the action of $J$. That is, let $\text{Fix}(\ca F; \ca T) \subset \ca F$ be the subset of points in $\ca F$ invariant under $\ca T_t$ for all $t$. If $\a \in  \text{Fix}(\ca F; \ca T)$, then
\be
\ca T_t (J\a) = J \ca T_t\a = J\a
\ee
so $J\a \in \text{Fix}(\ca F; \ca T)$. 
The only elements of $\ca F$ invariant under all time translations are $u$-independent functions,
\be
\text{Fix}(\ca F; \ca T) := \{ c \in \ca F, \text{\emph{such that }} \pu c = 0 \}
\ee
These correspond precisely to memory observables. Thus, $J$ must act \emph{internally} on the subalgebra of memory observables. 
But this leads to a problem, since memory observables commute among themselves. More explicitly, for any $c \in \text{Fix}(\ca F; \ca T)$ we have
\be
\mu(c,c) = \omega(c, Jc) = 0
\ee
showing that $\mu$ would be degenerate, and thus not positive-definite. 
The conclusion is that there is no translation-invariant complex structure on $\ca F$ compatible with $\omega$, and consequently any Fock vacuum defined by a compatible complex structure will not be translation invariant.

The non-existence of a translation-invariant Fock
vacuum is a manifestation of a much more general,
representation-independent obstruction.
Namely, the Weyl algebra admits no regular time-translation-invariant state:\footnote{A state $\varpi$ on a unital $C^*$-algebra
$\scr A$ is a complex-linear map $\scr A\to\bb C$
satisfying positivity, $\varpi(A^*A)\geq 0$,
and normalization, $\varpi(1)=1$.
A state on the Weyl algebra associated with
$\scr U$ is said to be regular if the function
$s\mapsto\varpi(W_{s\a})$, $s\in\bb R$, is
continuous for every $\a\in\ca F$.
This condition is equivalent to strong continuity
of the one-parameter unitary groups
$s\mapsto W_{s\a}$ in the associated GNS
representation.
The state is invariant under a time translation
$\ca T_t$ if $\varpi(W_{\ca T_t\a})=\varpi(W_\a)$
for all $\a\in\ca F$.}
\begin{theorem}\label{TheoremNoRegTIstate}
The Weyl algebra associated with $\scr U$
admits no regular state invariant under global
time translations.
More specifically, any state $\varpi$ on the
Weyl algebra invariant under a non-trivial
global time translation is non-regular along
every direction $\a\in\ca F$ with $\a_+\ne \a_-$, in the sense that
$s\mapsto\varpi(W_{s\a})$ is discontinuous at
$s=0$.
\end{theorem}
\begin{proof}
See App.~\ref{PTheoremNoRegTIstate}.
\end{proof}
Note that this theorem makes no assumption about
the particular representation of the Weyl algebra.
In particular, it does not assume Fock quantization,
irreducibility, separability of the Hilbert space,
or positivity of the Hamiltonian.
It does not even assume that time translations
admit a strongly continuous unitary implementation.\footnote{For a related result in asymptotic electrodynamics, assuming invariance under spacetime translations and the spectrum condition, see \cite{Herdegen1998}.}
In fact, it reveals the crucial role played
by Goldstone probes in the obstruction to the
existence of time-translation-invariant states.
Namely, in any such state, none of the Goldstone
probes can be regularly realized as a self-adjoint
operator in the associated GNS representation.
The obstruction is therefore intrinsic to the
structure of the proper observable algebra,
rather than a consequence of a particular
quantization prescription.

An immediate consequence is that, in any regular
representation of the Weyl algebra admitting a
unitary implementation of global time
translations, there can be no
time-translation-invariant normal states (i.e., states represented by density matrices), since any such state would define a regular state on the Weyl algebra.
In particular, if the unitary implementation is strongly continuous, the self-adjoint time-evolution Hamiltonian $H$ cannot have
any point spectrum. That is, $H$ has no normalizable
eigenstates, since any such eigenstate $|E\ra$
would define a time-translation-invariant regular
state, $\varpi_E(\scr O) = \la E|\scr O |E\ra$.

The situation is very reminiscent of the case of a free particle on the line. In that case, the Hamiltonian is $H = p^2/2m$, so the classical vacuum is degenerate: particles with minimal energy have $p=0$, but they can be resting at any position $x$. Nonetheless, upon quantization, the Hamiltonian is a perfectly well-defined self-adjoint operator, with spectrum $[0, \infty)$, despite having no (normalizable) eigenstates. In particular, a state with zero energy would require the wavefunction to be supported exactly at $p=0$, which is not square-integrable. 
Similarly, in the Ashtekar-Streubel phase space, the classical generator of global time translations is the total Bondi flux, which according to \eqref{BondiFlux} is given by $H \sim \int_\scri |N|^2$. The classical vacuum is again degenerate, requiring the news to vanish, but allowing the shear to be any $u$-independent purely electric function. In particular, a classical configuration with zero energy must have exactly zero memory. As we shall see in the quantization, quantum states are represented by wavefunctions on a space of ``memory configurations'' and a wavefunction with exactly zero memory is not normalizable. Nevertheless, this does not prevent a regular unitary implementation of time translations. In fact, in Part II we will show that a self-adjoint Hamiltonian can be constructed, but it has a purely continuous spectrum $[0, \infty)$, like the free particle on the line. 
This suggests that the non-existence of time-translation-invariant states is natural from the perspective of the asymptotic quantum theory, while not guaranteeing that no issues would arise in attempting to connect this theory with the bulk. 
In any case, the conclusion is that there is no justification for narrowing the search of quantization schemes based on the hope of having a translation-invariant state, as that is impossible without giving up regularity.\footnote{In fact, an additional consequence of the theorem is that, upon relaxing regularity, a time-translation-invariant state would lead to a \emph{nonseparable} GNS representation. The proof establishes that, for any $\a\in \ca F$ with $\a_+\ne\a_-$, there exists $\delta > 0$ such that $\varpi(W_{s\a}) = 0$ for $|s| \in (0,\delta)$. If $|\Om_\varpi\ra$ is the GNS state corresponding to $\varpi$, the normalized states $|\Psi_s\ra := W_{s\a}|\Om_\varpi\ra$ have inner product $\la\Psi_{s'}|\Psi_{s}\ra = \varpi(W_{-s'\a}W_{s\a}) = \varpi(W_{(s-s')\a})$. Thus, for an uncountable number of choices $s,s' \in (0,\delta)$, these states are orthogonal. A Hilbert space with an uncountable family of normalizable orthogonal states cannot be separable.}

\section{Quantum representation with memory}
\label{SecQuantumRep}

In this section we will construct a particular Fock quantization of the algebra $\scr U$. The quantization provides a strongly continuous, irreducible unitary representation of the Weyl algebra \eqref{Weylalg}, satisfying conditions \eqref{Weylalgcond}, on a separable Hilbert space in which memory is a well-defined observable that is not superselected.

\subsection{Symplectic splitting}
\label{SubsecSympSplit}

We have argued that a standard construction of a complex structure on $\ca F$, based on Fourier decomposition, would not work due to the fact that functions in $\ca F$ can have non-zero endpoint limits. The natural way to proceed is to notice that any function $\a \in \ca F$ can be decomposed into a function with zero endpoint limits (falling off at least as fast as $1/|u|^\veps$ as $u\to\pm\infty$) plus two functions on $\ca E$ encoding the values of $\a_+$ and $\a_-$,
\[
\a = \text{\emph{``function with zero endpoint limits''}} + \text{\emph{``two functions encoding $\a_\pm$''}}
\]
The space $\ca F$ is thus (non-canonically) isomorphic to
\be
\ca F \simeq \ca R \oplus \ca S
\ee
where
\be\label{caRdef}
\ca R := \left\{ \r \in \ca F\,,\,\, \text{\emph{with }} \r_+ = \r_- = 0 \right\}
\ee
will be referred to as the \emph{neutral sector}, and
\be
\ca S := \ca E \oplus \ca E
\ee
will be called the \emph{endpoint sector}.\footnote{It could be tempting to import the standard terminology from the literature \cite{Bousso:2017dny,FlanaganShehzad2023} and call these the ``hard'' and ``soft'' sectors, respectively. However, we find that such a terminology would be misleading since the neutral sector contains functions with frequencies arbitrarily close to zero and, as we will see, the endpoint sector cannot consist only of functions with zero frequencies. \label{softhardfn}}
If it is possible to choose this decomposition in such a way that the symplectic form splits orthogonally between the neutral sector and the endpoint sector, in the sense that
\be\label{sympsplitgeniso}
(\ca F, \omega) \simeq (\ca R, \omega_0) \oplus \left( \ca S, \omega_S \right)
\ee
is an isomorphism between symplectic spaces, we can then construct a complex structure on each sector separately. That is, if $J_0$ is a complex structure on $\ca R$ compatible with $\omega_0$, and $J_S$ is a complex structure on $\ca S$ compatible with $\omega_S$, then 
\be
J := J_0 \oplus J_S
\ee
is a complex structure on $\ca F$ compatible with $\omega$. The advantage is that $J_0$ can then be chosen in the standard way, based on the Fourier decomposition between positive and negative frequencies, leaving us only with a separate task of constructing $J_S$ on the endpoint sector.

The neutral sector is naturally identified with the space of functions with zero endpoint values, as defined in \eqref{caRdef}. However, as we shall see, its embedding into $\ca F$ as a symplectically orthogonal factor is not canonically determined. 
On the other hand, $u$-independent functions, corresponding to memory observables, must unambiguously belong to the endpoint sector. They span a space isomorphic to $\ca E$, half of $\ca S$. The other half must necessarily correspond to Goldstone probes, since they are precisely the observables that do not commute with memory. But, as emphasized in Sec.~\ref{SecMemoryGoldstone}, there is no canonical subspace of Goldstone probes isomorphic to $\ca E$. Any $\a$ with $\a_+ \ne \a_-$ defines a Goldstone probe, so $\a + f$ also defines a Goldstone probe for every $f\in \ca R$.
In view of this, we introduce the notion of a \emph{Goldstone section}
\begin{definition}
The map $\Delta : \ca F \to \ca E$ defined by
\be
\Delta\a := \a_+ - \a_-
\ee
gives $\ca F$ the structure of a vector bundle over $\ca E$. 
A continuous linear global section of this bundle,
\be
\scr G : \ca E \to \ca F
\ee
satisfying $\Delta \circ \scr G = \textrm{Id}_{\,\ca E}$, is called a ``Goldstone section''.
\end{definition}
\noindent
Note that a Goldstone section selects a particular linear subspace of Goldstone probes isomorphic to $\ca E$.  
We take that it counts as an artificial ``auxiliary structure'' in the sense of requirement 2 (Sec.~\ref{SubsecGenReq}), so while it can be used in the quantization, ideally the resulting quantum theory should be independent of it.
Introducing a smooth real function $\chi :\bb R \to \bb R$ satisfying
\be
\chi_- = 0 \,,\quad \chi_+ = 1
\ee
with $\pu\chi$ compactly supported, defines a particularly simple Goldstone section
\be
\scr G_\chi(\gc)(u,\ang) := \chi(u)\gc(\ang)
\ee
where $\gc \in \ca E$. We call $\scr G_\chi$ a \emph{Goldstone $\chi$-section}. (More generally, the endpoint conditions can be relaxed to $\chi_+ \ne \chi_-$, as we will consider in Sec.~\ref{SecChangeGsec}.)

Any $\a\in \ca F$ can be uniquely decomposed with respect to this section as
\be\label{alphadecomp}
\a = \a_0 + \a_- + (\a_+ - \a_-)\chi
\ee
where $\a_0 \in \ca R$. 
In this way, $\a_-$ corresponds to a memory observable and $(\a_+ - \a_-)\chi$ to a selected Goldstone probe. However, this decomposition is not symplectically orthogonal since the Goldstone probes generally do not commute with neutral functions. In fact, note that
\ba
\omega(\a,\b) &= \omega(\a_0 + \a_- + \Delta\a\,\chi, \b_0 + \b_- + \Delta\b\,\chi) \no
&= \omega(\a_0, \b_0) \no
&\quad +\omega(\a_-, \Delta\b\,\chi) + \omega(\Delta\a\,\chi, \b_-) \no
&\quad + \omega(\a_0, \Delta\b\,\chi) + \omega(\Delta\a\,\chi, \b_0) \label{omegapresplit}
\ea
where we have used that $\omega(\a_-, \b_-) = 0$, $\omega(\a_0,\b_-) = \omega(\a_-, \b_0) = 0$ and, following from the reality of $\chi$, $\omega(\Delta\a\,\chi, \Delta\b\,\chi) = 0$.
But, crucially, $\omega(\a_0, \Delta\b\,\chi)$ and $\omega(\Delta\a\,\chi, \b_0)$ are generally non-zero.

To see how to ``reorganize'' this decomposition in a symplectically orthogonal way, let us evaluate each term in \eqref{omegapresplit} explicitly.
If $c$ is $u$-independent and $\varphi \in \ca E$, we have
\be
\omega(c, \varphi\chi) = 4\pi (c, \varphi)_S
\ee
where
\be\label{innerprodS}
(\varphi_1| \varphi_2)_S := \int_S\!\eps_S\, \ol{\varphi_1}\,\varphi_2
\ee
is a  real inner product on $\ca E$.\footnote{It is real-valued because, for $\varphi_1, \varphi_2 \in \ca E$, there exists real scalars $s_1$ and $s_2$ such that $\varphi_1 = \eth^2s_1$ and $\varphi_2 = \eth^2s_2$. Then, integrating by parts on the sphere,
\[
(\varphi_1| \varphi_2)_S = \int_S\!\eps_S\, \bar\eth^2s_1\,\eth^2s_2 = \int_S\!\eps_S\, s_1\bar\eth^2\eth^2s_2 = \int_S\!\eps_S\, s_1\eth^2\bar\eth^2s_2 = \int_S\!\eps_S\, \ol{s_1\bar\eth^2\eth^2s_2} = \ol{(\varphi_1| \varphi_2)_S}
\]
where we used that $\eth^2\bar\eth^2 = \bar\eth^2\eth^2$ when acting on scalar functions. It is symmetric for $(\varphi_2| \varphi_1)_S = (\ol{\varphi_1}| \ol{\varphi_2})_S = \ol{(\varphi_1| \varphi_2)_S}= (\varphi_1| \varphi_2)_S$. It is also non-degenerate and positive, $(\varphi| \varphi)_S = \int_S\!\eps_S\,|\varphi|^2 \ge 0$.}
Also, if $f \in \ca R$, we get
\be
\omega(f, \varphi\chi) = 8\pi \re\!\int_S\!\eps_S\, \ol\varphi \int\!du\,f \pu\chi
\ee
Now define the map $\kappa : \ca R \to \ca E$ by
\be
\kappa(f) := P_{\ca E} \int\!du\, f\pu\chi
\ee
where $P_{\ca E}$ is the projector onto purely electric spin-2 functions. 
Then,
\be
\omega(f, \varphi\chi) = 8\pi (\kappa(f)|\varphi)_S 
\ee
which follows from the fact that, for any spin-2 function $\eta$ on the sphere, $\re\!\int_S\eps_S\,\ol\varphi \eta = \re\!\int_S\eps_S\,\ol\varphi \left(P_{\ca E} \eta + (1-P_{\ca E})\eta\right) = \re\!\int_S\eps_S\,\ol\varphi P_{\ca E}\eta = (\varphi| P_{\ca E}\eta)_S$.
Plugging these results into \eqref{omegapresplit}, we obtain
\be\label{omegasplit}
\omega(\a,\b) = \omega(\a_0, \b_0) + 4\pi \big[ (\a_- + 2\kappa(\a_0)| \Delta\b)_S - (\Delta\a| \b_- + 2\kappa(\b_0))_S \big] 
\ee
This expression already reveals what is the appropriate decomposition. To make it more evident, define the map $R : \ca F \to \ca R$ by
\be
R\a := \a_0 = \a - \a_- - (\a_+ - \a_-)\chi
\ee
and the map $E : \ca F \to \ca E$ by
\be\label{Edef}
E\a := \a_- + 2\kappa(R\a)
\ee
Then
\be\label{omegasplit2}
\omega(\a,\b) = \omega(R\a, R\b) + 4\pi \big[ (E\a| \Delta\b)_S - (E\b| \Delta\a)_S \big] 
\ee
confirming that $\ca I := (R; E, \Delta)$ implements the isomorphism $\ca F \to \ca R \oplus (\ca E \oplus \ca E)$,
\be\label{Fsympdecomp}
\alpha \mapsto \ca I \a := (R\a; E\a, \Delta\a)
\ee
in such a way that $\ca R$ and $\ca E \oplus \ca E$ are symplectically orthogonal. 
We will call $R\a$ the \emph{neutral component}, $E\a$ the \emph{memory component}, and $\Delta\a$ the \emph{Goldstone component} of $\a$. 
The inverse map, $\ca R \oplus (\ca E \oplus \ca E) \to \ca F$, reads
\be
(\r; \mc,\gc) \mapsto \a = \r + \mc  - 2\kappa(\r) + \chi \gc
\ee
In the appropriate context, we will typically use the symbols $\r$, $\mc$ and $\gc$ to denote neutral, memory and Goldstone components, respectively.

To connect with the notation anticipated in \eqref{sympsplitgeniso}, let $\omega_0$ be the symplectic form on $\ca R$ defined by
\be
\omega_0(\r_1,\r_2) := \omega(\r_1,\r_2) 
\ee
where $\r_1,\r_2 \in \ca R \subset \ca F$,
and $\omega_S$ be the symplectic form on $\ca S = \ca E \oplus \ca E$ defined by
\be\label{omegaSdef}
\omega_S\big((\mc_1, \gc_1),(\mc_2, \gc_2)\big) := 4\pi \big[ (\mc_1| \gc_2)_S - (\mc_2| \gc_1)_S \big] 
\ee
where $(\mc_1, \gc_1),(\mc_2, \gc_2) \in \ca E \oplus \ca E$.
Formula \eqref{omegasplit2} then reads simply
\be\label{omegasplit3}
\omega(\a,\b) = \omega_0(R\a, R\b) + \omega_S\big((E\a, \Delta\a),(E\b, \Delta\b)\big)
\ee
In this manner, we have
\be
\omega = \omega_0 \oplus \omega_S
\ee
according to the decomposition $\ca F \simeq \ca R \oplus \ca S$ realized by \eqref{Fsympdecomp}.

\subsection{Neutral sector}
\label{SubsecNeutral}

With $\ca F$ decomposed into two independent sectors, we now focus on the neutral sector $\ca R$. The same Fock construction described in Sec.~\ref{subsecFock} applies for $\ca R$. We denote elements of $\ca R$, or its Hilbert space completion $\wt{\ca R}$, by $\r$.
We use a subscript ``$0$'' to describe ``neutral'' objects, such as $J_0$ for the complex structure, $\mu_0$ for the associated symmetric form, etc. States are denoted with double angular brackets, such as $|\Om_0\rra$ for the Fock vacuum, $|\r\rra$ for 1-particle states, etc. 
As mentioned before, $J_0$ can be taken as the standard complex structure on $\ca R$, based on Fourier decomposition into positive and negative frequency modes \cite{Ashtekar:2014zsa}. In fact, this is the only natural choice based on the assumption that the neutral Fock vacuum is time translation invariant, which is now possible since functions on $\ca R$ have vanishing endpoint values.\footnote{For related uniqueness results under a positive-energy assumption, see \cite{Kay1979} for linear Bose fields and \cite{Moretti2006} for a scalar field at null infinity.}

A very similar argument to the one used in Sec.~\ref{SubsecNoTIFock} establishes that, if the neutral Fock vacuum $|\Omega_0\rra$ is time translation invariant, then $[J_0, \pu] = 0$. 
The \emph{neutral 1-particle Hamiltonian} $h$, generating time translations on the neutral 1-particle Hilbert space, acts on regular states ($\r \in \ca R$) as
\be
h|\r\rra := i |\pu \r\rra
\ee
Using that the complex structure acts as multiplication by $i$, in the sense that $i|\r\rra = |J_0\r\rra$, we can write 
\be\label{hJpu}
h = J_0\pu
\ee
as an operator acting directly on $\ca R$.
It is positive
\be
\mu_0(\r, h\r) = \omega_0(\r, J_0h\r) = - \omega_0(\r,\pu\r) = 8\pi \int\!\eps_\scri\,|\pu \r|^2 \ge 0
\ee
and symmetric with respect to $\mu_0$, 
\be
\mu_0(\r_1, h\r_2) = \mu_0(h\r_1, \r_2)
\ee
In fact, it extends to a self-adjoint operator on $\wt{\ca R}$, as the generator of a strongly continuous unitary group implementing time translations.
Squaring relation \eqref{hJpu}, and using that $J_0$ commutes with $\pu$, gives
\be
h^2 = - \pu^2
\ee
Due to the uniqueness of the square root, and the positivity of $h$, we have
\be
h = \sqrt{-\pu^2}
\ee
Multiplying \eqref{hJpu} by $J_0$ gives $J_0 h = - \pu$. So, away from the kernel of $h$, which is equal to the kernel of $\pu$, we have
\be\label{J0predef}
J_0 = - \pu (-\pu^2)^{-1/2}
\ee
Note that while the kernel of $\pu$ is trivial in $\ca R$, it is not a priori obvious that it remains trivial in the completion $\wt{\ca R}$. Moreover, the spectrum of $\sqrt{-\pu^2}$ contains values arbitrarily close to zero, meaning that its inverse will be unbounded and therefore not defined on all of $\wt{\ca R}$. 
Nevertheless, we can prove that the right-hand side of \eqref{J0predef} defines a bounded operator on $\wt{\ca R}$, which uniquely determines $J_0$.

First, define the \emph{Hilbert transform} $\scr H$ \cite{King2009} by
\be\label{HilbertTrans}
(\scr H\r)(u) := \frac{1}{\pi} \text{P.V.}\int\!du'\, \frac{\rho(u')}{u - u'} 
\ee
where we have suppressed the angular variable in $(u,\ang)$ and $(u',\ang)$, as we will often do hereafter.
The Fourier transform gives
\be\label{HilbertTransF}
\wh{\scr H\r}(k) = - i\, \sgn(k) \wh\rho(k)
\ee
where, again, the angular variable in $(k,\ang)$ is suppressed.
It is worth noting that the value of the sign function at $k=0$ is conventional, while $\wh\r(0)$ need not be defined since $\rho$ is not generally integrable. This is not problematic since the inverse Fourier transform of $\wh\r(k)$ does not depend on $\wh\r(0)$, which can be seen as follows. Let $\r_1, \r_2 \in \ca R$ have Fourier transforms $\wh\r_1$ and $\wh\r_2$, respectively, satisfying $\wh\r_1(k) = \wh\r_2(k)$ for all $k\ne 0$. Then, as a distribution, $\wh\r_2 - \wh\r_1$ is supported at $0$. The only distribution supported at zero is a \emph{finite} linear combination of $\delta(k)$ and its derivatives (see Theorem~2.3.4 of \cite{Hormander2003}). The inverse Fourier transform then gives that $\r_2 - \r_1$ is a polynomial in $u$. However, $\lim_{u\to\pm\infty}(\r_2 - \r_1) = 0$ and the only polynomial that vanishes as $u\to\pm\infty$ is the zero polynomial. Therefore, $\r_1 = \r_2$.

We have the following result:
\begin{theorem}\label{TheoremUniqueJ0}
The unique time-translation-invariant complex structure $J_0$ on $\ca R$, compatible with $\omega_0$,  is given by
\be
J_0 = \scr H
\ee
where $\scr H$ is the Hilbert transform defined in \eqref{HilbertTrans}. The Hilbert transform is a continuous automorphism of $\ca R$ provided that $0<\veps<1$, as assumed in \eqref{vepsassump}.
\end{theorem}
\begin{proof}
See App.~\ref{PTheoremUniqueJ0}.
\end{proof}

Let us now construct the neutral 1-particle Hilbert space explicitly. For $\r_1, \r_2 \in \ca R$, we have, using the Fourier-transformed expression for $\omega_0$ given in \eqref{omega0F}, that
\ba
\mu_0(\r_1, \r_2) &= \omega_0(\r_1, J_0\r_2) \no
&= -8\pi\,\im\!\int\!\wh\eps_\scri\, k\, \ol{\wh\rho_1(k)} \wh{\scr H\rho_2}(k) \no
&= -8\pi\,\im\!\int\!\wh\eps_\scri\, k\, \ol{\wh\rho_1(k)} (-i\,\sgn(k))\wh{\rho_2}(k) \no
&= 8\pi\,\re\!\int\!\wh\eps_\scri\, |k|\, \ol{\wh\rho_1(k)} \wh\rho_2(k) \label{mu0eval}
\ea
The inner product then reads
\ba
\lla \r_1|\r_2\rra &= \mu_0(\r_1, \r_2) + i\omega_0(\r_1, \r_2) \no
&= 4\pi \int\!\wh\eps_\scri\, (|k|-k)\, \ol{\wh\rho_1(k)} \wh\rho_2(k) + 4\pi \int\!\wh\eps_\scri\, (|k|+k)\, \wh\rho_1(k) \ol{\wh\rho_2(k)} \no
&= 8\pi \int\!\epsF\, k\left( \ol{\wh\rho_1(-k)} \wh\rho_2(-k) + \wh\rho_1(k) \ol{\wh\rho_2(k)} \right) \label{r1r20}
\ea
where 
\be
\int\!\epsF := \int_S\!\eps_S\!\int_0^\infty\! dk
\ee
It is convenient to define the ``positive frequency space'' associated with $\scri$ as
\be
\wh\scri_+ \simeq \bb R^+ \times S^2
\ee
whose points are denoted by $(k,\ang)$, with $k>0$. Then, $\epsF = dk \wedge \eps_S$ is simply the volume form on $\wh\scri_+$.
Formula \eqref{r1r20} reveals that the Hilbert space completion of $\ca R$ is naturally isomorphic to
\be
\wt{\ca R} \simeq L^2\big(\wh\scri_+, \bb C_2; \epsF\big) \oplus  L^2\big(\wh\scri_+, \bb C_{-2}; \epsF\big)
\ee
realized by the map $\Upsilon_0 : \wt{\ca R} \to L^2\big(\wh\scri_+, \bb C_2; \epsF\big) \oplus  L^2\big(\wh\scri_+, \bb C_{-2}; \epsF\big)$
\be
\Upsilon_0\r(k) := \sqrt{8\pi k} \big( \wh\r(-k), \ol{\wh\r(k)} \big)
\ee
with $k>0$.\footnote{The map $\Upsilon_0$ has dense image, since the
positive- and negative-frequency components of
$\wh\r$ can be independently chosen to be smooth
functions compactly supported away from $k=0$.}
Note that the complex structure on $\wt{\ca R}$ is compatible with the native complex structure of $L^2\big(\wh\scri_+, \bb C_2; \epsF\big) \oplus  L^2\big(\wh\scri_+, \bb C_{-2}; \epsF\big)$, in the sense that
\ba
\Upsilon_0(J_0\r)(k) &= \sqrt{8\pi k} \big( \wh{J_0\r}(-k), \ol{\wh{J_0\r}(k)} \big) \no
&= \sqrt{8\pi k} \big( -i\,\sgn(-k) \wh{\r}(-k), \ol{-i\,\sgn(k)\wh{\r}(k)} \big) \no
&= i\sqrt{8\pi k} \big( \wh{\r}(-k), \ol{\wh{\r}(k)} \big) \no
&= i\Upsilon_0\r(k)
\ea
This gives a full characterization of the neutral 1-particle Hilbert space, together with a natural realization of 1-particle states,
\be
|\r\rra \,\,\longleftrightarrow\,\, \Upsilon_0\r
\ee
It also gives the interpretation that neutral 1-particle states are parametrized by the negative frequency parts of $\r$ and $\ol\r$, since 
\be
\big( \wh\r(-k), \ol{\wh\r(k)} \big) = \big( \wh\r(-k), \wh{\ol\r}(-k) \big)
\ee
and $k>0$. Note that those are negative frequency parts of the \emph{smearing parameter} (i.e., the neutral component of $\a$ in $\G_\a$), so this is equivalent, by duality, to saying that 1-particle states are created by acting with positive-frequency modes of the \emph{field} on the vacuum.

The neutral Hilbert space is then given by
\be\label{FullHilbert0}
\ca H_0 := \bigoplus_{n\ge 0} \wt{\ca R}^n_{\otimes_\text{sym}}
\ee
where $\wt{\ca R}^0_{\otimes_\text{sym}} = \bb C$ corresponds to the neutral vacuum space.
We define neutral creation and annihilation operators, $b_\r^\dag$ and $b_\r$, analogously to \eqref{adagaction} and \eqref{aaction}, by
\ba
b_\r^\dag |\r_1,\r_2,\ldots, \r_n\rra &= |\r, \r_1,\r_2,\ldots, \r_n\rra \label{ndagaction}\\
b_\r |\r_1,\r_2,\ldots, \r_n\rra &= \lla \r|*\rra |\r_1,\r_2,\ldots, \r_n\rra \label{naction}
\ea
with $\rho \in \wt{\ca R}$.
We also define \emph{neutral field operators}, analogously to \eqref{Shearnewsadaga}, by
\be
\Phi_\rho := \frac{b_\rho^\dag + b_\rho}{\sqrt{2}}
\ee
with $\rho \in \wt{\ca R}$.
The field operators are initially defined on finite-particle states, and being essentially self-adjoint on that domain \cite{Derezinski2006}, can be subsequently identified with their self-adjoint closures on the full Hilbert space.

It is worth noting that if $\a \in \ca F$ has zero endpoint limits, so $\a = R\a \in \ca R$,  then $\Phi_\a$ describes
the action of $\G_\a$ on the neutral sector.
However, $\G_\a$ is \emph{not} equal to $\Phi_\a \otimes 1$, i.e., the direct extension of $\Phi_\a$ to $\ca H = \ca H_0 \otimes \ca H_S$. The reason is that, according to the map in \eqref{Fsympdecomp}, we have $\a \mapsto (\a, 2\kappa(\a), 0)$, so while $\a$ has a neutral component equal to $\a$, it generally also has a memory component. Thus, even if $\a$ has zero endpoint limits, $\G_\a$ generally also acts non-trivially on the endpoint Hilbert space.

\subsection{Endpoint sector}
\label{subsecEndpoint}

We now turn our attention to the endpoint sector, $\ca S = \ca E \oplus \ca E$, consisting of memory and Goldstone probe observables.
This is, roughly speaking, a two-dimensional symplectic space per point on the sphere. 
It is thus worthwhile to look at the standard Fock quantization of the harmonic oscillator to motivate our construction here.
A natural class of complex structures, in that case, consists of matrices with a block-off-diagonal form,
\be
J = \begin{pmatrix}
0 & -C^{-1} \\
C & 0
\end{pmatrix}
\ee
where $C >0$ is a positive number. 
The parameter $C$ corresponds to the relative normalization between $x$ and $p$, in the sense that the Fock vacuum is characterized by
\be
\frac{C^{-\sfrac12}x + i C^{\sfrac12} p}{\sqrt{2}}\, |\Om\ra = 0
\ee
In particular, $C$ also encodes the vacuum covariance for the Weyl operator constructed out of $x$ and $p$,
\be\label{SHOvaccov}
\la \Om|e^{-i(\a x + \b p)}|\Om\ra = e^{-(C\a^2 + C^{-1}\b^2)/4}
\ee
with $\a,\b \in \bb R$. The block-off-diagonal form of $J$ guarantees that the symmetrized vacuum cross-correlation between $x$ and $p$ vanishes, i.e., $\la \Om|(xp+px)|\Om\ra = 0$.
Other than being positive, $C$ is a priori completely arbitrary. However, it can be fixed by the requirement that $|\Om\ra$ matches the ground state of the Hamiltonian. This uniquely selects $C$ equal to the inverse of the oscillator frequency (in units where the mass is $1$, and $\hbar=1$). Despite this preferred choice, all values of $C$ lead to unitarily equivalent representations, as a consequence of the Stone-von Neumann theorem (see Theorem~4 of \cite{Derezinski2006}). In fact, for any $C$, the full Fock Hilbert space is isomorphic to the Schr\"odinger Hilbert space of complex-valued square-integrable wavefunctions on $\bb R$. In $L^2(\bb R, \bb C; dx)$, the Fock vacuum is realized as the Gaussian wavefunction
\be
|\Om\ra \,\,\longleftrightarrow\,\, \Psi_\Om(x) = \frac{1}{(\pi C)^{\sfrac14}} \,e^{-x^2/2C}
\ee
It is also possible to redefine the measure as
\be\label{dnuCdx}
d\nu_C(x) :=  \frac{1}{\sqrt{\pi C}} \,e^{-x^2/C}\, dx
\ee
and, equivalently, realize the Hilbert space as $L^2(\bb R, \bb C; \nu_C)$. In this case, the Fock vacuum is described by the constant function $1$,
\be
|\Om\ra \,\,\longleftrightarrow\,\, \Psi_\Om(x) = 1
\ee
In any case, different choices of $C$ correspond only to different choices of Fock vacua, but not to inequivalent representations. This equivalence of representations does not generalize to infinite-dimensional systems.

Turning to the case of the endpoint sector, we follow a similar logic. Define the complex structure on $\ca S$ as
\be
J_S(\mc, \gc) := (-C^{-1}\gc, C\mc)
\ee
where $(\mc, \gc) \in \ca E \oplus \ca E$ and, here, $C : \ca E \to \ca E$ is a \emph{continuous linear automorphism} of $\ca E$, symmetric and positive-definite with respect to the real inner product $(\cdot\,| \,\cdot)_S$ on $\ca E$, defined in \eqref{innerprodS}. We will consistently use $\mc$ to denote the memory component (in the first factor of $\ca E \oplus \ca E$) and $\gc$ to denote the Goldstone component (in the second factor of $\ca E \oplus \ca E$). For a similar reason as in the case of the harmonic oscillator, and as we shall see below, $C$ will be called the \emph{memory covariance operator}.

Given this complex structure, we can construct the endpoint 1-particle Hilbert space explicitly. Using \eqref{omegaSdef}, with $(\mc_1, \gc_1), (\mc_2, \gc_2) \in \ca S$, we have
\ba
\mu_S\big((\mc_1, \gc_1), (\mc_2, \gc_2)\big) &= \omega_S\big((\mc_1, \gc_1),J_S(\mc_2, \gc_2)\big) \no
&= 4\pi \big[ (\mc_1| C \mc_2)_S - (-C^{-1}\gc_2| \gc_1)_S \big]  \no
&= 4\pi \big[ (\mc_1| C \mc_2)_S + (\gc_1| C^{-1}\gc_2)_S \big]
\ea
The memory and Goldstone components are thus orthogonal with respect to $\mu_S$, implying that their symmetrized vacuum cross-correlation vanishes. Due to the symmetry and positivity of $C$, we can define two new (real) inner products on $\ca E$,
\ba
(\mc_1|\mc_2)_C &:= (\mc_1| C \mc_2)_S \label{innerprodC}\\
(\gc_1|\gc_2)_{C^{-1}} &:= (\gc_1| C^{-1}\gc_2)_S \label{innerprodCinv}
\ea
The respective norms are denoted by $\norm{\cdot}_C$ and $\norm{\cdot}_{C^{-1}}$.
Let $\wt{\ca E}_C$ and $\wt{\ca E}_{C^{-1}}$ denote the respective (real) completions on the corresponding norms. The \emph{endpoint 1-particle Hilbert space} is then isomorphic to
\be
\wt{\ca S} \simeq \wt{\ca E}_C \oplus \wt{\ca E}_{C^{-1}}
\ee
with complex structure defined from $J_S$. 
We have the following relationship between the $\wt{\ca E}_C$ and $\wt{\ca E}_{C^{-1}}$ spaces:
\begin{lemma}\label{LemmaCisometry}
The memory covariance operator $C$ extends uniquely to an isomorphism
\be
C : \wt{\ca E}_{C} \to \wt{\ca E}_{C^{-1}}
\ee
as an isometry
\be
\norm{C\mc}_{C^{-1}} = \norm{\mc}_C
\ee
Furthermore, the canonical inner product on $\ca E$ extends uniquely to a continuous bilinear pairing
\be
(\cdot\,|\,\cdot)_S : \wt{\ca E}_{C} \times \wt{\ca E}_{C^{-1}} \to \bb R
\ee
given explicitly by
\be
(\mc|\gc)_S := (\mc|C^{-1}\gc)_C
\ee
Consequently, there is a natural isomorphism
\be
\wt{\ca E}_{C}^{\,*} \simeq \wt{\ca E}_{C^{-1}}
\ee
where $\wt{\ca E}_{C}^{\,*}$ denotes the topological dual of $\wt{\ca E}_{C}$.
\end{lemma}
\begin{proof}
See App.~\ref{PLemmaCisometry}.
\end{proof}
\noindent
As a consequence, $\wt{\ca S}$ has a natural continuous cotangent bundle structure,
\be
\wt{\ca S} \simeq T^*\wt{\ca E}_C
\ee
In that sense, we can think of memory components as ``configuration variables'', while Goldstone components are ``momentum variables''. (The duality also works in the other direction, so one can reverse the configuration-momentum interpretation.)

There is another characterization of the 1-particle Hilbert space which is automatically compatible with standard complex scalar multiplication. First, notice that the real inner product $(\cdot\,| \,\cdot)_S$ on $\ca E$ can be naturally extended to a complex inner product on $\ca E^{\bb C} \simeq C^\infty(S,\bb C_2)$, the complexification of $\ca E$. This complexified inner product, denoted by $(\cdot\,| \,\cdot)_S^{\bb C}$, is given by the same formula as in \eqref{innerprodS},
\be
(f|g)_S^{\bb C} := \int_S\!\eps_S\,\ol{f} \,g
\ee
for $f,g \in \ca E^{\bb C}$. 
Similarly, the real inner product $(\cdot|\cdot)_C$
can be extended to a complex inner product on
$\ca E^\bb C$, given by
\be
(f|g)_C^{\bb C}:=(f|Cg)_S^{\bb C},
\ee
where $C$ is extended complex linearly.
Using the relations established in Lemma~\ref{LemmaCisometry},
the endpoint 1-particle inner product can be
expressed as
\ba
\la(\mc_1,\gc_1)|(\mc_2,\gc_2)\ra_S &= \mu_S\big((\mc_1, \gc_1), (\mc_2, \gc_2)\big) +i \omega_S\big((\mc_1, \gc_1),(\mc_2, \gc_2)\big) \no
&=4\pi\big[
(\mc_1|\mc_2)_C
+(\gc_1|\gc_2)_{C^{-1}}
\big] +4\pi i\big[
(\mc_1|\gc_2)_S-(\mc_2|\gc_1)_S
\big] \no
&=4\pi
(\mc_1+iC^{-1}\gc_1|
 \mc_2+iC^{-1}\gc_2)_C^{\bb C}.
\ea
Thus, the map $\Upsilon_S:\ca S\to\ca E^\bb C$
given by
\be
\Upsilon_S(\mc,\gc):=
\sqrt{4\pi}(\mc+iC^{-1}\gc)
\ee
implements the isomorphism from $\ca S$ to
$\ca E^\bb C$ realizing the 1-particle inner
product isometrically,
\be
\la(\mc_1,\gc_1)|(\mc_2,\gc_2)\ra_S
=
(\Upsilon_S(\mc_1,\gc_1)|
 \Upsilon_S(\mc_2,\gc_2))_C^{\bb C}.
\ee
Consequently, the map extends to an isomorphism
between their Hilbert space completions,
$\wt{\ca S}$ and $(\wt{\ca E}_C)^\bb C$.
The complex structure given to $\wt{\ca S}$ by
$J_S$ is automatically compatible with the native
complex structure of $(\wt{\ca E}_C)^\bb C$, since
\ba
\Upsilon_S J_S(\mc,\gc)
&=\sqrt{4\pi}(-C^{-1}\gc+i\mc) \no
&=i\Upsilon_S(\mc,\gc).
\ea
This gives a realization of 1-particle states
\be
|(\mc,\gc)\ra_S
\longleftrightarrow \Upsilon_S(\mc,\gc)
\ee
in which complex scalar multiplication acts
in the standard manner.

The endpoint Hilbert space is, as usual, given by
\be\label{FullHilbertS}
\ca H_S := \bigoplus_{n\ge 0} \wt{\ca S}^n_{\otimes_\text{sym}}
\ee
where $\wt{\ca S}^0_{\otimes_\text{sym}} = \bb C$ corresponds to the endpoint vacuum space.
We define endpoint creation and annihilation operators, $c_{(\mc,\gc)}^\dag$ and $c_{(\mc,\gc)}$, analogously to \eqref{adagaction} and \eqref{aaction}, by
\ba
c_{(\mc,\gc)}^\dag |(\mc_1,\gc_1),\ldots, (\mc_n,\gc_n)\ra_S &= |(\mc,\gc), (\mc_1,\gc_1),\ldots, (\mc_n,\gc_n)\ra_S \label{cdagaction}\\
c_{(\mc,\gc)} |(\mc_1,\gc_1),\ldots, (\mc_n,\gc_n)\ra_S &= \la (\mc,\gc)|*\ra_S |(\mc_1,\gc_1),\ldots, (\mc_n,\gc_n)\ra_S \label{caction}
\ea
where $\mc\in \wt{\ca E}_C$ and $\gc\in \wt{\ca E}_{C^{-1}}$.
\emph{Memory observables} are given by
\be\label{MemFock}
M_\mc := \frac{c_{(\mc,0)}^\dag + c_{(\mc,0)}}{\sqrt{2}}
\ee
with $\mc\in \wt{\ca E}_C$, and \emph{Goldstone probe observables} by
\be\label{GPFock}
G_\gc := \frac{c_{(0,\gc)}^\dag + c_{(0,\gc)}}{\sqrt{2}}
\ee
with $\gc\in \wt{\ca E}_{C^{-1}}$.
By construction, their commutator is
\be\label{MGFock}
[M_\mc, G_\gc] = i\omega_S\big((\mc, 0), (0,\gc)\big) = 4\pi i (\mc|\gc)_S
\ee
The vacuum expectation value of the memory Weyl operator is
\be\label{memvaccov}
\la\Om_S|e^{-iM_\mc}|\Om_S\ra_S = e^{-\norm{(\mc,0)}_{\mu_S}^2/4} = e^{-\pi(\mc|C\mc)_S}
\ee
Also, note that the 1-point vacuum correlation gives
\be\label{memvac1point}
\la\Om_S|M_{\mc}|\Om_S\ra_S = 0
\ee
and the 2-point gives
\be\label{memvac2point}
\la\Om_S|M_{\mc_1}M_{\mc_2}|\Om_S\ra_S = \frac{1}{2}\la (\mc_1,0)|(\mc_2, 0)\ra_S = 2\pi (\mc_1|C\mc_2)_S 
\ee 
We thus see that $C$ controls precisely the covariance of the memory in the vacuum, justifying calling it the ``memory covariance operator''.

Unlike the case of a finite-dimensional system, different choices of $C$ generally lead to inequivalent representations. 
Therefore, the operator $C$ must be understood as \emph{additional data} for quantization. According to requirement 2 of Sec.~\ref{SubsecGenReq}, it is an auxiliary structure. 
A pertinent question is whether there are any physical principles that select a unique $C$, or at least a preferred class of $C$. 
Naturally, demanding that the other four requirements are satisfied could, in principle, provide enough constraints on $C$. 
As we shall show in Sec.~5, the condition that
the representation be independent of the choice
of Goldstone $\chi$-section requires $C$ to be
trace-class.
This condition will also play an important role
in the unitary implementation of supertranslations
and in the analysis of the ultraviolet structure
of the theory in Part II.
We will therefore henceforth restrict attention
to trace-class memory covariance operators.
\begin{assumption}\label{assumpCtrace}
The memory covariance operator, $C : \ca E \to \ca E$, previously defined as a continuous linear automorphism on $\ca E$, symmetric and positive with respect to $(\cdot\,| \,\cdot)_S$, will henceforth be assumed to be trace-class, $\tr\, C < \infty$.
\end{assumption}
\noindent
The trace can be defined directly on $\ca E$. Namely, if $Y_{lm}^{\bb R}$ are the real scalar spherical harmonics, let
\be\label{elmdef}
e_{lm} := \frac{\eth^2Y_{lm}^{\bb R}}{\norm{\eth^2Y_{lm}^{\bb R}}_S}
\ee
where $l \ge 2$ and $|m| \le l$. This forms an orthonormal basis on $\ca E$ \cite{GoldbergEtAl1967},
\be
\big(e_{lm}| e_{l'm'}\big)_S = \delta_{ll'}\delta_{mm'}
\ee
Then
\be
\tr\,C := \sum_{lm} \big(e_{lm}|C e_{lm}\big)_S
\ee
This definition is independent of the choice of orthonormal basis. We have:
\begin{lemma}\label{LemmaTraceC}
Under Assumption~\ref{assumpCtrace}, the memory covariance operator
$C$ admits a unique extension to a bounded, positive,
self-adjoint and injective operator on $\wt{\ca E}$, which we denote by the same symbol $C$.
The extension is trace-class, and its (Hilbert space) trace agrees
with the trace defined on $\ca E$.
\end{lemma}
\begin{proof}
See App.~\ref{PLemmaTraceC}.
\end{proof}
A particularly simple family of trace-class operators is constructed from the Laplacian on the sphere
\be\label{Ctraceclassexemple}
C = \gamma (-D_aD^a)^{-s} = \gamma (- \eth \bar\eth - \bar\eth \eth)^{-s}
\ee
with $\gamma > 0$ and $s > 1$. The eigenvalues of $-D_aD^a$ are $l(l+1) - 4$, $l\ge 2$, with multiplicity $2l+1$, so $C$ is injective and positive. Also,
\be
\tr\, C = \gamma \sum_{l\ge 2} (2l+1) [l(l+1) - 4]^{-s}
\ee
so, because at large $l$ each term grows as $l^{1-2s}$, the sum converges provided that $s > 1$.
This is only intended as an example---other than what is stated in Assumption~\ref{assumpCtrace}, we will not commit to any particular choice of $C$.

\subsection{Schr\"odinger realization of the endpoint sector}
\label{SubsecSchrodinger}

There is a well-established equivalence between (bosonic) Fock representations and Schr\"odinger (i.e., ``wavefunction'') representations, given by the Wiener-It\^o-Segal isomorphism \cite{LorincziHiroshimaBetz2011}. 
In the example of the harmonic oscillator, we discussed in the beginning of Sec.~\ref{subsecEndpoint} how the full Hilbert space can be realized as $L^2(\bb R, \bb C; \nu_C)$, where $\nu_C$ is a Gaussian measure on the configuration space with covariance determined by $C$, in which the Fock vacuum is realized as the constant function $1$. 
It will be convenient to describe the endpoint sector in a similar fashion, where states in the full endpoint Hilbert space are realized as wavefunctions of memory. Then, memory observables act by ``pointwise multiplication'', while Goldstone probes act by some sort of ``differentiation''. 

Suppose that the endpoint Hilbert space is described by complex-valued functions $\Psi(m)$ of a ``memory configuration variable'' $m$, where $m$ lives in a yet undetermined space related to $\ca E$. Let the endpoint vacuum be realized as the constant function $1$,
\be\label{vacSnormalization}
|\Om_S\ra_S \,\,\longleftrightarrow\,\, \Psi_{\Om_S}(m) = 1
\ee
Since memory observables $M_\mc$ are linear in $\mc$, if they were to act as multiplication we should have
\be\label{MactionSch0}
M_\mc \Psi(m) = m(\mc) \Psi(m) 
\ee
where $m$ is understood as a continuous linear function acting on $\mc$. We must then have, from relation \eqref{memvaccov},
\be\label{Gaussmeasurecov}
\la\Om_S|e^{-iM_\mc}|\Om_S\ra_S = \int\!d\nu_C(m)\, e^{-im(\mc)} = e^{-\pi(\mc|C\mc)_S}
\ee
where $\nu_C$ is some measure on the space of $m$'s.
In fact, this shows that $\nu_C$ must be a \emph{centered Gaussian probability measure} with covariance $2\pi C$.
The reason why it is a probability measure comes from the vacuum normalization condition, together with \eqref{vacSnormalization},
\be
\int\!d\nu_C(m) = \la\Om_S|\Om_S\ra_S = 1
\ee
As a check of consistency, for such a measure one has
\ba
\int\!d\nu_C(m)\, m(\mc)  &= 0 \\
\int\!d\nu_C(m)\, m(\mc_1) m(\mc_2) &= 2\pi (\mc_1|C\mc_2)_S \label{menvac2pointnuC}
\ea
which is compatible with the 1- and 2-point vacuum correlations given in \eqref{memvac1point} and \eqref{memvac2point}.

It remains to determine the appropriate space of memory variables, $m$. In the case of trace-class $C$, as called for in Assumption~\ref{assumpCtrace}, a natural choice exists. Namely, if we suppose that $m$ is continuous when acting on classical values of $\mc$ (i.e., $\mc \in \ca E$), with respect to the norm induced by $(\cdot\,| \,\cdot)_S$, then by Riesz representation theorem $m$ can be identified with an element of $\wt{\ca E}$ via
\be\label{mdual}
m(\mc) = (m|\mc)_S
\ee
In this manner,
\be
\temph{Space of memory configuration variables} \simeq \wt{\ca E}
\ee
With this choice, the necessity of $C$ being trace-class comes from a general theorem in the theory of Gaussian measures. Namely, a positive self-adjoint operator on a separable Hilbert space is the covariance operator for a Gaussian Borel probability measure on that space if and only if it is trace-class (see Proposition~1.8 and Theorem~1.12 of \cite{DaPrato2006}). Since \eqref{Gaussmeasurecov} demands that $2\pi C$ is the covariance operator for the measure, and it is positive and self-adjoint on $\wt{\ca E}$, it must be trace-class. 
As a check of consistency, note that if $\nu_C$ is indeed a Gaussian probability measure on $\wt{\ca E}$, by Fernique's theorem \cite{Fernique1970} all moments of $\norm{m}_S$ must be finite. In particular,
\be\label{normm2finite}
\int\!d\nu_C(m)\,\norm{m}_S^2 < \infty
\ee
At the same time, taking an orthonormal basis $\{e_n\}$ for $\wt{\ca E}$ and using \eqref{menvac2pointnuC} we have
\be
\sum_n \int\!d\nu_C(m)\, (m|e_n)_S (m|e_n)_S = 2\pi \sum_n (e_n|Ce_n)_S
\ee
We see, by passing the sum into the integral, that the left-hand side becomes $\int\!d\nu_C(m)\,\norm{m}_S^2$, while from the definition of the trace the right-hand side gives $2\pi \tr\, C$. Thus, 
\be
\int\!d\nu_C(m)\,\norm{m}_S^2 = 2\pi \tr\, C
\ee
and consistency with \eqref{normm2finite} requires $\tr\,C < \infty$.\footnote{It should be noted that $C$ being trace-class is not required for a Schr\"odinger realization to exist in general. Rather, the interpretation is that only when $C$ is trace-class a Schr\"odinger realization exists with wavefunctions defined on $\wt{\ca E}$.}

The construction above provides an isomorphism between Hilbert spaces
\be\label{caHSwavef}
\ca H_S \simeq L^2(\wt{\ca E}, \bb C; \nu_C)
\ee
which can be rigorously established by the Wiener-It\^o-Segal theorem. 
We now discuss in more detail how memory and Goldstone probe observables are realized in this Schr\"odinger representation.
From the Fock representation, we had in \eqref{MemFock} and \eqref{GPFock} that $M_\mc$ was naturally defined for $\mc\in \wt{\ca E}_C$ and $G_\gc$ for $\gc \in \wt{\ca E}_{C^{-1}}$.
We have the following embedding relationship between the different completions of $\ca E$:
\begin{lemma}\label{LemmaEinclusions}
Under Assumption~\ref{assumpCtrace}, we have the continuous dense
inclusions
\be\label{Einclusions}
\ca E\hookrightarrow\wt{\ca E}_{C^{-1}}
\hookrightarrow\wt{\ca E}
\hookrightarrow\wt{\ca E}_C .
\ee
The first inclusion is the canonical embedding of
$\ca E$ into its completion, while the other two
are the unique continuous extensions of the identity
map on $\ca E$ to the respective completions.
\end{lemma}
\begin{proof}
See App.~\ref{PLemmaEinclusions}.
\end{proof}

Given the formal multiplicative action of $M_\mc$ proposed in \eqref{MactionSch0}, we have determined that, when $\mc \in \ca E$, the action reduces to
\be\label{MactionSch}
M_\mc \Psi(m) = (m|\mc)_S \Psi(m)
\ee
This naturally extends to $\mc \in \wt{\ca E}$. However, it is not generally well-defined for $\mc \in \wt{\ca E}_C$. We can see this as follows. Let $\{e_n\}_{n\in \bb N}$ be an orthonormal eigenbasis of $C$ (as an operator on $\wt{\ca E}$), $Ce_n = c_ne_n$, and let 
\be
m = \sum_{n\ge 1} \frac{1}{n} e_n \,,\quad \mc = \sum_{n\ge 1}e_n
\ee
Then $m\in \wt{\ca E}$, since the sum of $1/n^2$ converges, and $\mc \in \wt{\ca E}_C$, since $(\mc|C\mc)_S = \sum_n c_n = \tr\,C < \infty$. But $(m|\mc)_S = \sum_n (1/n) = \infty$.
The following Lemma will allow us to extend $M_\mc$ to labels $\mc \in \wt{\ca E}_C$:
\begin{lemma}\label{LemmafrM}
Consider the map $\fr M : \ca E \to L^2(\wt{\ca E}, \bb R; \nu_C)$  defined by
\be
\mc \mapsto \fr M\mc (m) := (m|\mc)_S \,.
\ee
This map is a (scaled) isometric embedding between those spaces,
\be
\big(\fr M\mc_1|\fr M\mc_2\big)_{L^2(\nu_C)} = 2\pi (\mc_1|\mc_2)_C \,,
\ee
with $\ca E$ given the inner product  $(\cdot\,|\,\cdot)_C$ is defined in \eqref{innerprodC}. Through this (scaled) isometric embedding, $\fr M$ extends uniquely to a continuous real linear map
\be
\fr M : \wt{\ca E}_C \to L^2(\wt{\ca E}, \bb R; \nu_C) \,,
\ee
denoted by the same symbol, defined by
\be\label{frMlimdef}
\fr M\mc(m) := \lim_{n\to\infty} (m|\mc_n)_S
\ee
for any sequence $\mc_n \in \ca E$ converging to $\mc \in \wt{\ca E}_C$ in $\norm{\cdot}_C$, where the limit is taken in $L^2(\wt{\ca E}, \bb R; \nu_C)$.
\end{lemma}
\begin{proof} 
See App.~\ref{PLemmafrM}.
\end{proof}
\noindent
The extended map $\fr M$ thus associates to every $\mc \in \wt{\ca E}_C$ a real-valued measurable function of $m$, defined up to a set of measure zero with respect to $\nu_C$. Since wavefunctions are themselves identified when they differ on a set of measure zero, this map is sufficient for extending memory observables to all $\mc \in \wt{\ca E}_C$. That is, we define
\be
M_\mc\Psi(m) := \fr M\mc(m) \Psi(m)
\ee
on their maximal domain
\be
\dom(M_\mc) = \big\{ \Psi \in L^2(\wt{\ca E}, \bb C; \nu_C),\, \temph{such that } M_\mc\Psi \in L^2(\wt{\ca E}, \bb C; \nu_C) \big\}
\ee
with $\mc\in \wt{\ca E}_C$. These operators are self-adjoint.

The Goldstone probe observables, $G_\gc$, being conjugate to memory operators, should act as some sort of differentiation on wavefunctions. 
It is convenient to first define the action of their associated Weyl operators, $e^{-iG_\gc}$,
which should produce some sort of translations along the memory variables. Note that they cannot produce rigid translations, since the measure $\nu_C$ is not translation-invariant---a compensating factor is required. 
We can infer the appropriate ``correction'' by a heuristic calculation, imagining for a moment that there exists a translation-invariant measure $\nu_0$ on $\wt{\ca E}$.\footnote{Rigorously, there exists \emph{no} non-zero, locally-finite, translation-invariant Borel measure on an infinite-dimensional separable Banach space \cite{HuntSauerYorke1992}.} 
Comparing \eqref{memvaccov} with \eqref{SHOvaccov}, and importing relation \eqref{dnuCdx}, we would have schematically
\be
d\nu_C(m) \propto e^{-(m|C^{-1}m)_S/4\pi}\, d\nu_0(m)
\ee
So, with respect to $\nu_0$, wavefunctions would be expressed as
\be
\Psi_0(m) = e^{-(m|C^{-1}m)_S/8\pi}\, \Psi(m)
\ee
A standard translation by $\gc$ would change $\Psi_0$ as expected,
\be
\Psi_0(m) \mapsto \Psi_0(m+\gc)
\ee
but it would correspondingly change $\Psi$ as
\be
\Psi(m) \mapsto \exp\left[-\frac{1}{8\pi}(\gc|C^{-1}\gc)_S - \frac{1}{4\pi}(m|C^{-1}\gc )_S\right]\, \Psi(m + \gc)
\ee
While this derivation is merely formal, it can be made rigorous by the Cameron-Martin theorem (see Theorem~2.8 of \cite{DaPrato2006}). Remarkably, the result stands almost unchanged, simply by replacing $(\gc|C^{-1}\gc)_S$ with $\norm{\gc}_{C^{-1}}^2$,
and $(m|C^{-1}\gc )_S$ with its extension $\fr M(C^{-1}\gc)(m)$. Namely, it is established that the operator
\be\label{Vdef}
V_\zeta\Psi(m) := \exp\left[-\frac{1}{8\pi}\norm{\gc}_{C^{-1}}^2 - \frac{1}{4\pi}\fr M(C^{-1}\gc)(m)\right]\, \Psi(m + \gc)
\ee
is well-defined and unitary provided that $\zeta$ belongs to the Cameron-Martin space
\be
\mathrm{CM}_{\wt{\ca E}} := \ran(C^{\sfrac12}) \subset \wt{\ca E}
\ee
This space can be explicitly characterized by:
\begin{lemma}\label{LemmaCM}
Under Assumption~\ref{assumpCtrace}, the
Cameron-Martin space associated with $\nu_C$
is naturally identified with
$\wt{\ca E}_{C^{-1}}$,
\be
\textrm{CM}_{\wt{\ca E}}\simeq\wt{\ca E}_{C^{-1}}\,.
\ee
The identification is realized by the canonical
inclusion of $\wt{\ca E}_{C^{-1}}$ into
$\wt{\ca E}$ established in
Lemma~\ref{LemmaEinclusions}.
\end{lemma}
\begin{proof}
See App.~\ref{PLemmaCM}.
\end{proof}

\noindent
Therefore, unitary translations along $m$ exist only along directions $\gc \in \wt{\ca E}_{C^{-1}}$. This is in exact agreement with the space of admissible labels of $G_\gc$.
Notice also that $C^{-1}\gc \in \wt{\ca E}_C$, so $M(C^{-1}\gc)$ is well-defined.
For a translation outside the Cameron-Martin space, $d\nu_C$ would be translated into an inequivalent measure. Concretely, the compensating
factor (equal to the square root of the Radon-Nikodym derivative) required to define the unitary translation
operator does not exist.

Now let
\be
e^{-isG_\gc} = V_{as\gc}
\ee
where $s$ is a real parameter and $a \in \bb R$ is a coefficient to be determined. 
Since $s \mapsto V_{as\gc}$ is a strongly continuous one-parameter unitary group,\footnote{The group property, $V_{\gc_1} V_{\gc_2} = V_{\gc_1 + \gc_2}$, can be verified explicitly from \eqref{Vdef}. Unitarity follows from the Cameron-Martin theorem. Strong continuity can be seen as follows. Write \eqref{Vdef} as $V_\gc\Psi(m) = g_\gc(m)\Psi_\gc(m)$, where $\Psi_\gc(m) := \Psi(m+\gc)$. For a bounded continuous wavefunction, $|\Psi(m)| \le \norm{\Psi}_\infty$, we have $\norm{V_\gc\Psi - \Psi}_{L^2} \le \norm{\Psi}_\infty \norm{g_\gc - 1}_{L^2} + \norm{\Psi_\gc - \Psi}_{L^2}$. By analytic continuation of \eqref{Gaussmeasurecov}, we find $\norm{g_\gc - 1}_{L^2}^2 = 2 - 2 e^{-\norm{\gc}_{C^{-1}}^2/16\pi}$. Thus, as $\zeta \to 0$ in $\wt{\ca E}_{C^{-1}}$, $\norm{g_\gc - 1}_{L^2} \to 0$. Moreover, since $\gc \to 0$ also in $\wt{\ca E}$ by Lemma~\ref{LemmaEinclusions}, the bounded convergence theorem gives $\norm{\Psi_\gc - \Psi}_{L^2} \to 0$. By density of these wavefunctions and unitarity of $V_\gc$, strong continuity is established on the entire Hilbert space.}
we have that
\be
G_\gc = i\frac{\partial}{\partial s} V_{as\gc} \Big|_{s=0}
\ee
is well-defined and self-adjoint on its maximal domain.
Formally differentiating \eqref{Vdef}, we get
\be
G_\gc = ia \left(\bfpartial_\gc - \frac{1}{4\pi} M_{C^{-1}\gc} \right)
\ee
where 
\be
\bfpartial_\gc\Psi(m) := \frac{\partial}{\partial s} \Psi(m + s\gc) \Big|_{s=0}
\ee
Since $\Psi$ are elements of a $L^2$ space, this pointwise derivative is not generally well-defined. More rigorously, this explicit expression for $G_\gc$ holds on a restricted dense domain consisting of wavefunctions that are polynomial functions of finitely many memory variables $\fr M\mc_i(m)$, with $\mc_i \in \wt{\ca E}_C$.
Then
\ba
[M_\mc, G_\gc]\Psi(m) &= M_\mc G_\gc\Psi(m) - G_\gc M_\mc\Psi(m) \no
&= -ia \left( \bfpartial_\gc \fr M\mc(m) \right) \Psi(m) \no
&= -ia \left[ \frac{\partial}{\partial s} \fr M\mc(m + s\gc) \right]_{s=0} \Psi(m) \no
&= -ia \left[ \frac{\partial}{\partial s} s (\gc|\mc)_S \right]_{s=0} \Psi(m) \no
&= -ia (\gc|\mc)_S \Psi(m)
\ea
where we used that, for $\gc \in \wt{\ca E}_{C^{-1}}$, the identity $\fr M\mc(m + s\gc) = \fr M\mc(m) + s (\gc|\mc)_S$ holds $\nu_C$-almost everywhere.\footnote{To establish this identity, let $\mc_n\in\ca E$ be a sequence converging to $\mc$ in $\wt{\ca E}_C$. By Lemma~\ref{LemmafrM}, $\fr M_{\mc_n}$ converges to $\fr M_\mc$ in $L^2(\nu_C)$. Upon passing
to a subsequence, still denoted by
$\mc_n$, convergence also holds
$\nu_C$-almost everywhere (see Theorem~3.12
of \cite{Rudin1987}). Since translations along Cameron-Martin directions preserve sets of measure zero, we also have $\fr M_{\mc_n}(m+s\gc)\to\fr M_\mc(m+s\gc)$ almost everywhere. The desired identity then follows by taking the limit of $\fr M_{\mc_n}(m+s\gc)= (m + s\gc|\mc_n)_S = (m|\mc_n)_S +s(\gc|\mc_n)_S \to \fr M\mc(m) + s (\gc|\mc)_S$.}
Comparing with \eqref{MGFock}, we identify $a = - 4\pi$, so
\be
G_\gc = -4\pi i \left(\bfpartial_\gc - \frac{1}{4\pi} M_{C^{-1}\gc} \right)
\ee
and
\be
e^{-iG_\gc} = V_{-4\pi\gc}
\ee
with $\gc \in \wt{\ca E}_{C^{-1}}$.

To complete the characterization of the isomorphism between the Fock and Schr\"odinger realization, let us identify how the 1-particle states sit in $L^2(\wt{\ca E}, \bb C; \nu_C)$. 
According to \eqref{MemFock} and \eqref{GPFock}, we have
\be
\sqrt{2}(M_\mc + G_\gc) = c_{(\mc,\gc)}^\dag + c_{(\mc,\gc)}
\ee
Acting on the Fock vacuum yields
\be
\sqrt{2}(M_\mc + G_\gc)|\Om_S\ra_S = |(\mc,\gc)\ra_S
\ee
In Schr\"odinger realization, the same operator acting on the Fock vacuum, $\Psi_{\Om_S}(m) = 1$, gives
\be
\sqrt{2}(M_\mc + G_\gc)\Psi_{\Om_S}(m) = \sqrt{2}\big(\fr M\mc(m) + i \fr M(C^{-1}\gc)(m)\big)
\ee
The identification is thus
\be
|(\mc,\gc)\ra_S \,\,\longleftrightarrow\,\, \Psi_{(\mc,\gc)} := \sqrt{2}\big(\fr M\mc(m) + i \fr M(C^{-1}\gc)(m)\big)
\ee
A similar procedure establishes the correspondence for all multi-particle states.

\subsection{The full representation}
\label{subsecFullRep}

A full representation of the Weyl algebra associated with $\ca F$ can be constructed as the tensor product of the representations associated with $\ca R$ and $\ca S$, since those provide a symplectically orthogonal decomposition of $\ca F$ (see Theorems~16 and~19 of \cite{Derezinski2006}). The full Hilbert space is then the tensor product of the neutral and endpoint Hilbert spaces
\be
\ca H = \ca H_0 \otimes \ca H_S
\ee
The Fock vacuum is given by
\be
|\Om\ra = |\Om_0\rra \otimes |\Om_S\ra_S
\ee
and 1-particle states spanned by
\be
|(\r; \mc, \gc)\ra = |\r\rra \otimes |\Om_S\ra_S + |\Om_0\rra \otimes |(\mc,\gc)\ra_S
\ee
with $\r \in \wt{\ca R}$, $\mc \in \wt{\ca E}_C$ and $\gc \in \wt{\ca E}_{C^{-1}}$.
The von Neumann algebra of (bounded) observables on $\ca H$ is
\be
\ca B(\ca H) = \ca B(\ca H_0 \otimes \ca H_S) = \big( \ca B(\ca H_0) \otimes \ca B(\ca H_S) \big)''
\ee
where in the right-hand side $\otimes$ denotes the algebraic tensor product (given by the span of finite sum of operators, $\sum_{i=1}^N \scr O_{0, i} \otimes \scr O_{S,i}$) and $''$ denotes the double commutant. We will show later that $\ca B(\ca H)$ is generated by the represented Weyl algebra of proper shear-news functions, which ensures irreducibility.

According to the Schr\"odinger realization of the endpoint Hilbert space, as in \eqref{caHSwavef}, the full Hilbert space can be realized as $\ca H_0$-valued wavefunctions on $\wt{\ca E}$, according to the isomorphism
\be
\ca H \simeq L^2(\wt{\ca E}, \ca H_0; \nu_C)
\ee
Concretely, the isomorphism is defined on simple tensor products by
\be
|v\rra \otimes |\Psi\ra_S \mapsto \Psi(m)|v\rra
\ee
where $|v\rra \in \ca H_0$ and $|\psi\ra_S \in \ca H_S$.
For general states $|\bPsi\ra \in \ca H$, we will use the notation
\be
|\bPsi\ra \,\,\longleftrightarrow\,\, \bPsi(m) = |\bPsi(m)\rra
\ee
with $m\in \wt{\ca E}$ and $|\bPsi(m)\rra\in \ca H_0$. The inner product between two states is evaluated as
\be
\la\bPsi_1|\bPsi_2\ra = \int\!d\nu_C(m) \lla \bPsi_1(m)|\bPsi_2(m)\rra
\ee
We also introduce the notation
\be
\ca H = \int_\oplus\!d\nu_C(m)\, \ca H_0(m)
\ee
where, for each $m \in \wt{\ca E}$, $\ca H_0(m) \simeq \ca H_0$ is called the \emph{neutral fiber over $m$}.\footnote{It is important to stress that $\ca H_0(m)$ should not be regarded as a Hilbert subspace of $\ca H$, since a wavefunction supported at a single value of memory represents the zero vector in $\ca H$ (because $\nu_C(\{m\}) = 0$). Rather, $\ca H_0$ is the fiber space when $\ca H$ is regarded as a Hilbert fiber bundle over $\wt{\ca E}$.} 

The shear-news functions are represented as follows. The map $(R;E,\Delta)$, defined in \eqref{Fsympdecomp}, implements the isomorphism between $\ca F$ and $\ca R \oplus \ca S$. Accordingly, on $\ca H$ we have
\be
\G_\a = \Phi_{R\a} \otimes 1 + 1 \otimes \big( M_{E\a} + G_{\Delta\a} \big)
\ee
with $\a \in \ca F$.
For simplicity of notation, we will write just
\be
\G_\a = \Phi_{R\a} + M_{E\a} + G_{\Delta\a} 
\ee
where it is implicitly understood that $\Phi$ acts trivially on $\ca H_S$, while $M$ and $G$ act trivially on $\ca H_0$.\footnote{Expressions involving sums of field operators are initially understood on the common finite-particle domain, with their self-adjoint closures denoted by the same symbols.}
Their action on wavefunctions is 
\ba
\G_\a \bPsi(m) &= \big(\Phi_{R\a} + \fr M(E\a)(m) + i \fr M(C^{-1}\Delta\a)(m) - 4\pi i \bfpartial_{\Delta\a} \big)\bPsi(m) \no
&= \big(\Phi_{R\a} + (m|E\a + iC^{-1}\Delta\a)_S^{\bb C} \big) |\bPsi(m)\rra  - 4\pi i |\bfpartial_{\Delta\a}\bPsi(m)\rra
\ea
where, in the last line, we have used that $\fr M(\mc)(m) = (m|\mc)_S$ for $\mc\in \ca E$, and that $(m|\mc_1)_S + i (m|\mc_2)_S = (m|\mc_1 + i\mc_2)_S^{\bb C}$.
Similarly, the Weyl operators are expressed as
\ba
W_\a &= e^{-i\G_\a}  \no
&= e^{-i\Phi_{R\a}} e^{-i( M_{E\a} + G_{\Delta\a})} \no
&= e^{2\pi i (E\a|\Delta\a)_S} e^{-i\Phi_{R\a}} e^{-i M_{E\a}} e^{-i G_{\Delta\a}}
\ea
where the tensor product is implicit.
Their action on wavefunctions is
\ba
W_\a\bPsi(m) &= e^{2\pi i (E\a|\Delta\a)_S} e^{-i\Phi_{R\a}} e^{-i \fr M(E\a)(m)} V_{-4\pi\Delta\a} \bPsi(m)  \no
&= e^{-i(m-2\pi\Delta\a|E\a + i C^{-1}\Delta\a)_S^{\bb C}} e^{-i\Phi_{R\a}} |\bPsi(m-4\pi\Delta\a)\rra \label{WalphaPsim}
\ea
We can verify explicitly that $W_\a$ satisfies the Weyl algebra \eqref{Weylalg} on $\ca H$, and similarly that $[\G_\a, \G_\b] = i\omega(\a,\b)$. 
The main result is stated in the following theorem:
\begin{theorem}\label{TheoremRegUnirrep}
For any Goldstone $\chi$-section $\scr G_\chi$ and memory covariance operator $C$ satisfying Assumption \eqref{assumpCtrace}, the association
\be
\a \mapsto W_\a
\ee
with $\a\in \ca F$ and $W_\a$ defined in \eqref{WalphaPsim}, is a strongly continuous, irreducible, unitary representation of the Weyl algebra on the separable Hilbert space $\ca H \simeq L^2(\wt{\ca E}, \ca H_0; \nu_C)$. 
Moreover, this representation is unitarily equivalent to the Fock representation 
\be
W_\a = e^{-i\Phi_{R\a}}\otimes e^{-i(M_{E\a}+G_{\Delta\a})}
\ee
on $\ca H \simeq \ca H_0 \otimes \ca H_S$.
Memory observables, represented by $\G_c = M_c$ with $u$-independent and purely electric $c \in \ca F$, are not superselected.
\end{theorem}
\begin{proof}
See App.~\ref{PTheoremRegUnirrep}.
\end{proof}

This fully satisfies requirement 1, stated in Sec.~\ref{SubsecGenReq}, for a successful quantization of the radiative gravitational modes at null infinity. 
The non-superselection of
memory acquires a particularly simple interpretation
in the wavefunction realization: quantum states are
wavefunctions over the space of memory configurations
$m\in\wt{\ca E}$ (which include, in particular, all classical values of memory), and Goldstone probes are physical
observables that mix different memory configurations.
Thus, the theory admits genuine quantum superpositions
of different memories.

It is worth mentioning that, in terms of the non-orthogonal decomposition given in \eqref{alphadecomp}, $\a = \a_0 + \a_- + (\a_+ - \a_-)\chi$, we would have
\be
\G_\a = \Phi_{\a_0} + 2 M_{\kappa(\a_0)} + M_{\a_-} + G_{\a_+ - \a_-} 
\ee
This is the explicit version of the claim made at the end of Sec.~\ref{SubsecNeutral}. Namely, that if $\a = \a_0$ has zero endpoint values, $\G_{\a_0}$ can act non-trivially on the endpoint sector. It will be convenient later, for example when studying time translations, to define the shifted operator
\be
\Phi_\r(m) := \Phi_\r + 2 (m|\kappa(\r))_S
\ee
with $\r \in \ca R$. This naturally defines an operator on the neutral fiber over $m$, $\ca H_0(m)$, which encodes the $\a_0$ component of the shear-news functions. That is, the shear-news functions split as
\be
\G_\a\bPsi(m) = \left(\Phi_{\a_0}(m) + M_{\a_-} + G_{\a_+ - \a_-} \right)|\bPsi(m)\rra
\ee
We see that the term $\G_{\a_0}$ acts pointwise but non-trivially within the neutral fibers, $\G_{\a_-}$ acts pointwise as scalar multiplication on the neutral fibers, and $\G_{(\a_+ - \a_-)\chi}$ mixes neighboring neutral fibers (in this Hilbert space bundle picture, it behaves as a covariant derivative).

\section{Changing the Goldstone $\chi$-section}
\label{SecChangeGsec}

As discussed in Sec.~\ref{SecMemoryGoldstone}, there is no
preferred subset of Goldstone probes which are ``canonical partners'' of memory observables at the classical level.
Motivated by the possibility
of constructing a complex structure independently on
neutral and endpoint sectors, in Sec.~\ref{SubsecSympSplit} we introduced the notion of a Goldstone section, which characterizes a choice of such a subset of Goldstone probes, but there is no physical
reason for attributing a distinguished status to any
particular section.
Since different choices of section lead, in general, to
different complex structures on $\ca F$, and hence to
different Fock representations, it is important to
establish whether such representations are unitarily
equivalent.
In fact, according to requirement 2 in
Sec.~\ref{SubsecGenReq}, the independence of the
quantization with respect to this auxiliary structure
is a desirable property of the quantum theory.

Here we will restrict attention to the class of Goldstone
$\chi$-sections introduced in Sec.~\ref{SubsecSympSplit},
although we will allow for slightly more general endpoint
conditions on the profile $\chi$.
Namely, let $\chi$ be a real smooth function on $\bb R$,
with compactly supported derivative, satisfying
\be
\chi_+ \ne \chi_- .
\ee
To ensure that the corresponding Goldstone section
satisfies $\Delta \circ \scr G_\chi = \textrm{Id}_{\,\ca E}$,
we define
\be\label{GenGsection}
\scr G_\chi(\gc) :=
\frac{\chi}{\chi_+-\chi_-}\gc ,
\ee
with $\gc\in\ca E$.
It will be convenient to introduce the function $\theta$
and the real number $p$, defined by
\be\label{GenChinormalization}
\theta := \frac{\chi-\chi_-}{\chi_+-\chi_-} ,
\qquad
p := \frac{\chi_-}{\chi_+-\chi_-} .
\ee
In particular, $\theta_- = 0$ and $\theta_+ = 1$, so
$\theta$ satisfies the original conditions imposed on
$\chi$ in Sec.~\ref{SubsecSympSplit}.
The Goldstone section \eqref{GenGsection} can then be
written as
\be
\scr G_\chi(\gc) = (\theta+p)\gc .
\ee
In this way, the function $\theta$ determines the
$u$-dependence of the profile, while the parameter $p$
determines its $u$-independent component.
Note that an overall rescaling of $\chi$ by a non-zero
real number does not change the Goldstone section, since
it affects neither $\theta$ nor $p$.

The symplectic splitting constructed in
Sec.~\ref{SubsecSympSplit} can be readily generalized
to accommodate these endpoint conditions.
Any $\a\in\ca F$ can be uniquely decomposed as
\be
\a = \r+c+(\theta+p)\gc ,
\ee
where
\ba
\gc &= \Delta\a , \no
c &= \a_- - p\Delta\a , \no
\r &= \a-\a_- -\theta\Delta\a .
\ea
In particular, $\r\in\ca R$ and $c,\gc\in\ca E$.
Defining
\be
\kappa_\theta(\r) :=
P_{\ca E}\int\!du\,\r\pu\theta ,
\ee
we have, as before,
\ba
\omega(c,(\theta+p)\gc)
&= 4\pi(c|\gc)_S , \no
\omega(\r,(\theta+p)\gc)
&= 8\pi(\kappa_\theta(\r)|\gc)_S ,
\ea
where the second relation follows from the fact that
$\omega(\r,p\gc)=0$ for $\r\in\ca R$.
Also, since $\theta+p$ is real, the image of
$\scr G_\chi$ is isotropic with respect to $\omega$,
i.e.,
\be
\omega((\theta+p)\gc_1,(\theta+p)\gc_2)=0 .
\ee
Therefore, defining the memory component as
\be
\mc := c+2\kappa_\theta(\r) ,
\ee
we recover the symplectically orthogonal decomposition
\be
\omega = \omega_0\oplus\omega_S ,
\ee
with $\omega_0$ and $\omega_S$ defined as in
Sec.~\ref{SubsecSympSplit}.
More explicitly, the map
\be\label{GenFsympdecomp}
\begin{aligned}
\ca I_\chi : \ca F &\to \ca R\oplus\ca S \\
\a &\mapsto (R_\chi\a;E_\chi\a,\Delta\a)
\end{aligned}
\ee
where
\ba
R_\chi\a &:= \a-\a_- -\theta\Delta\a , \no
E_\chi\a &:= \a_- -p\Delta\a
             +2\kappa_\theta(R_\chi\a) ,
\ea
implements a symplectic isomorphism, with inverse given by
\be\label{GenFsympdecompinv}
(\r;\mc,\gc)\mapsto
\r+\mc-2\kappa_\theta(\r)+(\theta+p)\gc .
\ee

Note that, by retaining $\gc=\Delta\a$ as the Goldstone
component, the normalization of the symplectic form
$\omega_S$ in \eqref{omegaSdef} remains unchanged.
In particular, the complex structure
\be
J_S(\mc,\gc)=(-C^{-1}\gc,C\mc)
\ee
can be chosen exactly as in Sec.~\ref{subsecEndpoint},
where $C$ retains its interpretation as the operator
determining the covariance of physical memory
observables.
Indeed, the constant label $\a=c\in\ca E$ has components
$(0;c,0)$ independently of the choice of $\chi$, so
the vacuum covariance of the corresponding memory
observables is always
\be
\la\Om|M_{c_1}M_{c_2}|\Om\ra
=2\pi(c_1|Cc_2)_S .
\ee
Throughout this section we will keep $C$ fixed, so as
to investigate only the dependence of the quantization
on the choice of Goldstone section.

Consider now two profiles $\chi_1$ and $\chi_2$, with
corresponding functions $\theta_1,\theta_2$ and parameters
$p_1,p_2$, defined as in \eqref{GenChinormalization}.
For simplicity of notation, let
\be
R_i := R_{\chi_i} ,
\qquad
E_i := E_{\chi_i} ,
\qquad
\kappa_i := \kappa_{\theta_i} ,
\ee
with $i=1,2$.
We wish to determine how the components of a given
$\a\in\ca F$ change when passing from the first
symplectic decomposition to the second.
Let
\be
(\r_i;\mc_i,\gc_i):=(R_i\a;E_i\a,\Delta\a)
\ee
denote these components.
Clearly, $\gc_1=\gc_2=\Delta\a$, which we will denote
simply by $\gc$.
Introducing the function
\be\label{Gsectionhdef}
h:=\theta_1-\theta_2 ,
\ee
we have
\be
\r_2=\r_1+h\gc .
\ee
Note that $h$ is a real smooth function of compact
support, since $\theta_1$ and $\theta_2$ have the same
endpoint values and both possess compactly supported
derivatives.
It will also be convenient to define the map
\be\label{kappahdef}
\kappa_h(\r):=
P_{\ca E}\int\!du\,\r\pu h
=\kappa_1(\r)-\kappa_2(\r) ,
\ee
and the real number
\be\label{a21Gsectiondef}
a_{21}:=\int\!du\,h\pu\theta_2 .
\ee
Using that
\ba
\mc_2
&=\a_- -p_2\gc+2\kappa_2(\r_2) \no
&=\a_- -p_2\gc+2\kappa_2(\r_1)+2a_{21}\gc ,
\ea
we obtain
\ba
\mc_2-\mc_1
&=(p_1-p_2)\gc
  +2(\kappa_2-\kappa_1)(\r_1)+2a_{21}\gc \no
&=-2\kappa_h(\r_1)+(2a_{21}+p_1-p_2)\gc .
\ea
Thus, defining
\be\label{lambda21Gsectiondef}
\lambda_{21}:=2a_{21}+p_1-p_2 ,
\ee
the transformation between the two symplectic
decompositions is given by
\be\label{GsectionChange}
\begin{aligned}
\r_2 &= \r_1+h\gc , \\
\mc_2 &= \mc_1-2\kappa_h(\r_1)+\lambda_{21}\gc , \\
\gc_2 &= \gc_1=\gc .
\end{aligned}
\ee
In other words, the transformation $L_{21}$ defined by
\be\label{L21Gsectiondef}
\begin{aligned}
L_{21}: \ca R\oplus\ca S &\to \ca R\oplus\ca S \\
(\r;\mc,\gc)
&\mapsto
(\r+h\gc;\mc-2\kappa_h(\r)+\lambda_{21}\gc,\gc)
\end{aligned}
\ee
relates the two symplectic decompositions according to
\be\label{L21Gsectionrelation}
\ca I_{\chi_2}=L_{21}\circ\ca I_{\chi_1} .
\ee
Since both $\ca I_{\chi_1}$ and $\ca I_{\chi_2}$ are
symplectic isomorphisms, $L_{21}$ is itself a
symplectomorphism of $(\ca R\oplus\ca S,\omega_0\oplus
\omega_S)$.
Notice also that
\be
a_{12}+a_{21}
=-\int\!du\,h\pu h=0 ,
\ee
and hence $\lambda_{12}=-\lambda_{21}$.
The inverse of $L_{21}$ is obtained by exchanging
the indices 1 and 2.

Let us now consider the corresponding quantizations.
Since we are keeping both $J_0$ and $C$ fixed, the
complex structure on the symplectically split space
$\ca R\oplus\ca S$ is the same for both constructions,
namely,
\be
J_*:=J_0\oplus J_S .
\ee
However, this defines two generally different complex
structures on $\ca F$, given by
\be
J^{(i)}=\ca I_{\chi_i}^{-1} \circ J_* \circ\ca I_{\chi_i} .
\ee
The corresponding Fock representations can both be
realized on the Hilbert space
\be
\ca H=\ca H_0\otimes\ca H_S ,
\ee
since the neutral and endpoint Hilbert spaces are
constructed independently of $\chi_i$.
Nevertheless, a given shear-news function is represented
by different operators on $\ca H$.
Denoting these operators by $\G_\a^{(i)}$, we have
\be\label{GsectionQuantumGamma}
\G_\a^{(i)}
=\Phi_{R_i\a}+M_{E_i\a}+G_{\Delta\a} ,
\ee
where $\Phi$, $M$ and $G$ on the right-hand side
denote the field operators on the common Hilbert space
$\ca H_0\otimes\ca H_S$.
Similarly, we denote the corresponding Weyl
operators by
\be
W_\a^{(i)}:=e^{-i\G_\a^{(i)}} .
\ee
The question of whether the two quantizations are
equivalent is thus the question of whether there
exists a unitary operator $\ca L_{21}$ on $\ca H$
such that
\be\label{GsectionIntertwiningCond}
\ca L_{21}W_\a^{(1)}\ca L_{21}^\dag
=W_\a^{(2)} ,
\qquad
\text{for all }\a\in\ca F .
\ee
Equivalently, in terms of the self-adjoint generators,
\be\label{GsectionGammaIntertwiningCond}
\ca L_{21}\G_\a^{(1)}\ca L_{21}^\dag
=\G_\a^{(2)} .
\ee
It is important to stress that the label $\a$ is the
same on both sides of these equations.
We are comparing two representations of the same
classical observables, rather than allowing for a
redefinition of the observables themselves.

The required adjoint action of $\ca L_{21}$ on the neutral, memory and Goldstone field operators can be determined as follows. Consider a generic element $\a \in \ca F$ whose components, with respect to $\chi_1$, are $(\rho_1;\mc_1,\gc_1) := (\rho;\mc,\gc)$. 
Given \eqref{GsectionQuantumGamma}, we have
\be
\G_\a^{(1)}
=\Phi_{\r}+M_{\mc}+G_{\gc} \,.
\ee
The same $\a$ decomposes differently with respect to $\chi_2$. Namely, according to \eqref{GsectionChange},
\be
(\r_2; \mc_2, \gc_2) = (\r+h\gc;\mc-2\kappa_h(\r)+\lambda_{21}\gc,\gc)
\ee
Thus,
\be
\G_\a^{(2)}
=\Phi_{\r + h\gc}+M_{\mc- 2\kappa_h(\r) + \lambda_{21}\gc}+G_{\gc} \,.
\ee
The intertwining condition \eqref{GsectionGammaIntertwiningCond} requires
\be
\ca L_{21}\left(\Phi_{\r}+M_{\mc}+G_{\gc}\right)\ca L_{21}^\dag
= \left( \Phi_\r - 2 M_{\kappa_h(\r)} \right) + \left( M_\mc \right) + \left( G_\gc + \Phi_{h\gc} +\lambda_{21} M_\gc \right)
\ee
where we have organized the terms on the right in groups depending on $\r$, $\mc$ and $\gc$ separately. Since this should hold for all $(\rho;\mc,\gc) \in \ca R \oplus \ca S$, we have
\be\label{GsectionQuantumTransf}
\begin{aligned}
\ca L_{21}\Phi_\r\ca L_{21}^\dag
&=\Phi_\r-2M_{\kappa_h(\r)} , \\
\ca L_{21}M_\mc\ca L_{21}^\dag
&=M_\mc , \\
\ca L_{21}G_\gc\ca L_{21}^\dag
&=G_\gc+\Phi_{h\gc}+\lambda_{21}M_\gc .
\end{aligned}
\ee
We will show that such a unitary operator exists for
any pair of Goldstone $\chi$-sections provided that
$C$ is trace-class, and that the trace-class condition
is in fact necessary if the quantization is to be
independent of all choices of $\chi$.

\subsection{The necessity of a trace-class memory covariance}
\label{subsecTraceCneed}

To investigate the necessity of the trace-class condition,
let us temporarily relax Assumption~\ref{assumpCtrace}.
That is, we assume only that $C$ is a continuous linear
automorphism of $\ca E$, symmetric and positive-definite
with respect to $(\cdot\,|\,\cdot)_S$.
In particular, we do not assume that $C$ admits a bounded
extension to $\wt{\ca E}$.
Although the Schr\"odinger realization constructed in
Sec.~\ref{subsecFullRep} may no longer be available with
wavefunctions defined on $\wt{\ca E}$, the Fock
construction itself remains well-defined in terms of
the completions $\wt{\ca E}_C$ and
$\wt{\ca E}_{C^{-1}}$.

A fundamental result concerning the unitary
implementation of linear symplectomorphisms in Fock
representations is the Shale-Stinespring
criterion \cite{Shale1962}. (See also
Theorems 23 and 24 of \cite{Derezinski2006}.)
Let $\ca V$ be a real symplectic space equipped with a
compatible complex structure $J$, and let $\wt{\ca V}$
be its Hilbert space completion with respect to the
norm induced by the associated symmetric form
$\mu(\cdot,\cdot)=\omega(\cdot,J\cdot)$.
A linear symplectomorphism $L$ of $\wt{\ca V}$,
bounded and with bounded inverse, admits a unitary
implementation on the corresponding bosonic Fock
space if and only if the operator
\be
[L,J]
\ee
is Hilbert-Schmidt on the underlying real Hilbert space.\footnote{Recall that a bounded linear operator
$A:\ca H_1\to\ca H_2$, between real or complex Hilbert spaces, is said
to be \emph{Hilbert-Schmidt} if $A^\dag A$ is trace-class. The \emph{Hilbert-Schmidt norm} of $A$ is then defined by
\be
\norm{A}_\text{HS} := \sqrt{\tr(A^\dag A)}
\ee
An important property of Hilbert--Schmidt operators
is that their composition with bounded operators,
on either side, is again Hilbert--Schmidt (see Theorem~VI.22(a) of \cite{ReedSimon1980}).}

The physical meaning of the Shale-Stinespring criterion
can be understood by noting that $[L,J]$ measures the
failure of $L$ to be complex linear.
Indeed, the decomposition of $L$ into its complex-linear
and complex-antilinear components is given by
\be
L_{\textrm{lin}}=\frac{1}{2}(L-JLJ) ,
\qquad
L_{\textrm{anti}}=\frac{1}{2}(L+JLJ) .
\ee
In particular,
\be
L_{\textrm{anti}}=-\frac{1}{2}[L,J]J ,
\ee
so $[L,J]$ is Hilbert--Schmidt if and only if the
complex-antilinear component of $L$ is Hilbert--Schmidt.
In the language of creation and annihilation operators,
it is precisely this component that mixes creation
operators with annihilation operators under a
Bogoliubov transformation (see Theorem~3.7 of \cite{Derezinski2017}).
In a finite-dimensional system this condition is
automatically satisfied, while in an infinite-dimensional
system it constitutes a genuine restriction.

Let us apply this criterion to the transformation
$L_{21}$ defined in \eqref{L21Gsectiondef}.
The relevant Hilbert space is the completion of
$\ca R\oplus\ca S$ with respect to the norm
\be\label{GsectionHilbertNorm}
\norm{(\r;\mc,\gc)}_{\mu_*}^2
=\norm{\r}_{\mu_0}^2
+4\pi\norm{\mc}_C^2
+4\pi\norm{\gc}_{C^{-1}}^2 ,
\ee
where $\mu_*=\mu_0\oplus\mu_S$ is the symmetric form
associated with $J_*$.
Thus, the completion is naturally identified with
$\wt{\ca R}\oplus\wt{\ca S}$, with the complex structure
\be
J_*(\r;\mc,\gc)
=(J_0\r;-C^{-1}\gc,C\mc) .
\ee

Before applying the Shale-Stinespring criterion,
however, we must address the question of whether
$L_{21}$ extends to a bounded symplectomorphism on
this Hilbert space.
In fact, this is already a necessary consequence
of unitary implementability.
To see this, let us denote the Weyl operators associated
with the split labels $v=(\r;\mc,\gc)$ by $W(v)$.
The Fock construction implies that, for any sequence
of labels $v_n$,
\be\label{GsectionWeylNormConv}
\norm{v_n}_{\mu_*}\to0
\quad\Longleftrightarrow\quad
W(v_n)\to1\ \text{strongly} .
\ee
The forward implication follows from the strong
continuity of the Fock Weyl operators with respect
to the 1-particle Hilbert space norm.
Conversely, if $W(v_n)\to1$ strongly, then in particular
\be
\la\Om|W(v_n)|\Om\ra
=e^{-\norm{v_n}_{\mu_*}^2/4}\to1 ,
\ee
which implies that $\norm{v_n}_{\mu_*}\to0$.
Now suppose that $L_{21}$ is unitarily implemented
by $\ca L_{21}$.
For any sequence $v_n$ converging to zero with respect
to $\norm{\cdot}_{\mu_*}$, it follows that
\be
W(L_{21}v_n)
=\ca L_{21}W(v_n)\ca L_{21}^\dag
\to1\ \text{strongly} .
\ee
Using \eqref{GsectionWeylNormConv} again, we conclude
that $\norm{L_{21}v_n}_{\mu_*}\to0$.
Since $L_{21}$ is (real) linear, it must therefore be bounded
with respect to the norm $\norm{\cdot}_{\mu_*}$.
The same argument applied to $\ca L_{21}^\dag$
establishes that $L_{21}^{-1}$ is also bounded (cf.\ Lemma~3.6 of \cite{ArakiYamagami1982}).
Consequently, $L_{21}$ admits a unique extension
to a bounded invertible operator on
$\wt{\ca R}\oplus\wt{\ca S}$, and the extension
preserves the symplectic form by continuity.
We are thus justified in applying the necessity
part of the Shale-Stinespring criterion.
In particular, if $\ca L_{21}$ exists, then
\be\label{GsectionShaleCond}
[L_{21},J_*]
\quad\text{is Hilbert--Schmidt on }
\wt{\ca R}\oplus\wt{\ca S} .
\ee

We will show that it is sufficient to examine a
particular component of this commutator in order to
establish the necessity of the trace-class condition.
Consider a pure memory label $v=(0;\mc,0)$, with
$\mc\in\ca E$.
From the definition of $J_*$, we have
\be
J_*v=(0;0,C\mc) ,
\ee
while from \eqref{L21Gsectiondef} we have
\be
L_{21}v=v .
\ee
Therefore,
\ba
L_{21}J_*v
&=(hC\mc;\lambda_{21}C\mc,C\mc) , \no
J_*L_{21}v
&=(0;0,C\mc) .
\ea
Subtracting these expressions gives
\be\label{GsectionShaleMemory}
[L_{21},J_*](0;\mc,0)
=(hC\mc;\lambda_{21}C\mc,0) .
\ee
In particular, the neutral component of this
commutator is $hC\mc$.
Since restriction to the memory subspace and projection
onto the neutral subspace are bounded operations
with respect to \eqref{GsectionHilbertNorm}, the
Hilbert--Schmidt condition \eqref{GsectionShaleCond}
requires that the map
\be
\begin{aligned}
\wt{\ca E}_C &\to \wt{\ca R} \\
\mc &\mapsto hC\mc
\end{aligned}
\ee
defined initially for smooth labels, extends to a
Hilbert--Schmidt operator.
But recall that $C:\wt{\ca E}_C\to
\wt{\ca E}_{C^{-1}}$ is an isometric isomorphism, as established in Lemma~\ref{LemmaCisometry} (which does not assume that $C$ is trace-class).
Composing the preceding map with $C^{-1}$, we
conclude that the map\footnote{This map can be defined initially on smooth functions $\gc \in \ca E$, and then extended to the completed domain.}
\be\label{GsectionDmap}
\begin{aligned}
D_h:\wt{\ca E}_{C^{-1}} &\to \wt{\ca R} \\
\gc &\mapsto h\gc
\end{aligned}
\ee
must also be Hilbert--Schmidt.

Let us examine what this condition entails.
From the Fourier expression for the neutral norm
derived in Sec.~\ref{SubsecNeutral} (see Eq.~\ref{mu0eval}), we have, for
any smooth $\gc\in\ca E$,
\ba
\norm{h\gc}_{\mu_0}^2
&=8\pi\int\!dk\,|k|
   \int_S\!\eps_S\,|\wh h(k)\gc|^2 \no
&=\left(8\pi\int\!dk\,|k||\wh h(k)|^2\right)
  \norm{\gc}_S^2 .
\ea
Introducing the real number $b_h\geq0$ defined by
\be\label{Gsectionbhdef}
b_h^2:=8\pi\int\!dk\,|k||\wh h(k)|^2 ,
\ee
we have
\be\label{GsectionhNorm}
\norm{h\gc}_{\mu_0}=b_h\norm{\gc}_S .
\ee
The number $b_h$ is finite since $h$ is smooth and
compactly supported, and it is strictly positive
whenever $h$ is not identically zero.
Let us therefore suppose that $\theta_1\ne\theta_2$,
so that $b_h>0$.
Consider the following result:
\begin{lemma}\label{LemmajHS}
If $D_h$ is bounded for some $h\ne 0$, then the identity map
on $\ca E$ extends uniquely to a bounded linear map
\be\label{Gsectionjmap}
j:\wt{\ca E}_{C^{-1}} \to \wt{\ca E}
\ee
The extension is independent of $h$.
If, furthermore, $D_h$ is Hilbert-Schmidt, then $j$ is also Hilbert-Schmidt.
\end{lemma}
\begin{proof}
See App.~\ref{PLemmajHS}.
\end{proof}
\noindent
The significance of this
result for the covariance operator $C$ is the following.
Let
\be
j^*:\wt{\ca E}\to\wt{\ca E}_{C^{-1}}
\ee
be the adjoint of $j$, with respect to the corresponding
real inner products.
For any $e,\gc\in\ca E$, we have
\ba
(\gc|j^*e)_{C^{-1}}
&=(j\gc|e)_S \no
&=(\gc|e)_S \no
&=(\gc|Ce)_{C^{-1}} .
\ea
Since $\ca E$ is dense in $\wt{\ca E}_{C^{-1}}$,
this implies that
\be
j^*e=Ce
\qquad\text{for all }e\in\ca E .
\ee
In particular, recalling that $C$ preserves $\ca E$,
we obtain
\be
jj^*e=Ce
\qquad\text{for all }e\in\ca E .
\ee
Therefore, the operator $jj^*$ provides a bounded
positive self-adjoint extension of $C$ to
$\wt{\ca E}$.
Moreover, since the Hilbert-Schmidt condition \eqref{GsectionShaleCond} requires $D_h$ to be Hilbert-Schmidt, and Lemma~\ref{LemmajHS} consequently implies that $j$ would be Hilbert-Schmidt, we conclude that $C = jj^*$ must be
trace-class,
\be\label{GsectionTraceC}
\tr \,C=\tr(jj^*)=\norm{j}_{\textrm{HS}}^2<\infty .
\ee
This proves that the trace-class condition on $C$
is necessary for the unitary equivalence of the Fock
representations associated with any two Goldstone
$\chi$-sections for which $\theta_1\ne\theta_2$.

It is worth emphasizing that this necessity result
was derived entirely from the Fock construction,
without presupposing the existence of the Gaussian
measure on $\wt{\ca E}$.
In particular, the trace-class condition appears here
not merely as a convenient assumption for constructing
the Schr\"odinger realization, but as a requirement
for the independence of the quantization with respect
to the choice of Goldstone $\chi$-section.

Notice that the argument above does not apply when
$\theta_1=\theta_2$, since in that case $b_h=0$.
However, since we are interested in equivalence
between the representations associated with
\emph{all} admissible choices of $\chi$, the preceding
result is sufficient to establish the necessity of
$\tr C<\infty$.
We will now show that this condition is also sufficient,
by explicitly constructing the unitary intertwiner
for any pair of Goldstone $\chi$-sections.

\subsection{Explicit unitary intertwiner}
\label{subsecUnitaryGchange}

Let us now reinstate Assumption~\ref{assumpCtrace},
so that the memory covariance operator $C$ admits a
trace-class extension to $\wt{\ca E}$.
In this case, both representations admit the
Schr\"odinger realization constructed in
Sec.~\ref{subsecFullRep},
\be
\ca H\simeq L^2(\wt{\ca E},\ca H_0;\nu_C) ,
\ee
where the Gaussian measure $\nu_C$, with covariance characterized by
$C$, is the same for both representations.

In view of the desired transformation of the memory
operators in \eqref{GsectionQuantumTransf}, we expect
the unitary intertwiner $\ca L_{21}$ to leave the
memory configuration variable $m$ unchanged.
That is, it should act pointwise on wavefunctions,
possibly acting non-trivially within the neutral
fiber over $m$.
In fact, the first relation in
\eqref{GsectionQuantumTransf} suggests that this
action should consist of a memory-dependent
displacement of the neutral field operators.
As we shall see, such a displacement must in general
be supplemented by a memory-dependent phase in order
to also implement the desired transformation of the
Goldstone probes. 
Explicitly, we will show that the operator
\be\label{GsectionUnitaryL21}
(\ca L_{21}\bPsi)(m)
:=
e^{-i\lambda_{21}\norm{m}_S^2/8\pi}
e^{-i\Phi_{hm}/4\pi}
|\bPsi(m)\rra 
\ee
with $h=\theta_1-\theta_2$ and $\lambda_{21}$ given in \eqref{lambda21Gsectiondef}, is well-defined and unitary on $\ca H$, and implements the desired transformation associated with the change $\chi_1 \to \chi_2$.

Notice that, although $m$ need not belong to
$\ca E$, the label $hm$ is a well-defined element of
$\wt{\ca R}$.
Indeed, according to \eqref{GsectionhNorm}, the map
$\gc\mapsto h\gc$, initially defined for $\gc\in\ca E$,
extends uniquely to a continuous real linear map
from $\wt{\ca E}$ into $\wt{\ca R}$, satisfying
\be
\norm{hm}_{\mu_0}=b_h\norm{m}_S .
\ee
In particular, the neutral Weyl operator appearing
in \eqref{GsectionUnitaryL21} is well-defined for
every $m\in\wt{\ca E}$.
Furthermore, since the neutral Weyl operators are
strongly continuous with respect to the 1-particle
Hilbert space norm, the map
\be
m\mapsto
e^{-i\lambda_{21}\norm{m}_S^2/8\pi}
e^{-i\Phi_{hm}/4\pi}
\ee
is strongly continuous from $\wt{\ca E}$ into the
space of unitary operators on $\ca H_0$.
Consequently, the transformed wavefunction $\ca L_{21}\bPsi$ is measurable whenever $\bPsi$ is.
Also, it acts unitarily within each neutral fiber,
so for any $\bPsi\in\ca H$,
\ba
\norm{\ca L_{21}\bPsi}_{\ca H}^2
&=\int\!d\nu_C(m)\,
  \norm{(\ca L_{21}\bPsi)(m)}_{\ca H_0}^2 \no
&=\int\!d\nu_C(m)\,
  \norm{\bPsi(m)}_{\ca H_0}^2 \no
&=\norm{\bPsi}_{\ca H}^2 .
\ea
Finally, its inverse is given explicitly by
\be
(\ca L_{21}^{-1}\bPsi)(m)
=
e^{i\lambda_{21}\norm{m}_S^2/8\pi}
e^{i\Phi_{hm}/4\pi}
|\bPsi(m)\rra .
\ee
In fact, recalling that $\lambda_{12}=-\lambda_{21}$ and $h \to -h$ under exchange of $1\leftrightarrow 2$,
we see that
\be
\ca L_{21}^\dag=\ca L_{21}^{-1}=\ca L_{12} .
\ee
Thus, $\ca L_{21}$ is a well-defined unitary operator
on $\ca H$. 
It remains to verify that it indeed
intertwines the two representations, in the sense of
\eqref{GsectionIntertwiningCond}. Together with the
necessity result established in
Sec.~\ref{subsecTraceCneed}, this will complete
the proof of the following theorem:
\begin{theorem}\label{ThmGsectionIndep}
Let $C:\ca E\to\ca E$ be a continuous linear
automorphism, symmetric and positive-definite with
respect to $(\cdot|\cdot)_S$.
The Fock representations of the Weyl algebra
associated with $\ca F$, constructed with fixed
$J_0$ and $C$, are unitarily equivalent for all
choices of Goldstone $\chi$-sections of the form
\eqref{GenGsection} if and only if $C$ admits a
trace-class extension to $\wt{\ca E}$.
More specifically, if $C$ is trace-class, the unitary
intertwiner between any two such representations is
given explicitly, in the Schr\"odinger realization,
by \eqref{GsectionUnitaryL21}.
Conversely, the existence of a unitary intertwiner
between the representations associated with any two
profiles for which $\theta_1\ne\theta_2$ already
implies the trace-class condition on $C$.
\end{theorem}
\begin{proof}
See App.~\ref{PThmGsectionIndep}.
\end{proof}

The action of $\ca L_{21}$ on the Weyl operators
associated with the memory, neutral and Goldstone probe components of the
symplectic decomposition is given respectively in \eqref{GsectionMemWeylTransf},
\eqref{GsectionNeutralWeylTransf} and
\eqref{GsectionGPWeylTransf}.
We emphasize the essential role played by the scalar phase
in the definition \eqref{GsectionUnitaryL21}.
While the memory-dependent neutral displacement
alone is sufficient to reproduce the transformations
of both the memory and neutral operators, the
additional quadratic phase is needed, in general,
to recover the correct transformation of the
Goldstone probes.
This is a consequence of the fact that Goldstone
probes translate the memory configuration variable,
and hence are sensitive to relative phases between
wavefunctions at different values of $m$.

A nice property of the intertwiner given in \eqref{GsectionUnitaryL21} is that it composes non-projectively under successive changes of the profile. That is, under the changes
\be
\chi_1 \to \chi_2 \to \chi_3
\ee
the combined transformation satisfies
\be
\ca L_{31} = \ca L_{32} \ca L_{21}
\ee
without extra phases. This can be easily verified by noticing that $h_{31} = h_{32} + h_{21}$, where $h_{ij} := \theta_j - \theta_i$, and $\lambda_{31} = \lambda_{32} + \lambda_{21} - 2 \int\!du\, h_{21}\pu h_{32}$, and using relation \eqref{GsectionNeutralWeylRel} for the composition of the neutral Weyl operators.

It should be emphasized that the unitary equivalence
established above concerns the representations of
the observable algebra, and not the particular
choice of Fock vacuum within each representation.
In fact, in the common Schr\"odinger realization
the Fock vacuum is always represented by the
constant wavefunction
\be
\bPsi_\Om(m)=|\Om_0\rra ,
\ee
whereas its image under the unitary intertwiner is
given by
\be\label{GsectionVacuumTransf}
\ca L_{21}\bPsi_\Om(m)
=
e^{-i\lambda_{21}\norm{m}_S^2/8\pi}
e^{-i\Phi_{hm/4\pi}}
|\Om_0\rra .
\ee
Thus, the vacuum of one representation is generally
identified with a different state in the other
representation.
In particular, when $h\ne0$, this state describes
memory-dependent coherent excitations of the neutral
sector, so it is generally not a product state
with respect to the neutral and endpoint Hilbert
spaces.
Nevertheless, since the intertwiner leaves the
memory operators unchanged, the memory probability
distribution on this state is the same as that
of the original Fock vacuum.
In conclusion, while a choice of Goldstone
$\chi$-section may affect the choice of a particular
state in the quantum theory, it does not affect
the quantum representation itself, provided that
$C$ is trace-class.
The Goldstone $\chi$-section can therefore be
regarded as a genuinely auxiliary structure in the
quantization.
This is in contrast with the choice of memory
covariance operator $C$, which can lead to unitarily
inequivalent representations.

\section{Discussion}
\label{SecDiscussion}

In this paper we have constructed a quantization of the
Ashtekar-Streubel phase space of radiative gravitational
modes at null infinity, on a separable Hilbert space,
in which memory is \emph{not superselected}. We have
upheld the philosophy that only proper observables
deserve to be quantized and, inspired by Isham's group-theoretic perspective, that
the algebra of observables selected for quantization
should exponentiate to a group of symplectomorphisms with dense orbits in the phase space. In particular,
the Goldstone probes, introduced in
\cite{silva2026algebra}, played a crucial role in the
quantization, for they are precisely the observables
that do not commute with memory.
In this discussion, we explore the physical
implications of our main results, comment on the relation of our
construction to others in the literature, and anticipate
some of the results that will appear in Part II of this series of papers
\cite{AndradeNullInfinityII}.

The very observables that allow
us to avoid memory superselection are also responsible
for the failure of the conventional Fock prescription.
In fact, the usual decomposition into positive and
negative frequencies leads to a logarithmically
divergent norm for the would-be 1-particle state
$\G_\a|\Om\ra$ precisely when $\G_\a$ is a Goldstone
probe. Nonetheless, as emphasized in Sec.~\ref{subsecFock},
such a decomposition is only a particular way of
introducing a complex structure $J$ on the space of
smearings $\ca F$, compatible with the symplectic form $\omega$ on the same space.
As we have seen, a suitable choice of $J$ does allow
us to accommodate the Goldstone probes in a Fock
quantization. Interestingly, even before exhibiting such a
complex structure, we were able to show that no
choice of $J$ could render the Fock vacuum invariant
under global time translations. Indeed,
Theorem~\ref{TheoremNoRegTIstate} establishes that
any state on the Weyl algebra associated with $\scr U$
which is invariant under even a single non-trivial
global time translation is necessarily non-regular
along \emph{every} direction corresponding to a
Goldstone probe. Thus, the obstruction to having a
normalizable time-translation-invariant vacuum in a
regular quantization is considerably more general
than one might have anticipated, being independent
even of the adoption of the Fock prescription.
As argued in Sec.~\ref{SubsecNoTIFock}, we see no
fundamental issue with this conclusion from the
perspective of the radiative phase space.
However, an important question arises when attempting
to relate the radiative theory to the bulk theory,
as would be relevant for the description of
gravitational scattering. How could a radiative
theory admitting no normalizable translation-invariant
state be reconciled with a bulk theory admitting a
normalizable translation-invariant vacuum?
Whether gravitational scattering can be described
by a unitary $S$-matrix between incoming and outgoing
Hilbert spaces of the type constructed here remains
an open question.

Our main result, stated in Theorem~\ref{TheoremRegUnirrep},
is the construction of a strongly continuous,
irreducible, unitary representation of the Weyl algebra
associated with $\scr U$, on a separable Hilbert space,
in which memory is not superselected. This fully
satisfies Requirement~1 of Sec.~\ref{SubsecGenReq}.
To appreciate the physical significance of this result,
let us consider, for simplicity, the case where $C$
is trace-class. In the Schr\"odinger
realization states are described by wavefunctions
$\bPsi(m)$ of the memory, taking values in the neutral
Fock space $\ca H_0$. The memory observables act by
multiplication and the news observables, although acting
non-trivially on $\ca H_0$, also act independently at
each $m$. Consequently, if we restricted ourselves to
measurements of memory and news, we would have no way
of distinguishing $\bPsi(m)$ from
$e^{i\theta(m)}\bPsi(m)$, for any real function $\theta$
of the memory. The Goldstone probes, on the
other hand, generate translations in the memory
variables and are thus sensitive to relative phases
between different memories.
It is also interesting to notice that, in order to
construct the quantum theory, we did not have to
specify \emph{a priori} the space of memory
configurations on which the wavefunctions should
be defined. In a sense, it is the representation
itself that tells us what this space should be.
Indeed, as discussed in Sec.~\ref{SubsecSchrodinger},
the vacuum expectation values of the exponentiated
memory observables determine a Gaussian measure
$\nu_C$ which, for trace-class $C$, can be realized
on the completion $\wt{\ca E}$ of the classical
space of memories $\ca E$ with respect to the
$L^2$ norm on the sphere. Curiously, although
$\ca E$ is dense in $\wt{\ca E}$, it has zero
$\nu_C$-measure.\footnote{Indeed, $\ca E$ is contained in the Cameron-Martin space of $\nu_C$, which itself has zero $\nu_C$-measure (see Proposition~1.27 of \cite{DaPrato2006}).} Thus, we could change the values
of a wavefunction on \emph{all} classically
allowed memory configurations without changing
the quantum state it represents.

In order to build this representation, and in particular to construct a complex structure on
$\ca F$, we made two choices of rather different natures.
First we chose a Goldstone section, determining the
symplectic splitting of $\ca F$ into the neutral and
endpoint sectors. This allowed us to use the usual
frequency decomposition in the neutral sector to define $J_0$, which is singled out
by assuming translation invariance of the neutral vacuum,
as shown in Theorem~\ref{TheoremUniqueJ0}. 
Second, in
order to define a complex structure on the endpoint
sector, we chose the operator $C$ characterizing the vacuum fluctuations of memory. Since there is no
preferred Goldstone probe associated with a given
$\gc\in\ca E$, it would be quite unsatisfactory if the
first choice were to affect the quantum theory. In
Sec.~\ref{SecChangeGsec} we have shown that, for fixed
$J_0$ and $C$, the representations are unitarily
equivalent for all choices of Goldstone $\chi$-sections
if and only if $C$ is trace-class. 
It is worth recalling that $\chi$-sections are a special class of Goldstone sections determined by a given real, angle-independent profile $\chi(u)$, with $\chi_+ \ne \chi_-$, which embeds $\ca E$ into $\ca F$ as 
\be
\gc(\ang) \mapsto
\frac{\chi(u)}{\chi_+-\chi_-}\gc(\ang) \,.
\ee
We have not addressed in this paper unitary equivalence of the representation under general changes of Goldstone sections.
On the other hand, even a change in the overall scale
of $C$ leads to inequivalent representations. For
instance, replacing $C$ by $2C$ amounts to squeezing
each of the infinitely many independent ``harmonic
oscillators'' in the endpoint sector by the same amount.
It follows immediately from the Shale-Stinespring
criterion (Sec.~\ref{subsecTraceCneed}) that such a
transformation cannot be unitarily implemented.
This is the sense in which Requirement~2 of
Sec.~\ref{SubsecGenReq} is only partially satisfied.

It remains to be understood whether there are physical
principles, perhaps involving the bulk theory, that
would select a preferred class of memory covariances.
In particular, the other physical requirements advocated in Sec.~\ref{SubsecGenReq} could strongly constrain $C$.\footnote{In fact, they constrain $C$ ``too strongly'', as revealed by the obstruction in implementing Lorentz boosts, discussed below and more extensively in Part II.} 
Regarding constraints coming from the bulk theory,
it is interesting to consider the memory correlators
recently computed by Herrmann, Moult, Oertel,
Parra-Martinez and Sahoo \cite{HerrmannEtAl2026},
who take as their initial state a scalar particle
of mass $\mu$ at rest and study its decay into
two gravitons. Adapting to our conventions, the outgoing state produced by this
process, to leading order in perturbation theory, is found to have memory covariance characterized by $2\pi C_\text{decay}$,\footnote{Here we divide their correlators by the ``decay weight'' and use the addition theorem for spin-weighted spherical harmonics (see, e.g., Theorem~2 of \cite{MonteverdiWinstanley2024}) to read off the eigenvalues.} with
\be
C_\text{decay} e_{lm}= \frac{4\left( 1 + (-1)^l\right)\mu^2}{(l-1)l(l+1)(l+2)}\,e_{lm} \,,
\ee
where $e_{lm}$ are defined in \eqref{elmdef}.
Curiously, the non-zero eigenvalues have the same large-$l$ behavior as our example in \eqref{Ctraceclassexemple}
with $s=2$. In particular, $C_\text{decay}$ is trace-class, with $\tr\,C_\text{decay}=2\mu^2$.
The absence of odd $l$'s
is easily understood since, at this order, the two gravitons are emitted with equal energies in
antipodal directions.
Of course, there is no reason to identify $C_\text{decay}$
with $C$, since the latter characterizes the memory
fluctuations in our Fock vacuum. 
In fact, if the fluctuations of the odd
multipoles vanished exactly, no normalizable state in
our Hilbert space could reproduce these memory
statistics.\footnote{To see this, consider $M_{e_{30}}$. Since both its expectation value and its variance would vanish in such a state, a measurement of $M_{e_{30}}$ would yield zero with certainty. The corresponding wavefunction would therefore have to be supported on the set of memories $m$ satisfying $(m|e_{30})_S=0$. But this set has measure zero with respect to $\nu_C$, since $(m|e_{30})_S$ is a Gaussian variable of strictly
positive variance in our Fock vacuum. Consequently,
such a wavefunction would correspond to the zero
vector in $\ca H$.}
We should not, however, interpret this as a problem merely because of this leading-order calculation, since even arbitrarily small fluctuations in the odd multipoles could circumvent this obstruction. Indeed, at higher orders in perturbation theory, the scalar can decay into more than two gravitons, in which case the angular distribution in an individual decay need no longer be antipodally symmetric.

More generally, suppose now that, by considering different initial states,
we could determine the probability distributions of
memory in a sufficiently large family of outgoing
states. For which choices of $C$, if any, could all
these distributions be reproduced by wavefunctions
belonging to our Hilbert space $\ca H$?
Recall that the
probability of finding the memory in a given set
$A\subset\wt{\ca E}$, in a normalized state
$\bPsi$, is
\be
\textrm{Prob}(m\in A; \bPsi)=\int_A\!d\nu_C(m)\,
\norm{\bPsi(m)}_{\ca H_0}^2 \,.
\ee
Thus, the sets of memory configurations that have zero
probability in \emph{every} state are precisely the sets
of $\nu_C$-measure zero. If the outgoing states produced by the bulk dynamics span a dense subspace of $\ca H$, it would
therefore be possible, at least in principle, to
determine the \emph{measure class} of $\nu_C$ from
the bulk theory.
After all, if all the outgoing
wavefunctions vanish on a given set, so does any
superposition thereof.
This is one way in which the bulk theory could supply a criterion for selecting $C$.

It is instructive to compare our construction with
that of Prabhu and Satishchandran
\cite{Prabhu:2024zwl}. Given a memory configuration,
they consider the direct integral of the corresponding
memory Fock spaces over its Lorentz orbit. This yields
a separable Hilbert space carrying a unitary
representation of the BMS group. While all the linear
observables considered there commute with memory,
the Lorentz charges generate transformations that
mix different memories along the orbit. Thus, memory
is not superselected \emph{within} a given Lorentz orbit,
although memories belonging to disjoint Lorentz
orbits are still superselected with respect to one
another. In our construction, on the other hand,
the memory can be shifted by an arbitrary
$m_0\in\ca E$ simply by acting with the unitary
operator $e^{-iG_{m_0}/4\pi}$.
Moreover, from the perspective adopted in this
paper, it is important that the linear observables
\emph{by themselves} be represented irreducibly.
Indeed, as discussed in Sec.~\ref{SubsecGenReq},
since the algebra $\scr U$ is already
complete-exponentiable, we would require that an
admissible representation of any larger algebra
containing $\scr U$, such as one obtained by adjoining
the Lorentz charges, restrict to an irreducible
representation of $\scr U$.

Let us comment on some related constructions in other
field theories. In the case of the massless scalar field
in $1+1$ dimensions, the usual Fock quantization suffers
from an infrared divergence unless one restricts the
smearings to have vanishing integral. In order to lift
this restriction, Derezi\'nski and Meissner
\cite{DerezinskiMeissner2006} introduce compensating
functions and an additional canonical pair. They also
construct a unitary operator implementing a change of
the compensating functions (see also  \cite{BahnsFredenhagenRejzner2021}). The analogy with our
construction becomes particularly clear upon writing
\be
\pu(R\a)=\pu\a-(\pu\chi)\Delta\a \,.
\ee
where $\chi_- = 0$ and $\chi_+ = 1$.
Since $\pu\chi$ has unit integral, the subtraction
removes precisely the zero frequency component of
$\pu\a$. In our case, we have a whole function on the
sphere, $\Delta\a$, to be compensated for, and the
unitary implementability of a change of $\chi$ involves
a summability condition on the angular modes.
A similar subtraction was employed by Fredenhagen,
Prohazka and Tiefenbacher \cite{Fredenhagen2026}
for a scalar field at null infinity. Interestingly,
the unitary operator implementing a change of profile
in their non-regular vacuum representation also
involves a phase quadratic in the memory
(see their Eq.~(B.21)).
In electromagnetism, a similar role is played by the
redefinition of the variable conjugate to memory in
the classical symplectic splitting of Flanagan and
Shehzad \cite{FlanaganShehzad2023}. 
A similar symplectic splitting was employed by
Chandrasekaran and Flanagan in their
analysis of the spin-$2$ degrees of freedom of
gravity on finite null hypersurfaces \cite{Chandrasekaran:2023vzb}. In particular,
their Eq.~(7.37) is closely analogous to our
$E\a$, given in \eqref{Edef}, with the difference that they perform
the splitting directly on the phase space, whereas
we do so on the space of smearings.

Perhaps the closest parallel to our quantum
construction is found in the work of Herdegen on
asymptotic electrodynamics
\cite{Herdegen1998,Herdegen2025}.
To appreciate the analogy, let us consider the free
outgoing electromagnetic field and denote its
asymptotic vector potential by $A$, regarded as a
$u$-dependent 1-form on the sphere. The analogues
of the shear and news are then $A$ and $\pu A$,
respectively, and $\Delta A$ is the electromagnetic memory \cite{Bieri:2013hqa,Pasterski:2015zua}. The classical
analogue of our shear-news function $\G_\a$ is
\be
\G_V^{\rm EM}
:= \frac{1}{4\pi}\int\!\eps_\scri\,
\big(V\cdot\pu A - A\cdot\pu V\big) \,,
\ee
where the dot denotes contraction with the unit
sphere metric and $V$ is a test potential satisfying
$V_+=0$, with $V_-$ purely electric. In this
respect, the algebra considered there is analogous
to our one-sided algebra $\scr U_-$. Just as our $W_\a$ shifts $m$
by $4\pi\Delta\a$, Herdegen's Weyl operator $W(V)$
shifts the electromagnetic memory by $\Delta V$.
Thus, the observables associated with what he
calls ``infrared-singular'' test fields, i.e.,
those with $\Delta V\ne0$, play precisely the
role of our Goldstone probes.
Interestingly, he arrives at a quantization
rather similar to ours by proceeding in essentially
the opposite order. In Sec.~VI of \cite{Herdegen1998}, he takes
as the starting point a Poincar\'e-invariant
extension of the usual Fock vacuum of the
infrared-regular fields to the full electromagnetic
Weyl algebra. In the corresponding representation,
the vacuum has definite (vanishing) memory, and
an arbitrarily small change of memory takes it
into an orthogonal state.
In order to recover regularity, he proposes to
replace the (uncountable) direct \emph{sum} of
Hilbert spaces, one for each value of the memory,
by a direct \emph{integral} with respect to a
measure quasi-invariant under the memory shifts. For a suitable Gaussian measure,
he obtains a regular, irreducible representation
in which spacetime translations are unitarily
implemented with positive energy, although there
is no translation-invariant vacuum. (An explicit Fock realization of this representation is given in \cite{Herdegen2025}.) 
In our case, we instead \emph{start} with the Fock prescription, and the description of the Hilbert space in terms of wavefunctions
of memory, including the Gaussian nature of the
measure, \emph{emerges} from the construction. This
difference is particularly interesting in regard
to the trace-class condition. In Herdegen's case,
this condition is already implicit in taking a
Gaussian measure on the Hilbert space of
square-integrable memories. In our case, the Fock
construction can be carried out without assuming
that $C$ is trace-class. We are then led
precisely to this condition by demanding that the
quantization be independent, up to unitary
equivalence, of the choice of Goldstone
$\chi$-section.

Finally, let us briefly mention some results from Part II \cite{AndradeNullInfinityII}, which concerns the unitary implementation of the BMS group of asymptotic symmetries and the ultraviolet structure of the theory.
A necessary condition for the implementability of global time translations is already implicit in Theorem~\ref{ThmGsectionIndep}.
Given a Goldstone $\chi$-section, let
$\chi_t(u):=\chi(u-t)$. It follows immediately from the
definitions of $R_\chi$ and $E_\chi$ that
\be
\ca I_{\chi_t}(\ca T_t\a)
=(\ca T_t R_\chi\a;E_\chi\a,\Delta\a) \,.
\ee
Thus, if we translate the profile together with the
smearing, all we need to do is to implement an ordinary
time translation in the neutral sector.
Since this is
always possible, as $J_0$ commutes with $\ca T_t$,
implementing a time translation at fixed $\chi$ is
equivalent to implementing the change of profile
from $\chi_t$ back to $\chi$.
Because
$\chi_t\ne\chi$ for $t\ne0$, we see that even the
implementation of a single non-trivial time translation
requires $C$ to be trace-class.
We will show that this condition is also sufficient to guarantee the existence of a strongly continuous group of time translations with
a positive generator. 
Furthermore, a trace-class $C$ ensures that
all smooth supertranslations can be unitarily implemented,
and the generators of the four global translations
can be chosen to commute and have joint spectrum equal to the closed future light cone. 
The trace-class condition also has interesting
consequences for the ultraviolet behavior of the
theory. In particular, we will show that, for trace-class $C$, our Fock vacuum satisfies the Hadamard condition
on the news algebra proposed in \cite{Prabhu:2024zwl}.
In fact, subtracting from the news 2-point function
in our Fock vacuum the universal singular term
appearing in this condition,
one is left with a remainder which is smooth and
compactly supported in the time variables and
square-integrable in the angular variables.
Regarding Lorentz transformations, rotations
can also be implemented if, for instance, $C$ is taken
to be rotationally invariant. Boosts, however, pose a much more
serious difficulty. Since a Lorentz transformation acts
on the memory, a necessary condition for its unitary
implementation is that it preserve the measure class of
$\nu_C$. In particular, if a set of memories has zero
probability in \emph{every} state, its Lorentz transform
must have this same property. This condition can fail
even for rotationally invariant, trace-class choices of
$C$.\footnote{Similar difficulties have been pointed out before,
e.g., in
\cite{Prabhu:2022zcr}.} 
Thus, as we will discuss in more detail in Part~II,
the implementation of the full BMS group faces
a severe obstruction. Indeed, while global
time translations can be unitarily implemented
despite the absence of an invariant vacuum, in
the case of boosts it is the very existence of
a unitary implementation that is at stake.

\subsection*{Acknowledgements}

I would like to thank Abhay Ashtekar, Ted Jacobson, Simon Langenscheidt, Gautam Satishchandran and Simone Speziale for useful conversations on the topics of this paper.
I acknowledge the use of ChatGPT (Sol and Astra).\footnote{I used these models primarily to discuss
technical questions in functional analysis, including
possible approaches to some of the proofs. I also
obtained feedback on drafts of the paper and
considered suggestions for the wording of individual
passages. I conceived and developed this work, wrote
the manuscript and take full responsibility for
its contents.}
This work was supported in part by Perimeter Institute for Theoretical Physics. 
Research at Perimeter Institute is supported in part by the Government of Canada through the Department of Innovation, Science and Economic Development and by the Province of Ontario through the Ministry of Colleges and Universities.

\bigskip\bigskip
\appendix

\section{Notation and conventions}
\label{AppNotation}

\begin{itemize}[
	label=,
     labelsep=1.7em,
     itemsep=7pt,
     leftmargin=2em,
     itemindent=-2em
]

\item[] \un{\it Scri}~~
We denote future null infinity, $\scrip$, simply by $\scri$
and points in $\scri$ as 
\[
x=(u,\ang) \,,
\]
where
$u\in\bb R$ is the affine parameter along null rays and
$\ang\in S^2$. The future-pointing null vector is denoted
by $n=\pu$, and we write simply $\pounds_n=\pu$.
The volume elements on $\scri$ and $S^2$ are
respectively $\eps_\scri=du\w\eps_S$ and $\eps_S$.
Integrals without specified limits indicate integration
over the whole domain, e.g.,
$\int\!du:=\int_{-\infty}^{+\infty}\!du$, and integrals
over the sphere are indicated by $\int_S$.
For any function $f$ on $\scri$ admitting endpoint limits,
\[
f_\pm(\ang):=\lim_{u\to\pm\infty}f(u,\ang) \,.
\]

\item[] \un{\it Newman-Penrose}~~
In the Newman-Penrose formalism, the shear $\s_{ab}$ and
news $N_{ab}=2\pounds_n\s_{ab}$ are described by complex
functions on $\scri$, $\s$ and $N=-\pu\bar\s$, with
spin-weights $2$ and $-2$, respectively.
Complex-conjugation is denoted with a bar, $\s\mapsto\bar\s$.
The space of smooth, complex spin-$s$ functions on a
manifold $\ca M$ is denoted by $C^\infty(\ca M,\bb C_s)$.
The space of smooth, purely electric, spin-$2$ functions
on the sphere is denoted by 
\[
\ca E:=\eth^2 C^\infty(S^2,\bb R)
\]
and the projector onto the electric part by $P_{\ca E}$.

\item[] \un{\it Fourier transform}~~
We often omit the angular variable and write, e.g.,
$f(u)$ for $f(u,\ang)$. We denote the Fourier transform
with a hat, with the convention
\[
\wh f(k) := \frac{1}{\sqrt{2\pi}}
\int\!du\,e^{-iku}f(u) \,.
\]
We write $\wh\eps_\scri=dk\w\eps_S$ and denote its
restriction to $\wh\scri_+\simeq\bb R^+\times S^2$
(i.e., $k>0$) by $\epsF$.

\item[] \un{\it Phase space}~~
The phase space is denoted by $\ca P$, with symplectic
form $\Om$, and the exterior derivative by $\d$.
We identify $\ca P$ with the real Fr\'echet space of
shears, $\ca F$, whose topology is defined by the
seminorms $\norm{\cdot}_n$. The space of (conjugated)
news $\bar N$ is thus $\pu\ca F$.
The letters $\l\in\pu\ca F$ and $\a\in\ca F$ are used
for the smearing parameters of the shear and news,
respectively, in the shear-news function $\G_{\l,\a}$.
We write simply 
\[
\G_\a:=\G_{\pu\a,\a}\,.
\]
Memory observables are denoted by 
\[
M_\mc = \G_\mc \,,
\]
with $\mc\in \ca E$.

\item[] \un{\it Time translations}~~
Global time translations, generated by the total Bondi
flux $H=F_1$, are denoted by $T_t$ on the phase space
and by $\ca T_t=T_{-t}$ on the space of labels, i.e.,
\[
(T_t\s)(u)=\s(u+t) \,,\qquad
(\ca T_t\a)(u)=\a(u-t) \,.
\]

\item[] \un{\it Heisenberg and Weyl algebras}~~
The Heisenberg algebra is denoted by $\scr U$ and its
elements by $\G_\a+a$, or simply $(\a,a)$, with $a\in\bb R$.
The symplectic form on the space of labels is denoted by
$\om$, so $\{\G_\a,\G_\b\}=\om(\a,\b)$.
We use the same symbol $\G_\a$ for the corresponding
quantum observable. Our convention for the Weyl operators is
\[
W_\a:=e^{-i\G_\a} \,,\qquad
W_\a W_\b=e^{-i\om(\a,\b)/2}W_{\a+\b} \,.
\]

\item[] \un{\it Goldstone sections}~~
We write $\Delta\a:=\a_+-\a_-$. A Goldstone section is
a continuous linear map $\scr G:\ca E\to\ca F$ satisfying
$\Delta\scr G(\gc)=\gc$. We denote by $\chi$ the profile
defining a Goldstone $\chi$-section,
\[
\scr G_\chi(\gc):=\frac{\chi}{\chi_+-\chi_-}\gc \,,
\]
where $\chi$ is a smooth real function of $u$, with
$\pu\chi$ compactly supported and $\chi_+\ne\chi_-$.
In Sec.~\ref{SecQuantumRep}, we particularize to $\chi_-=0$ and $\chi_+=1$, so
$\scr G_\chi(\gc)=\chi\gc$.

\item[] \un{\it Symplectic splitting}~~
The neutral sector, $\ca R$, is the space of functions in
$\ca F$ with vanishing endpoint values. The endpoint sector
is denoted by $\ca S:=\ca E\oplus\ca E$.
In the symplectic splitting $\ca F\simeq\ca R\oplus\ca S$
associated with $\scr G_\chi$, we write
\[
(\r;\mc,\gc):=\ca I_\chi\a=(R\a;E\a,\Delta\a) \,,
\]
where $\r$, $\mc$ and $\gc$ are respectively the neutral,
memory and Goldstone components of $\a$. We write $R_\chi$
and $E_\chi$ to make the dependence on $\chi$ explicit.
For $\chi_-=0$ and $\chi_+=1$, we have
\[
R\a=\a-\a_- -\chi\Delta\a \,,\qquad
E\a=\a_-+2\kappa(R\a) \,,
\]
where
$\kappa(\r):=P_{\ca E}\int\!du\,\r\pu\chi$.

\item[] \un{\it Memory covariance}~~
The memory covariance operator $C:\ca E\to\ca E$ is a
continuous linear automorphism, symmetric and positive-definite
with respect to the real inner product
\[
(\mc_1|\mc_2)_S:=\int_S\!\eps_S\,\ol{\mc_1}\,\mc_2 \,.
\]
We write
\[
(\mc_1|\mc_2)_C:=(\mc_1|C\mc_2)_S \,,\qquad
(\gc_1|\gc_2)_{C^{-1}}:=(\gc_1|C^{-1}\gc_2)_S \,.
\]
The corresponding norms are denoted by $\norm{\cdot}_S$,
$\norm{\cdot}_C$ and $\norm{\cdot}_{C^{-1}}$.

\item[] \un{\it Completions of $\ca E$}~~
The completions of $\ca E$ in the norms $\norm{\cdot}_S$,
$\norm{\cdot}_C$ and $\norm{\cdot}_{C^{-1}}$ are denoted respectively
by
\[
\wt{\ca E}\,,\quad\wt{\ca E}_C\,,\quad\wt{\ca E}_{C^{-1}}\,.
\]

\item[] \un{\it 1-particle Hilbert spaces}~~
We denote a complex structure compatible with $\om$ by $J$
and the associated real inner product by
$\mu(\a,\b):=\om(\a,J\b)$. The completion of $\ca F$ in
the norm $\norm{\cdot}_\mu$ is the 1-particle Hilbert
space $\wt{\ca F}$, with
\[
i|\a\ra=|J\a\ra \,,\qquad
\la\a|\b\ra=\mu(\a,\b)+i\om(\a,\b) \,.
\]
Complex inner products are anti-linear in the first entry.
We use subscripts $0$ and $S$ for the corresponding
structures in the neutral and endpoint sectors, e.g.,
$\om_0$, $J_0$, $\mu_0$ and $\om_S$, $J_S$, $\mu_S$.
In particular, $J_0=\scr H$ is the Hilbert transform in $u$
and $J_S(\mc,\gc)=(-C^{-1}\gc,C\mc)$.
The completions of $\ca R$ and $\ca S$ in the norms
$\norm{\cdot}_{\mu_0}$ and $\norm{\cdot}_{\mu_S}$ are
denoted by $\wt{\ca R}$ and $\wt{\ca S}$, respectively, so
\[
\wt{\ca F}\simeq\wt{\ca R}\oplus\wt{\ca S} \,,\qquad
\wt{\ca S}\simeq\wt{\ca E}_C\oplus\wt{\ca E}_{C^{-1}} \,.
\]

\item[] \un{\it Fock spaces}~~
The neutral and endpoint Fock spaces are denoted by
$\ca H_0$ and $\ca H_S$, respectively. We denote neutral
states with double angular brackets and endpoint states
with a subscript $S$. Thus, the full Hilbert space and
the Fock vacuum are written as
\[
\ca H=\ca H_0\otimes\ca H_S \,,\qquad
|\Om\ra=|\Om_0\rra\otimes|\Om_S\ra_S \,.
\]
The annihilation operators associated with the 1-particle
states $|\a\ra$, $|\r\rra$ and $|(\mc,\gc)\ra_S$ are
denoted by $a_\a$, $b_\r$ and $c_{(\mc,\gc)}$, respectively.

\item[] \un{\it Field operators}~~
Neutral field operators on $\ca H_0$ are denoted by
$\Phi_\r$, with $\r\in\wt{\ca R}$. Memory observables and
Goldstone probes on $\ca H_S$ are denoted by $M_\mc$ and
$G_\gc$, with $\mc\in\wt{\ca E}_C$ and
$\gc\in\wt{\ca E}_{C^{-1}}$, respectively.
We omit tensor products with the identity, writing simply
\[
\G_\a=\Phi_{R\a}+M_{E\a}+G_{\Delta\a} \,.
\]

\item[] \un{\it Schr\"odinger realization}~~
Memory configurations are denoted by $m\in\wt{\ca E}$.
For trace-class $C$, $\nu_C$ denotes the centered Gaussian
probability measure on $\wt{\ca E}$ with covariance $2\pi C$.
In this realization,
\[
\ca H_S\simeq L^2(\wt{\ca E},\bb C;\nu_C) \,,\qquad
\ca H\simeq L^2(\wt{\ca E},\ca H_0;\nu_C) \,.
\]
We denote the wavefunctions corresponding to $|\Psi\ra_S$
and $|\bPsi\ra$ by $\Psi(m)$ and $\bPsi(m)=|\bPsi(m)\rra$,
respectively. The neutral fiber over $m$ is denoted by
$\ca H_0(m)$. The memory observable $M_\mc$ acts by
multiplication by the function $\fr M\mc$, where
\[
(\fr M\mc)(m):=(m|\mc)_S \,,\qquad \mc\in\ca E \,.
\]
We extend $\fr M$ to $\wt{\ca E}_C$ by continuity in
$L^2(\wt{\ca E},\bb R;\nu_C)$.
The Cameron-Martin space of $\nu_C$ is
$\wt{\ca E}_{C^{-1}}$. Unitary translations along the
memory variables are denoted by $V_\gc$, with the
convention $e^{-iG_\gc}=V_{-4\pi\gc}$.

\item[] \un{\it Change of Goldstone section}~~
For two profiles $\chi_1$ and $\chi_2$, we denote the
change of components by $L_{21}:=\ca I_{\chi_2}\circ
\ca I_{\chi_1}^{-1}$ and the unitary operator intertwining
the two representations, when it exists, by $\ca L_{21}$.

\item[] \un{\it Other}~~
We use units where $\hbar=G=c=1$. The set of natural
numbers (not including zero) is denoted by $\bb N$.
\end{itemize}

\section{Proofs of Lemmas}
\label{AppProofLemm}

\addtocontents{toc}{\protect\setcounter{tocdepth}{1}}

In this appendix we collect the technical proofs of the Lemmas stated in the main text.

\subsection{Lemma~\ref{LemmaCisometry} (Sec.~\ref{subsecEndpoint})}
\label{PLemmaCisometry}

\emph{Isometric isomorphism between $\wt{\ca E}_C$ and $\wt{\ca E}_{C^{-1}}$.}

\begin{proof}
For any $\mc \in \ca E$, we have
\be
\begin{aligned}
\norm{C\mc}_{C^{-1}}^2
&= (C\mc|C^{-1}C\mc)_S \\
&= (C\mc|\mc)_S \\
&= (\mc|C\mc)_S \\
&= \norm{\mc}_C^2 .
\end{aligned}
\ee
Thus, $C$ defines an isometry between $\ca E$ equipped with
the norm $\norm{\cdot}_C$ and $\ca E$ equipped with the norm
$\norm{\cdot}_{C^{-1}}$. Since $\ca E$ is dense in
$\wt{\ca E}_C$, and $\wt{\ca E}_{C^{-1}}$ is complete,
$C$ admits a unique continuous linear extension
\be
C : \wt{\ca E}_C \to \wt{\ca E}_{C^{-1}} ,
\ee
which remains an isometry by continuity.
Moreover, since $C$ is an automorphism on $\ca E$, the image
of its extension contains $\ca E$ and is therefore dense
in $\wt{\ca E}_{C^{-1}}$. But the image of an isometry
from a complete space is closed. Consequently, the extension
is surjective, and hence an isometric isomorphism.
In particular, its inverse
\be
C^{-1} : \wt{\ca E}_{C^{-1}} \to \wt{\ca E}_C
\ee
is also an isometric isomorphism.

Now, for any $\mc,\zeta \in \ca E$, notice that
\be
(\mc|\zeta)_S = (\mc|C^{-1}\zeta)_C .
\ee
By the Cauchy-Schwarz inequality and the isometric property
of $C^{-1}$, we have
\be
\begin{aligned}
|(\mc|\zeta)_S|
&= |(\mc|C^{-1}\zeta)_C| \\
&\leq \norm{\mc}_C \norm{C^{-1}\zeta}_C \\
&= \norm{\mc}_C \norm{\zeta}_{C^{-1}} .
\end{aligned}
\ee
It follows that the original inner product admits a unique
continuous bilinear extension
\be
(\cdot\,|\,\cdot)_S :
\wt{\ca E}_C \times \wt{\ca E}_{C^{-1}} \to \bb R ,
\ee
given by $(\mc|\zeta)_S := (\mc|C^{-1}\zeta)_C$.
Uniqueness follows from the density of $\ca E$ in both
completed spaces.

Finally, consider the continuous linear map
\be
\begin{aligned}
\ca I : \wt{\ca E}_{C^{-1}}
&\to \wt{\ca E}_C^{\,*} \\
\zeta &\mapsto (\cdot|\zeta)_S .
\end{aligned}
\ee
Let $\ell \in \wt{\ca E}_C^{\,*}$ be an arbitrary continuous
linear functional. By the Riesz representation theorem,
there exists a unique $\psi \in \wt{\ca E}_C$ such that
\be
\ell(\mc) = (\mc|\psi)_C
\ee
for all $\mc \in \wt{\ca E}_C$.
Since $C$ is an isomorphism between the completed spaces,
there exists a unique $\zeta = C\psi \in \wt{\ca E}_{C^{-1}}$,
so that
\be
\ell(\mc) = (\mc|C^{-1}\zeta)_C = (\mc|\zeta)_S .
\ee
Thus, every continuous linear functional on $\wt{\ca E}_C$
is represented uniquely by an element of
$\wt{\ca E}_{C^{-1}}$ through the extended pairing,
establishing the isomorphism
\be
\wt{\ca E}_C^{\,*} \simeq \wt{\ca E}_{C^{-1}} .
\ee
Furthermore, by the isometric property of the Riesz
correspondence,
\be
\norm{\ell}_{\wt{\ca E}_C^{\,*}}
= \norm{\psi}_C = \norm{\zeta}_{C^{-1}} ,
\ee
so this isomorphism is also isometric when the dual space
is equipped with its standard dual norm.
\end{proof}

\subsection{Lemma~\ref{LemmaTraceC} (Sec.~\ref{subsecEndpoint})}
\label{PLemmaTraceC}

\emph{Extension of a trace-class $C$ to $\wt{\ca E}$.}

\begin{proof}
Let $\{e_n\}$ denote the orthonormal basis of electric
spherical harmonics introduced above, where the pair
of indices $(l,m)$ is collectively denoted by $n$.
Since $\wt{\ca E}$ is the completion of $\ca E$
with respect to $\norm{\cdot}_S$, this basis is also an
orthonormal basis of $\wt{\ca E}$.
For any $e\in\ca E$, the Cauchy--Schwarz inequality
with respect to the inner product $(\cdot|\cdot)_C$
gives
\be
|(e_n|Ce)_S|^2
=|(e_n|e)_C|^2
\leq \norm{e_n}_C^2\norm{e}_C^2.
\ee
Summing over $n$, and using that $\{e_n\}$ is an
orthonormal basis of $\wt{\ca E}$, we obtain
\ba
\norm{Ce}_S^2
&=\sum_n|(e_n|Ce)_S|^2 \no
&\leq \norm{e}_C^2\sum_n\norm{e_n}_C^2 \no
&=(e|Ce)_S\,\tr\,C \no
&\leq \norm{e}_S\norm{Ce}_S\,\tr\,C,
\ea
where in the last line we have used the
Cauchy--Schwarz inequality with respect to
$(\cdot|\cdot)_S$.
Consequently,
\be
\norm{Ce}_S\leq (\tr\,C)\norm{e}_S.
\ee
Since $\tr\,C$ is finite by Assumption~\ref{assumpCtrace}, and
$\ca E$ is dense in $\wt{\ca E}$, it follows that
$C$ admits a unique bounded linear extension
\be
C:\wt{\ca E}\to\wt{\ca E},
\ee
denoted by the same symbol.
The extension remains symmetric and positive by
continuity, and is self-adjoint since it is bounded
and defined on the entire Hilbert space.

Furthermore, the extension is injective. Indeed,
if $Cm=0$ for some $m\in\wt{\ca E}$, then
\be
(m|Ce)_S=(Cm|e)_S=0
\ee
for every $e\in\ca E$.
Since $C$ is an automorphism of $\ca E$,
we have $C(\ca E)=\ca E$, which is dense in
$\wt{\ca E}$. We thus conclude that $m=0$.

Finally, a positive bounded operator on a Hilbert
space is trace-class if and only if the sum of
its diagonal matrix elements with respect to
an orthonormal basis is finite (see Theorem~VI.18 of \cite{ReedSimon1980}).
Since the extension agrees with the original
operator on $\ca E$, we have
\be
\tr_{\wt{\ca E}} C
=\sum_n(e_n|Ce_n)_S
=\tr_{\ca E} C<\infty.
\ee
Thus, the extension is trace-class, with trace
equal to that defined on $\ca E$.
\end{proof}

\subsection{Lemma~\ref{LemmaEinclusions} (Sec.~\ref{SubsecSchrodinger})}
\label{PLemmaEinclusions}

\emph{Continuous dense inclusions across different completions of $\ca E$.}

\begin{proof}
Since $C$ is trace-class on $\wt{\ca E}$, it is in
particular bounded. Let $K$ denote its operator norm.
For any $e\in\ca E$, we have
\be
\norm{e}_C^2=(e|Ce)_S\leq K\norm{e}_S^2.
\ee
Moreover, from the Cauchy--Schwarz inequality
\ba
\norm{e}_S^2
&=(e|C^{-1}e)_C \no
&\leq \norm{e}_C\norm{C^{-1}e}_C \no
&=\norm{e}_C\norm{e}_{C^{-1}} \no
&\leq \sqrt{K}\norm{e}_S\norm{e}_{C^{-1}},
\ea
where we have used the isometric property of $C^{-1}$
established in Lemma~\ref{LemmaCisometry}.
We thus obtain the norm inequalities
\be
\norm{e}_C\leq\sqrt{K}\norm{e}_S,
\qquad
\norm{e}_S\leq\sqrt{K}\norm{e}_{C^{-1}}.
\ee

These inequalities imply that the identity map on
$\ca E$ extends uniquely to continuous linear maps
between the corresponding Hilbert space completions,
\be
j_-:\wt{\ca E}_{C^{-1}}\to\wt{\ca E},
\qquad
j_+:\wt{\ca E}\to\wt{\ca E}_C.
\ee
Both maps have dense image, since they act as the
identity on $\ca E$, which is dense in their
respective target spaces.

It remains to establish that these maps are
injective, so that they can indeed be regarded as
inclusions.
For any $\gc,e\in\ca E$, we have
\be
(j_-\gc|e)_S
=(\gc|e)_S
=(\gc|Ce)_{C^{-1}}.
\ee
By continuity, this relation remains valid for
any $\gc\in\wt{\ca E}_{C^{-1}}$ and $e\in\ca E$.
Consequently, if $j_-\gc=0$, then
\be
(\gc|Ce)_{C^{-1}}=0
\ee
for all $e\in\ca E$.
Since $C$ is an automorphism of $\ca E$, its image
$C(\ca E)=\ca E$ is dense in $\wt{\ca E}_{C^{-1}}$.
We thus conclude that $\gc=0$, establishing that
$j_-$ is injective.

Similarly, for any $m,e\in\ca E$, we have
\be
(j_+m|e)_C=(m|Ce)_S.
\ee
By continuity, this relation remains valid for
any $m\in\wt{\ca E}$ and $e\in\ca E$.
Consequently, if $j_+m=0$, then
\be
(m|Ce)_S=0
\ee
for all $e\in\ca E$.
Since $C(\ca E)=\ca E$ is dense in $\wt{\ca E}$,
we conclude that $m=0$, establishing that $j_+$
is also injective.

Finally, the inclusion of $\ca E$ into
$\wt{\ca E}_{C^{-1}}$ is dense by construction,
and continuous with respect to the Fr\'echet topology
of $\ca E$, since $C^{-1}$ is continuous on $\ca E$.
This establishes all the inclusions in
\eqref{Einclusions}.
\end{proof}

\subsection{Lemma~\ref{LemmafrM} (Sec.~\ref{SubsecSchrodinger})}
\label{PLemmafrM}

\emph{Extending memory labels to $\wt{\ca E}_C$.}

\begin{proof} 
For $\mc_1, \mc_2 \in \ca E$, we have from \eqref{menvac2pointnuC} that
\be
\begin{aligned}
\big(\fr M\mc_1|\fr M\mc_2\big)_{L^2(\nu_C)}
&= \int d\nu_C(m)\, (m|\mc_1)_S (m|\mc_2)_S \\
&= 2\pi (\mc_1|C\mc_2)_S \\
&= 2\pi (\mc_1|\mc_2)_C .
\end{aligned}
\ee
In particular, $\norm{\fr M\mc}_{L^2(\nu_C)}^2 = 2\pi \norm{\mc}_C^2$,
which establishes that $\fr M$ is well-defined and
continuous with respect to the norm $\norm{\cdot}_C$.
Since $\ca E$ is dense in $\wt{\ca E}_C$ and
$L^2(\wt{\ca E},\bb R;\nu_C)$ is complete,
$\fr M$ admits a unique continuous real linear extension
to $\wt{\ca E}_C$, given by the stated limit.
The inner-product relation is preserved by continuity.
\end{proof}

\subsection{Lemma~\ref{LemmaCM} (Sec.~\ref{SubsecSchrodinger})}
\label{PLemmaCM}

\emph{Identifying the Cameron-Martin space as $\wt{\ca E}_{C^{-1}}$.}

\begin{proof}
By Lemma~\ref{LemmaTraceC}, the memory covariance
operator $C$ extends to a bounded, positive,
self-adjoint and injective operator on
$\wt{\ca E}$.
Its square root $C^{1/2}$ and inverse square root
$C^{-1/2}$ can therefore be defined by spectral
calculus. 
The former is a bounded operator with
$\dom(C^{1/2})=\wt{\ca E}$, while the latter
is an unbounded operator with
$\dom(C^{-1/2})=\ran(C^{1/2})$.

Since $C$ is an automorphism of $\ca E$, any
$e\in\ca E$ belongs to $\ran(C)$,
and hence to the domain of $C^{-1}$.
In particular, we have
\be
\|C^{-1/2}e\|_S^2
=(e|C^{-1}e)_S
=\|e\|_{C^{-1}}^2.
\ee
Thus, the map $e\mapsto C^{-1/2}e$ defines an
isometry from $\ca E$, equipped with the norm
$\|\cdot\|_{C^{-1}}$, into $\wt{\ca E}$.
Consequently, it admits a unique continuous
extension
\be
T:\wt{\ca E}_{C^{-1}}\to\wt{\ca E}
\ee
which remains an isometry.
Let us show that $T$ is surjective.
Using again that $C$ is an automorphism of
$\ca E$, we have
\be
C^{-1/2}(\ca E)
=C^{-1/2}(C(\ca E))
=C^{1/2}(\ca E).
\ee
Since $\ca E$ is dense in $\wt{\ca E}$ and
$C^{1/2}$ is bounded, it follows that
$C^{1/2}(\ca E)$ is dense in
$\ran(C^{1/2})$ with respect to
$\|\cdot\|_S$.
Moreover, since $C^{1/2}$ is self-adjoint and
injective, its range is dense in $\wt{\ca E}$.
Therefore, the image of $T$ contains a dense
subset of $\wt{\ca E}$.
But, being an isometry from a complete space,
its image is also closed.
We conclude that $T$ is an isometric isomorphism.

Now recall from Lemma~\ref{LemmaEinclusions}
that the identity map on $\ca E$ admits a unique
continuous extension
\be
j_-:\wt{\ca E}_{C^{-1}}\to\wt{\ca E}
\ee
which realizes the canonical inclusion of
$\wt{\ca E}_{C^{-1}}$ into $\wt{\ca E}$.
The composition $C^{1/2}T : \wt{\ca E}_{C^{-1}}\to\wt{\ca E}$ is continuous and restricts to the identity on $\ca E$,
\be
C^{1/2}Te=C^{1/2}C^{-1/2}e=e\,, \qquad e \in \ca E\,,
\ee
so, by the uniqueness of the extension,
\be
j_-=C^{1/2}T.
\ee
Finally, since $T$ is surjective, we have
\be
\textrm{CM}_{\wt{\ca E}} = \ran(C^{1/2}) = \ran(j_-) \simeq \wt{\ca E}_{C^{-1}} \,.
\ee
This establishes the desired identification of
$\wt{\ca E}_{C^{-1}}$ with the Cameron-Martin
space through the canonical inclusion $j_-$.\footnote{It is also worth pointing out that, in the general expression for the unitary translation operator derived from the Cameron-Martin theorem, the first term in the argument of the exponential in \eqref{Vdef} would typically be written as $-\norm{\gc}_\textrm{CM}^2/4$, where the \emph{Cameron-Martin norm} on $\textrm{CM}_{\wt{\ca E}}$ is defined by
\[
\norm{\gc}_\textrm{CM} := \norm{(2\pi C)^{-1/2}\gc}_S
\]
Under our identification, we have $\norm{\gc}_{C^{-1}}=\norm{C^{-1/2}\gc}_S$ for all $\gc\in\wt{\ca E}_{C^{-1}}$, as follows from the isometric property of $T$. This justifies the expression used in \eqref{Vdef}.}
\end{proof}

\subsection{Lemma~\ref{LemmajHS} (Sec.~\ref{subsecTraceCneed})}
\label{PLemmajHS}

\emph{Existence and Hilbert-Schmidt property of $j : \wt{\ca E}_{C^{-1}}\to\wt{\ca E}$.}

\begin{proof}
Since $D_h$ is bounded, there exists a finite $K\ge 0$ such that $\norm{D_h\gc} \le K \norm{\gc}_{C^{-1}}$ for all $\gc \in \wt{\ca E}_{C^{-1}}$.
For any $\gc \in \ca E$, relation \eqref{GsectionhNorm} implies that
\be\label{jextensionineq}
\norm{j\gc}_S = \norm{\gc}_S
=\frac{1}{b_h}\norm{D_h\gc}_{\mu_0}
\leq\frac{K}{b_h}
\norm{\gc}_{C^{-1}}
\ee
In particular, any Cauchy sequence $\gc_n$ in $\ca E$ with respect to the norm $\norm{\cdot}_{C^{-1}}$, converging to $\gc \in \wt{\ca E}_{C^{-1}}$, is also a Cauchy sequence with respect to $\norm{\cdot}_S$. We can then define
\be
j\gc := \lim_{n\to\infty} \gc_n
\ee
where the limit is taken in $\norm{\cdot}_S$. The limit does not depend on the particular Cauchy sequence, for if $\gc_n'$ is another sequence converging to $\gc$, so $\norm{\gc_n' - \gc_n}_{C^{-1}}\to 0$, then the inequality above implies that $\norm{\gc_n' - \gc_n}_S\to 0$. 
By continuity, the inequality \eqref{jextensionineq} remains valid for $\gc\in \wt{\ca E}_{C^{-1}}$, so $j$ is bounded.
Since $\ca E$ is dense in $\wt{\ca E}_{C^{-1}}$, the extension of the identity on $\ca E$ to $j$ is unique and independent of $h$.

Furthermore, relation \eqref{GsectionhNorm} extends by
continuity to all $\gc\in\wt{\ca E}_{C^{-1}}$, 
\be\label{GsectionhNormExt}
\norm{D_h\gc}_{\mu_0}=b_h\norm{j\gc}_S .
\ee
Given any orthonormal basis $\{q_n\}$ 
of $\wt{\ca E}_{C^{-1}}$, we have
\ba
\norm{D_h}_{\textrm{HS}}^2
&=\sum_n\norm{D_hq_n}_{\mu_0}^2 \no
&=b_h^2\sum_n\norm{jq_n}_S^2 \no
&=b_h^2\norm{j}_{\textrm{HS}}^2 .
\ea
Therefore, if $D_h$ is Hilbert-Schmidt, then $j$ is Hilbert-Schmidt.
\end{proof}

\section{Proofs of Theorems}
\label{AppProofTheo}

In this appendix we collect the technical proofs of the Theorems stated in the main text.

\subsection{Theorem~\ref{TheoremNoRegTIstate} (Sec.~\ref{SubsecNoTIFock})}
\label{PTheoremNoRegTIstate}

\emph{No regular translation-invariant states.}

\begin{proof}
Let us first establish a property of the classical
symplectic structure that will be essential for the
proof. Namely, for any $\a\in\ca F$, we have
\be\label{AsymptoticSymplecticPairing}
\lim_{t\to\pm\infty}\omega(\a,\ca T_t\a)
=\pm4\pi\norm{\Delta\a}_S^2.
\ee
where $\Delta\a := \a_+ - \a_-$ and
\be
\norm{\varphi}_S^2 := \int_S\!\eps_S\, |\varphi|^2
\ee
is the natural norm for complex (possibly spin-weighted) functions $\varphi$ on the sphere.
We have
\be
\omega(\a, \ca T_t\a) = 4\pi \re\!\int\!\eps_\scri \big( \bar\a(u+t)\pu\a(u) - \bar\a(u-t)\pu\a(u) \big)
\ee
As $t\to +\infty$, the first term in the integrand approaches $\bar\a_+ \pu\a(u)$, while the second approaches $\bar\a_- \pu\a(u)$. 
Since $\a$ is bounded and $\pu\a$
is integrable, we can take the limit inside the
integral by the dominated convergence theorem.
We thus obtain
\ba
\lim_{t\to+\infty}\omega(\a, \ca T_t\a) &= 4\pi \re\!\int\!\eps_\scri (\bar\a_+ - \bar\a_-)\pu\a(u) \no
&= 4\pi \re\!\int_S\!\eps_S\,(\bar\a_+ - \bar\a_-)(\a_+ - \a_-) \no
&= 4\pi \norm{\Delta\a}_S^2
\ea
As $t\to-\infty$, the same analysis leads to a minus sign in the result.

Now suppose that $\varpi$ is a state on the Weyl
algebra invariant under a non-trivial global time
translation. That is, say that there exists a $t\ne 0$ such that
\be
\varpi(W_{\ca T_{t}\a})
=\varpi(W_\a)
\ee
for all $\a\in\ca F$. Without loss of generality, let $t>0$.
Consider the GNS representation associated with
$\varpi$, with cyclic vector $|\Omega_\varpi\ra$.
We will denote the represented Weyl operators by
the same symbols $W_\a$, so that
\be
\varpi(W_\a)=
\la\Omega_\varpi|W_\a|\Omega_\varpi\ra.
\ee
The invariance of $\varpi$ guarantees that the
translation by $t$ admits a unitary implementation
$U$ in this representation \cite{KhavkineMoretti2015}, satisfying
\be
U^\dag W_\a U=W_{\ca T_{t}\a},
\qquad
U|\Omega_\varpi\ra=|\Omega_\varpi\ra.
\ee
Indeed, using the Weyl relations, the translation
invariance of the symplectic form, and the
translation invariance of $\varpi$, one can
verify that the map 
\be
W_\a|\Omega_\varpi\ra
\mapsto
W_{\ca T_{t}\a}|\Omega_\varpi\ra
\ee
preserves the inner products
between these states. It therefore extends
linearly to an isometry on the dense subspace
spanned by them.
Since its image is also dense, because $\ca T_t$ is a bijection on $\ca F$, it extends to a
unitary operator on the entire GNS Hilbert space,
which we identify with $U^\dag$.

Choose any $\a\in\ca F$ with $\Delta\a\ne0$.
For a fixed real parameter $s$, let
\be
A:=W_{s\a}
\ee
and define the sequence of translated operators
\be
A_n:=(U^\dag)^nAU^n=W_{s\ca T_{nt}\a}.
\ee
From the Weyl relations, we have
\be\label{TranslatedWeylCommutation}
A_nA^\dag
=e^{-is^2\omega(\a,\ca T_{nt}\a)}
A^\dag A_n.
\ee
According to \eqref{AsymptoticSymplecticPairing},
the phase appearing in this relation approaches
a constant as $n\to\infty$,
\be\label{AsymptoticWeylPhase}
\lim_{n\to\infty}
e^{-is^2\omega(\a,\ca T_{nt}\a)}
=e^{-4\pi i s^2\norm{\Delta\a}_S^2}.
\ee
Since $\Delta\a\ne0$, this limiting phase differs
from unity for all sufficiently small non-zero
values of $s$.

Let us now consider the expectation values of
the operator products appearing in
\eqref{TranslatedWeylCommutation}.
Since $|\Omega_\varpi\ra$ is invariant under $U$,
we have
\ba
\varpi(A_nA^\dag)
&=\la\Omega_\varpi|
(U^\dag)^n AU^n A^\dag|\Omega_\varpi\ra \no
&=\la\Omega_\varpi|
AU^n A^\dag|\Omega_\varpi\ra \no
&=\la A^\dag\Omega_\varpi|
U^n|A^\dag\Omega_\varpi\ra,
\ea
and similarly
\ba
\varpi(A^\dag A_n)
&=\la\Omega_\varpi|
A^\dag (U^\dag)^n AU^n|\Omega_\varpi\ra \no
&=\la A\Omega_\varpi|
(U^\dag)^n|A\Omega_\varpi\ra.
\ea
Let $P$ be the orthogonal projector onto the
subspace of states invariant under $U$.
According to the mean ergodic theorem, the
averages of successive powers of a unitary operator
converge strongly to the projector onto its
invariant subspace,
\be
\frac{1}{N}\sum_{n=1}^N U^{\pm n}
\longrightarrow P
\ee
as $N\to\infty$.\footnote{A simple way to understand the mean
ergodic theorem is to consider the case where
$U$ admits a complete orthonormal basis of
eigenvectors.
On the invariant subspace, where the eigenvalues
are $1$,
$\frac{1}{N}\sum_{n=1}^N U^n|\psi\ra
=|\psi\ra=P|\psi\ra$.
For an eigenvector with eigenvalue different
from $1$, $U|\psi\ra=e^{i\theta}|\psi\ra$, belonging to the orthogonal
complement of the invariant subspace, we have
\[
\lim_{N\to\infty}\frac{1}{N}\sum_{n=1}^N
U^n|\psi\ra
=\lim_{N\to\infty}
\frac{e^{i\theta}(1-e^{iN\theta})}
{N(1-e^{i\theta})}|\psi\ra
=0=P|\psi\ra.
\]
The same holds for $U^\dag=U^{-1}$.
For a proof in the general case, see, e.g.,
Theorem II.11 of \cite{ReedSimon1980}.}
Consequently,
\ba
\lim_{N\to\infty}\frac{1}{N}
\sum_{n=1}^N\varpi(A_nA^\dag)
&=\norm{P A^\dag|\Omega_\varpi\ra}^2,
\no
\lim_{N\to\infty}\frac{1}{N}
\sum_{n=1}^N\varpi(A^\dag A_n)
&=\norm{P A|\Omega_\varpi\ra}^2.
\ea
In particular, both limits are real and
non-negative.

On the other hand, taking the expectation value
of \eqref{TranslatedWeylCommutation}, and using
\eqref{AsymptoticWeylPhase}, we obtain
\be
\lim_{N\to\infty}\frac{1}{N}
\sum_{n=1}^N\varpi(A_n A^\dag)
 =
e^{-4\pi i s^2\norm{\Delta\a}_S^2}
\lim_{N\to\infty}\frac{1}{N}
\sum_{n=1}^N\varpi(A^\dag A_n).
\ee
Here we have used that
$|\varpi(A^\dag A_n)|\leq1$, since $A$ and
$A_n$ are unitary. More explicitly, denoting
the sequence of phases by $z_n$ and its limit by
$z_\infty$, we have
\be
\left|\frac{1}{N}\sum_{n=1}^N
(z_n-z_\infty)\varpi(A^\dag A_n)\right| \leq \frac{1}{N}\sum_{n=1}^N
|z_n-z_\infty| |\varpi(A^\dag A_n)|
\leq\frac{1}{N}\sum_{n=1}^N|z_n-z_\infty| \,.
\ee
The right-hand side converges to zero, since  $|z_n - z_\infty| \to 0$.
Thus, replacing the phases by their limiting value
does not affect the limit of the averages.
Combining these results gives
\be
\norm{P A^\dag|\Omega_\varpi\ra}^2
=
e^{-4\pi i s^2\norm{\Delta\a}_S^2}
\norm{P A|\Omega_\varpi\ra}^2.
\ee
Since both squared norms are real and non-negative,
this relation can only hold, when the phase differs
from unity, if both sides vanish.
In particular, we conclude that
\be
P A|\Omega_\varpi\ra=0
\ee
for all sufficiently small non-zero values of $s$.

But since $|\Omega_\varpi\ra$ is itself invariant
under $U$, we have $P|\Omega_\varpi\ra
=|\Omega_\varpi\ra$, and hence
\ba
\varpi(W_{s\a})
&=\la\Omega_\varpi|A|\Omega_\varpi\ra \no
&=\la\Omega_\varpi|P A|\Omega_\varpi\ra \no
&=0
\ea
for all sufficiently small non-zero values of $s$.
At $s=0$, however, we have
\be
\varpi(W_0)=\varpi(1)=1.
\ee
Thus, the function $s\mapsto\varpi(W_{s\a})$
is discontinuous at $s=0$, and consequently
$\varpi$ cannot be regular along the direction
$\a$. Since $\a$ was an arbitrary label with
$\Delta\a\ne0$, this establishes the desired result.
\end{proof}

\subsection{Theorem~\ref{TheoremUniqueJ0} (Sec.~\ref{SubsecNeutral})}
\label{PTheoremUniqueJ0}

\emph{Unique time-translation-invariant complex structure on the neutral sector.}

\begin{proof}
We divide the proof in three parts, showing first that (1) the Hilbert transform is a continuous automorphism of $\ca R$, then that (2) it defines a time-translation-invariant complex structure on $\ca R$ compatible with the symplectic structure, and finally that (3) it is the unique complex structure on $\ca R$ with these properties.

\medskip\smallskip
\noindent
\emph{1. The Hilbert transform as an automorphism
of $\ca R$.}
\smallskip

\noindent
Let us establish that the Hilbert transform
preserves the space $\ca R$ and is continuous with
respect to its Fr\'echet topology.
For convenience, we introduce the notation
$\langle u\rangle:=(1+u^2)^{1/2}$.

Functions $\rho \in \ca R$ satisfy
\be
|\rho(u)|\leq A_0\langle u\rangle^{-\veps}\,,
\qquad
|\pu \rho(u)|\leq A_1\langle u\rangle^{-1-\veps}
\ee
for some constants $A_0,A_1\geq 0$.
Using only these two bounds, we will show that there exists a constant
$K_\veps$, depending only on $\veps$, such that
\be\label{HilbertTransDecayEstimate}
|\scr H \rho(u)|\leq K_\veps(A_0+A_1)
\langle u\rangle^{-\veps}.
\ee
Decompose the integral defining the Hilbert transform
into three regions:
\ba
\scr H \rho(u)
&=\frac{1}{\pi}\,\textrm{P.V.}
\int_{|v-u|<\la u\ra/2}dv\,\frac{\rho(v)}{u-v}
\no
&\quad+\frac{1}{\pi}
\int_{\substack{|v-u|\geq \la u\ra/2\\|v|\leq 2\la u\ra}}
dv\,\frac{\rho(v)}{u-v}
\no
&\quad+\frac{1}{\pi}
\int_{|v|>2\la u\ra}dv\,\frac{\rho(v)}{u-v}.
\ea
In the first region, which is symmetric about $u$,
the principal value integral of $\rho(u)/(u-v)$
vanishes. We can therefore replace $\rho(v)$ by
$\r(v)-\r(u)$ in the numerator.
The mean value estimate gives
\be
\left|\frac{\r(v)-\r(u)}{u-v}\right|
\leq \sup_{|v'-u|<\la u\ra/2}|\partial_{v'} \r(v')|
\leq 2^{1+\veps} A_1 \la u\ra^{-1-\veps}
\ee
where we have used that $\la v'\ra \ge \la u\ra - |v'-u| \ge \la u\ra/2$ for $|v' - u| \le \la u\ra/2$.
As the integration region has length $\la u\ra$, the
first integral is bounded in absolute value by
a constant times $A_1 \la u\ra^{-\veps}$.
In the second region, $|u-v|\geq \la u\ra/2$, so the
corresponding integral is bounded in absolute
value by
\be
\frac{2A_0}{\la u\ra}\int_{-2\la u\ra}^{2\la u\ra}dv\,
\langle v\rangle^{-\veps}.
\ee
Since $\veps<1$, this expression is bounded by
a constant times $A_0 \la u\ra^{-\veps}$.
Finally, in the third region, $|u-v|\geq |v|/2$,
so the corresponding integral is bounded in
absolute value by
\be
2A_0\int_{|v|>2\la u\ra}dv\,|v|^{-1-\veps},
\ee
which, since $\veps>0$, is again bounded by a
constant times $A_0 \la u\ra^{-\veps}$.
Combining these three estimates establishes
\eqref{HilbertTransDecayEstimate} for all $u$.

We now establish the fall-off conditions for
all derivatives of $\scr H\rho$.
Notice first that the Hilbert transform commutes
with derivatives,\footnote{
The commutation of the Hilbert transform with
differentiation is a standard result under suitable
regularity and integrability assumptions
(see, e.g., Sec.~4.8 of \cite{King2009}).
We provide here a direct justification adapted to
our particular function space $\ca R$, whose elements
need not be square-integrable.} 
both in $u$ and in the angular
directions. This can be seen by expressing the
principal value integral as
\ba
\scr H\rho(u)
&=\frac{1}{\pi}
\int_{|w|<1}dw\,
\frac{\rho(u-w)-\rho(u)}{w}
\no
&\quad+\frac{1}{\pi}
\int_{|w|\geq 1}dw\,\frac{\rho(u-w)}{w}.
\ea
The fall-off conditions on $\rho$ and its
derivatives allow for differentiation under
both integrals, with convergence uniform on
compact intervals of $u$ and on the sphere.
In particular, $\scr H\rho$ is smooth, and
\be
\pu^j \scr D\scr H\rho=\scr H(\pu^j \scr D\rho)
\ee
for any $j\geq 0$ and any angular derivative
$\scr D\in\textrm{words}(\eth,\bar\eth)$.
Fixing $\rho\in\ca R$ and an angular derivative
$\scr D$, let $f=\scr D\rho$. The fall-off conditions
defining $\ca R$ imply
\be
|\pu^j f(u)|\leq A_j\langle u\rangle^{-j-\veps},
\qquad j\geq 0,
\ee
where the constants $A_j$ can be bounded in
terms of the Fr\'echet seminorms of $\rho$.
For $j=0$, relation
\eqref{HilbertTransDecayEstimate} immediately
gives
\be
|\scr H f(u)|\leq K_\veps(A_0+A_1)
\langle u\rangle^{-\veps}.
\ee
In particular, $\scr H\rho$ has vanishing
endpoint values.
Now notice that
\be\label{NeutralMomentIdentities}
\int dv\,v^q\partial_v^j f(v)=0,
\qquad 0\leq q<j.
\ee
These relations follow by successive integrations
by parts, using the fall-off conditions above
to ensure that all boundary terms vanish.
Now, for $u\neq 0$, we can write
\be
\frac{1}{u-v}
=\sum_{q=0}^{j-1}\frac{v^q}{u^{q+1}}
+\frac{v^j}{u^j(u-v)}.
\ee
In view of \eqref{NeutralMomentIdentities}, the
contributions to the Hilbert transform of
$\partial_u^j f$ from the sum over $q$ vanish.
We therefore have
\ba
\scr H(\pu^j f)(u)
&=\frac{1}{\pi u^j}\,\textrm{P.V.}
\int dv\,\frac{v^j\partial_v^j f(v)}{u-v}
\no
&=\frac{1}{u^j}\scr H f_j(u)\,, \label{scrHpujf}
\ea
where we have defined
\be
f_j(v):=v^j\partial_v^j f(v).
\ee
The fall-off conditions on $f$ imply that
\be
|f_j(v)|\leq A_j|v|^j\langle v\rangle^{-j-\veps}
\leq A_j\langle v\rangle^{-\veps}
\ee
and, since
\be
\partial_v f_j(v)
=jv^{j-1}\partial_v^j f(v)
+v^j\partial_v^{j+1}f(v),
\ee
we also have
\be
|\partial_v f_j(v)|
\leq (jA_j+A_{j+1})
\langle v\rangle^{-1-\veps}.
\ee
Consequently, applying
\eqref{HilbertTransDecayEstimate} to $f_j$
gives
\be
|\scr H f_j(u)|
\leq K_\veps[(j+1)A_j+A_{j+1}]
\langle u\rangle^{-\veps}.
\ee
For $|u|\geq 1$, using that $\la u\ra \le \sqrt{2}|u|$, we find
\be
|\scr H(\pu^j f)(u)|
\leq K_{j,\veps}(A_j+A_{j+1})
\langle u\rangle^{-j-\veps}
\ee
for some constant $K_{j,\veps}$.
For $|u|\leq 1$, where the
factor $|u|^{-j}$ in \eqref{scrHpujf} becomes unbounded, we instead apply
\eqref{HilbertTransDecayEstimate} directly to
$\pu^j f$, obtaining a bound of the same form.
Recalling that $f=\scr D\rho$ and that the Hilbert
transform commutes with derivatives, we have
thus established that $\scr H\rho$ satisfies
all the fall-off conditions defining $\ca R$.
Therefore,
\be
\scr H:\ca R\to\ca R.
\ee
Moreover, since the constants $A_j$ are controlled
by the Fr\'echet seminorms of $\rho$, the estimates
above give a bound of the form
\be
\norm{\scr H\rho}_n\leq K_n\norm{\rho}_{n+1}
\ee
for each $n\geq 1$, where $K_n$ is independent
of $\rho$. This establishes the continuity
of $\scr H$.

Finally, from \eqref{HilbertTransF}, we have
\ba
\wh{\scr H^2\rho}(k)
&=(-i\,\sgn(k))^2\wh\rho(k)
\no
&=-\wh\rho(k)
\ea
for $k\neq 0$.
Since both $\scr H^2\rho$ and $\rho$ belong to
$\ca R$, it follows from the comment below
\eqref{HilbertTransF} that
\be
\scr H^2=-I.
\ee
In particular, $\scr H^{-1}=-\scr H$ is also
continuous, so $\scr H$ is a continuous
automorphism of $\ca R$.

\medskip\smallskip
\noindent
\emph{2. Compatibility with the symplectic form
and time-translation invariance.}
\smallskip

\noindent
Having established that $\scr H$ defines a
complex structure on $\ca R$, let us verify
its compatibility with $\omega_0$.
In terms of Fourier-transformed functions,
the symplectic form reads
\be\label{omega0F}
\omega_0(\rho_1,\rho_2)
=-8\pi\,\im\!\int\!\wh\eps_\scri\,
k\,\ol{\wh\rho_1(k)}\wh\rho_2(k),
\ee
where $\wh\eps_\scri:=dk\wedge\eps_S$.\footnote{
The interchange of integrals in deriving this
relation is justified by the integrability of
$\pu\rho$ and $\wh\rho$ for $\rho\in\ca R$. (See the Fourier estimates in the proof of
Theorem~\ref{TheoremRegUnirrep}.)}
We have
\ba
\omega_0(\rho_1,\scr H\rho_2)
&=-8\pi\,\im\!\int\!\wh\eps_\scri\,
k\,\ol{\wh\rho_1(k)}
(-i\,\sgn(k))\wh\rho_2(k)
\no
&=8\pi\,\operatorname{Re}
\int\!\wh\eps_\scri\,
|k|\,\ol{\wh\rho_1(k)}\wh\rho_2(k).
\ea
This is a symmetric and positive-definite bilinear
form on the real vector space $\ca R$. Thus,
$\scr H$ is compatible with $\omega_0$.
Furthermore, the Hilbert transform commutes with
time translations. Indeed,
\ba
(\scr H \ca T_t\r)(u)
&=\frac{1}{\pi}\,\textrm{P.V.}
\int\!dv\,\frac{\r(v-t)}{u-v} \no
&=\frac{1}{\pi}\,\textrm{P.V.}
\int\!dw\,\frac{\r(w)}{u-t-w} \no
&=(\scr H\r)(u-t) \no
&=(\ca T_t\scr H\r)(u)
\ea
where in the second line we have changed variables
to $w=v-t$. This establishes that $\scr H$ defines
a time-translation-invariant complex structure on
$\ca R$ compatible with $\omega_0$.

\medskip\smallskip
\noindent
\emph{3. Uniqueness of the complex structure.}
\smallskip

\noindent
Let $\ca R_\temph{hard}$ be the subspace of $\ca R$ of functions with no frequencies near zero (or infinity). More precisely, 
\be
\ca R_\temph{hard} := \big\{ f \in \ca R\,,\,\, \temph{such that $\wh f(k)$ is compactly supported in $\bb R \backslash \{0\}$} \big\}
\ee
Assuming $[J_0, \pu] = 0$, relation \eqref{J0predef} holds on $\ca R_\temph{hard}$. We get
\ba
J_0f(u) &= - \pu (-\pu^2)^{-1/2} f(u) \no
&= - \pu (-\pu^2)^{-1/2} \frac{1}{\sqrt{2\pi}} \int\!dk\, e^{iku} \wh f(k) \no
&= \frac{1}{\sqrt{2\pi}} \int\!dk (-i\,\sgn(k) ) e^{iku} \wh f(k) \no
&= \frac{1}{\sqrt{2\pi}} \int\!dk\, e^{iku} \wh{\scr H f}(k) \no 
&= \scr H f(u)
\ea
Since $J_0$ is compatible with $\omega_0$, for any $\rho \in \ca R$ we have
\be
\omega_0(J_0f, \rho) = - \omega_0(f, J_0\rho)
\ee
Since $\scr H$ is also compatible with $\omega_0$,
a similar relation holds,
\be
\omega_0(\scr H f, \rho) = - \omega_0(f, \scr H\rho)
\ee
Subtracting the two yields
\be\label{fJ0scrHrho}
\omega_0\big(f, (J_0 - \scr H)\rho\big) = 0
\ee
Let us show now that $\ca R_\temph{hard}$ is ``symplectically dense'' in $\ca R$, in the sense $\omega_0(f, \rho) = 0$ for all $f \in \ca R_\temph{hard}$ implies $\rho = 0$. 
From \eqref{omega0F}, we see that if $\omega_0(f,\rho) = 0$ for all $f\in \ca R_\temph{hard}$, then $\wh\rho(k) = 0$ for all $k\ne 0$. From the comment below \eqref{HilbertTransF}, this is sufficient to imply that $\rho = 0$.
We thus conclude from \eqref{fJ0scrHrho} that $J_0 = \scr H$ on $\ca R$.
\end{proof}

\subsection{Theorem~\ref{TheoremRegUnirrep} (Sec.~\ref{subsecFullRep})}
\label{PTheoremRegUnirrep}

\emph{A strongly continuous, irreducible, unitary representation of the Weyl algebra.}

\begin{proof}
We divide the proof into six parts, establishing (1) the Weyl
relations, (2) separability, (3) equivalence between Fock and Schr\"odinger realizations, (4) strong continuity, (5) irreducibility,
and finally (6) showing that memory is not superselected.

\medskip
\noindent
\emph{1. Weyl relations.}

\noindent
Recall that the map \eqref{Fsympdecomp} implements the
symplectic isomorphism
\be
\ca F \simeq \ca R \oplus \ca S\,,
\qquad
\a \mapsto (R\a; E\a,\Delta\a).
\ee
Let us denote the Weyl operators associated with the
neutral and endpoint sectors, respectively, by
\be
W^0_\r := e^{-i\Phi_\r},
\qquad
W^S_{(\mc,\gc)} :=
e^{2\pi i(\mc|\gc)_S} e^{-iM_\mc} V_{-4\pi\gc},
\ee
where $\r\in\ca R$ and $\mc,\gc\in\ca E$.
In this notation, the Weyl operators defined in
\eqref{WalphaPsim} can be written as
\be
W_\a = W^0_{R\a} \otimes W^S_{(E\a,\Delta\a)}.
\ee
Since both factors are unitary, so is $W_\a$.

The neutral Weyl operators satisfy the Weyl relations
associated with $\omega_0$,
\be
W^0_{\r_1} W^0_{\r_2}
= e^{-i\omega_0(\r_1,\r_2)/2} W^0_{\r_1+\r_2}.
\ee
For the endpoint sector, it follows directly from
\eqref{Vdef} that
\be
V_{\gc_1}V_{\gc_2} = V_{\gc_1+\gc_2},
\qquad
V_\gc e^{-iM_\mc}
= e^{-i(\gc|\mc)_S} e^{-iM_\mc} V_\gc.
\ee
Consequently,
\ba
W^S_{(\mc_1,\gc_1)} W^S_{(\mc_2,\gc_2)}
&= e^{2\pi i[(\mc_1|\gc_1)_S+(\mc_2|\gc_2)_S]}
   e^{-iM_{\mc_1}} V_{-4\pi\gc_1}
   e^{-iM_{\mc_2}} V_{-4\pi\gc_2} \no
&= e^{2\pi i[(\mc_1|\gc_1)_S+(\mc_2|\gc_2)_S
                 +2(\mc_2|\gc_1)_S]}
   e^{-iM_{\mc_1+\mc_2}} V_{-4\pi(\gc_1+\gc_2)} \no
&= e^{-2\pi i[(\mc_1|\gc_2)_S-(\mc_2|\gc_1)_S]}
   W^S_{(\mc_1+\mc_2,\gc_1+\gc_2)} \no
&= e^{-i\omega_S((\mc_1,\gc_1),(\mc_2,\gc_2))/2}
   W^S_{(\mc_1+\mc_2,\gc_1+\gc_2)},
\ea
where in the last line we used the definition of $\omega_S$, given in \eqref{omegaSdef}.
Combining the Weyl relations of the two sectors, and
using the symplectic splitting $\omega = \omega_0 \oplus \omega_S$ given in \eqref{omegasplit3},
we obtain
\begin{align*}
W_\a W_\b
&= W^0_{R\a}W^0_{R\b}
   \otimes W^S_{(E\a,\Delta\a)}W^S_{(E\b,\Delta\b)} \\
&= e^{-i\omega_0(R\a,R\b)/2}
   e^{-i\omega_S((E\a,\Delta\a),(E\b,\Delta\b))/2}
   W_{\a+\b} \\
&= e^{-i\omega(\a,\b)/2} W_{\a+\b}.
\end{align*}
Moreover, $W_0=1$ and, from unitarity and the Weyl
relations, $W_\a^\dag=W_{-\a}$.
Thus, conditions \eqref{Weylalg} and \eqref{Weylalgcond}
are satisfied.

\medskip
\noindent
\emph{2. Separability.}

\noindent
The neutral 1-particle Hilbert space $\wt{\ca R}$ is
separable, as follows from its realization as the direct
sum of two $L^2$ spaces in Sec.~\ref{SubsecNeutral}.
The endpoint 1-particle Hilbert space $\wt{\ca S}$ is
also separable. Indeed, the real Fr\'echet space $\ca E$
admits a countable dense subset, which can be constructed,
for example, from finite linear combinations of electric
spherical harmonics with rational coefficients.
Since the norms $\norm{\cdot}_C$ and
$\norm{\cdot}_{C^{-1}}$ are continuous with respect to
the Fr\'echet topology of $\ca E$, the same subset is
dense with respect to both norms. Consequently, their
respective completions $\wt{\ca E}_C$ and
$\wt{\ca E}_{C^{-1}}$ are separable.
The Fock space constructed from a separable 1-particle
Hilbert space is itself separable, since it is a countable
direct sum of separable symmetric tensor product spaces.
Therefore, both $\ca H_0$ and $\ca H_S$ are separable,
and so is their tensor product $\ca H$.

\medskip
\noindent
\emph{3. Equivalence between the Fock and Schr\"odinger realizations.}

\noindent
Let us verify explicitly that the representation
defined by \eqref{WalphaPsim} realizes the Fock
representation constructed in the preceding subsections.
Since both representations satisfy the same Weyl relations,
it is sufficient to show that they possess cyclic vacua
with the same expectation values of all Weyl operators
(by uniqueness of the GNS representation \cite{KhavkineMoretti2015}).
The Fock vacuum is cyclic by construction, so we only
need to establish the corresponding properties in the
wavefunction realization.

Let us first evaluate the vacuum expectation values
of the Weyl operators. In the wavefunction realization,
the vacuum is given by
\be
\bPsi_\Om(m) = |\Om_0\rra.
\ee
Writing $(\r;\mc,\gc)=(R\a;E\a,\Delta\a)$,
we obtain from \eqref{WalphaPsim}
\ba
\la\Om|W_\a|\Om\ra
&= \lla\Om_0|e^{-i\Phi_\r}|\Om_0\rra
   \int\!d\nu_C(m)\,
   e^{-i(m-2\pi\gc|\mc+iC^{-1}\gc)_S^{\bb C}} \no
&= e^{-\norm{\r}_{\mu_0}^2/4}
   e^{2\pi i(\mc|\gc)_S-2\pi\norm{\gc}_{C^{-1}}^2}
   \int\!d\nu_C(m)\,
   e^{-i(m|\mc)_S+(m|C^{-1}\gc)_S}.
\ea
The two real-valued functions of $m$ appearing in the
last integral are jointly centered Gaussian random
variables. From \eqref{menvac2pointnuC}, their covariance
matrix is determined by
\ba
\int\!d\nu_C(m)\,(m|\mc)_S^2
&= 2\pi\norm{\mc}_C^2, \no
\int\!d\nu_C(m)\,(m|C^{-1}\gc)_S^2
&= 2\pi\norm{\gc}_{C^{-1}}^2, \no
\int\!d\nu_C(m)\,(m|\mc)_S(m|C^{-1}\gc)_S
&= 2\pi(\mc|\gc)_S.
\ea
Using the exponential moment formula for Gaussian
random variables, we then find
\be
\int\!d\nu_C(m)\,
e^{-i(m|\mc)_S+(m|C^{-1}\gc)_S}
=
e^{-\pi\norm{\mc}_C^2+\pi\norm{\gc}_{C^{-1}}^2
   -2\pi i(\mc|\gc)_S}.
\ee
Substituting this into the vacuum expectation value yields
\be
\la\Om|W_\a|\Om\ra
=
\exp\left[
-\frac{1}{4}\norm{R\a}_{\mu_0}^2
-\pi\norm{E\a}_C^2
-\pi\norm{\Delta\a}_{C^{-1}}^2
\right].
\ee
In particular, with $\mu = \mu_0 \oplus \mu_S$, we have
\be\label{FullCovarianceNorm}
\norm{\a}_\mu^2 =
\norm{R\a}_{\mu_0}^2
+4\pi\norm{E\a}_C^2
+4\pi\norm{\Delta\a}_{C^{-1}}^2,
\ee
so
\be
\la\Om|W_\a|\Om\ra = e^{-\norm{\a}_\mu^2/4},
\ee
which agrees precisely with the Fock vacuum expectation
value \eqref{Wvacuumcorr}.

It remains to establish that the vacuum is cyclic in
the wavefunction realization, i.e., that the states
obtained by acting with Weyl operators on the vacuum
span a dense subspace of $\ca H$.
To this end, recall that the inverse of the symplectic
splitting \eqref{Fsympdecomp} is given by
\be
(\r;\mc,\gc) \mapsto
\r+\mc-2\kappa(\r)+\chi\gc.
\ee
In particular, for any $\r\in\ca R$ and $\mc\in\ca E$,
we have
\be
W_{\r+\mc-2\kappa(\r)}\bPsi_\Om(m)
= e^{-i(m|\mc)_S} e^{-i\Phi_\r}|\Om_0\rra.
\ee
These states have a tensor product structure, with
a neutral coherent state $e^{-i\Phi_\r}|\Om_0\rra$
and an endpoint wavefunction $e^{-i(m|\mc)_S}$.
Since $\r$ and $\mc$ can be chosen independently,
cyclicity of the vacuum follows if each of these two
families of states spans a dense subspace of the
respective Hilbert space.

In the neutral sector, the coherent states
$e^{-i\Phi_\r}|\Om_0\rra$, with $\r\in\ca R$,
span a dense subspace of $\ca H_0$.
Indeed, by expanding the coherent states
$e^{-it\Phi_\r}|\Om_0\rra$ in powers of $t$,
after removing the Gaussian prefactor, we find
that the states $(b_\r^\dag)^n|\Om_0\rra$ belong
to the closure of their linear span.
By expanding
$(b^\dagger_{t_1\r_1+\cdots+t_n\r_n})^n$
in powers of the real parameters $t_1,\ldots,t_n$,
one can recover general $n$-particle states
$b^\dagger_{\r_1}\cdots b^\dagger_{\r_n}
|\Om_0\rra$.
Since $\ca R$ is dense in $\wt{\ca R}$, these states
span a dense subspace of every $n$-particle sector.

In the endpoint sector, we need to show that the
functions $e^{-i(m|\mc)_S}$, with $\mc\in\ca E$,
span a dense subspace of
$L^2(\wt{\ca E},\bb C;\nu_C)$.
Suppose that a wavefunction $\Psi$ is orthogonal to
all such functions, i.e.,
\be
\int\!d\nu_C(m)\,\ol{\Psi(m)}
e^{-i(m|\mc)_S}=0
\ee
for all $\mc\in\ca E$.
Since $\nu_C$ is a probability measure, $\Psi$ is
integrable, so $\ol{\Psi(m)}\,d\nu_C(m)$ defines a
finite complex measure on $\wt{\ca E}$.
The relation above states that the Fourier transform
of this measure vanishes on $\ca E$, and hence, by
continuity, on all of $\wt{\ca E}$.
By uniqueness of the Fourier transform of finite
measures on a separable Hilbert space,\footnote{See, for example, Proposition~1.7 of \cite{DaPrato2006}. The result is there stated for probability measures, but it can be straightforwardly extended to complex finite measures by decomposing into their real and imaginary parts.} the measure
must vanish, implying that $\Psi=0$ almost everywhere.
This establishes the desired density.

Having established the density of the two families
of states in their respective Hilbert spaces, we
conclude that their tensor products span a dense
subspace of $\ca H$. Thus, the vacuum is cyclic in
the wavefunction realization.
Since we have also established that the vacuum
expectation values of all Weyl operators agree in
the two representations, we conclude that the Fock
and Schr\"odinger realizations are unitarily equivalent.

\medskip
\noindent
\emph{4. Strong continuity.}

\noindent
Let us now establish strong continuity.
The norm $\norm{\cdot}_\mu$ defined in
\eqref{FullCovarianceNorm} is continuous with respect
to the Fr\'echet topology of $\ca F$.
To see this, first note that the maps
$R$, $E$ and $\Delta$ are continuous with respect to
the corresponding Fr\'echet topologies.
Indeed, the endpoint maps are continuous by the
fall-off conditions entering \eqref{F0Seminorms},
while $\kappa$ involves integration against a smooth
compactly supported function and the electric
projection $P_{\ca E}$, which is continuous in the
smooth topology on the sphere.
Furthermore, the norms $\norm{\cdot}_C$ and
$\norm{\cdot}_{C^{-1}}$ are continuous on $\ca E$,
since both $C$ and $C^{-1}$ are continuous maps
on $\ca E$.

The continuity of the neutral norm
can be established directly from its Fourier
representation,
\be
\norm{\r}_{\mu_0}^2
= 8\pi\int_{-\infty}^{\infty}\!dk\,
|k|\norm{\wh\rho(k)}_S^2.
\ee
Since $\r\in\ca R$ has vanishing endpoint values,
$\int\!du\,\pu\r=0$, so
\be
\wh{\pu\r}(k)
= \frac{1}{\sqrt{2\pi}}\int\!du\,
(e^{-iku}-1)\pu\r(u).
\ee
Fixing $0<\gamma<\veps$, and recalling that $\veps < 1$, we have
$|e^{-iku}-1|\leq K_\gamma|ku|^\gamma$,
for some constant $K_\gamma$.
It follows that
\be
\norm{\wh{\pu\r}(k)}_S
\leq \frac{K_\gamma}{\sqrt{2\pi}}|k|^\gamma
\int\!du\,|u|^\gamma\norm{\pu\r(u)}_S.
\ee
From the definition of the Fr\'echet seminorms in
\eqref{F0Seminorms}, we have
\be
\norm{\partial_u\r(u)}_S
\leq \sqrt{4\pi}\norm{\r}_1
(1+u^2)^{-(1+\varepsilon)/2}.
\ee
Since $\gamma<\varepsilon$, the integral
\be
\int\!du\,|u|^\gamma
(1+u^2)^{-(1+\varepsilon)/2}
\ee
is finite. Therefore, using
$\widehat{\partial_u\r}(k)=ik\wh\r(k)$,
we obtain
\be\label{whrhoAestimate}
\norm{\wh\r(k)}_S\leq A_\gamma(\r)|k|^{\gamma-1}\,,
\qquad k\ne 0,
\ee
where $A_\gamma(\r)$ is bounded by a constant times
$\norm{\r}_1$.
Moreover, since $\pu^2\r$ is integrable,
\be\label{whrhoBestimate}
\norm{\wh\rho(k)}_S
\leq \frac{1}{\sqrt{2\pi}|k|^2}
\int\!du\,\norm{\pu^2\r(u)}_S
=: B(\r)|k|^{-2}\,, \qquad k\ne 0\,,
\ee
where $B(\r)$ is similarly bounded by a constant
times $\norm{\r}_2$. These estimates control the angular norm of $\wh\r(k)$, for $k\ne 0$, in terms of the Fr\'echet seminorms. Moreover, we know from \eqref{FourierTransDist} that $\wh\r(k)$ contains no distributional contributions supported at $k=0$, since $\r$ has vanishing endpoint values.
The estimate in \eqref{whrhoAestimate} is useful for small $k$, while the estimate in \eqref{whrhoBestimate} is useful for large $k$, and in combination they give
\be
\norm{\r}_{\mu_0}^2
\leq 16\pi\left[
A_\gamma(\r)^2\int_0^1\!dk\,k^{2\gamma-1}
+B(\r)^2\int_1^\infty\!dk\,k^{-3}
\right].
\ee
Both integrals converge and, since $\norm{\cdot}_2 \ge \norm{\cdot}_1$, the bounds on $A_\gamma$ and $B$ imply that $\norm{\r}_{\mu_0} \le K \norm{\r}_2$ for some $K >0$.
This shows that
$\norm{\cdot}_{\mu_0}$ is indeed continuous with
respect to the Fr\'echet topology of $\ca R$.

Consequently, if a sequence $\a_n\in\ca F$
converges to zero in the Fr\'echet topology, then
$\norm{\a_n}_\mu\to0$.
It follows from the vacuum expectation value that
\begin{align*}
\norm{(W_{\a_n}-1)|\Om\ra}^2
&= 2-2\re\la\Om|W_{\a_n}|\Om\ra \\
&= 2\left(1-e^{-\norm{\a_n}_\mu^2/4}\right)
\rightarrow 0.
\end{align*}
Moreover, compatibility of the complex structure
with the symplectic form implies that
\be
|\omega(\a_n,\b)|
= |\mu(\a_n,J\b)|
\leq \norm{\a_n}_\mu\norm{\b}_\mu
\rightarrow 0
\ee
for any fixed $\b\in\ca F$.
Using the Weyl relations, we then have
\be
W_{\a_n}W_\b|\Om\ra
= e^{-i\omega(\a_n,\b)} W_\b W_{\a_n}|\Om\ra
\rightarrow W_\b|\Om\ra.
\ee
Since the vacuum is cyclic, convergence extends by
linearity to a dense subspace of $\ca H$.
Finally, since the Weyl operators are uniformly
bounded, being unitary, convergence extends to every
vector in $\ca H$. That is, $W_{\a_n}$ converges
strongly to the identity operator.
Strong continuity at an arbitrary $\a\in\ca F$
then follows from the Weyl relations.
This shows that the representation is strongly
continuous with respect to the original Fr\'echet
topology of $\ca F$.

\medskip
\noindent
\emph{5. Irreducibility.}

\noindent
To establish irreducibility, we may work directly
in the Fock realization, whose equivalence to the
wavefunction realization was established above.
Let $\scr O\in\ca B(\ca H)$ be a bounded operator
commuting with all $W_\a$, $\a\in\ca F$.
Since $J$ maps $\ca F$ into itself, $\scr O$ commutes
with both one-parameter unitary groups
$s\mapsto W_{s\a}$ and $s\mapsto W_{sJ\a}$.
By Stone's theorem, it follows that $\scr O$ preserves
the domains of their self-adjoint generators,
$\G_\a$ and $\G_{J\a}$, and commutes with these
generators on their respective domains (see Theorem~VIII.7(c,d) of \cite{ReedSimon1980}).
Hence, using \eqref{aadagdef}, we have
\be
\frac{1}{\sqrt{2}}
(\G_\a+i\G_{J\a})\scr O|\Om\ra
=
\scr O a_\a|\Om\ra
=0.
\ee
In particular, for any finite-particle state
$|v\ra$, we obtain
\be
\la a_\a^\dag v|\scr O\Om\ra
=
\frac{1}{\sqrt{2}}\la v|
(\G_\a+i\G_{J\a})\scr O|\Om\ra
=0.
\ee
Since the states $a_\a^\dag|v\ra$ span a dense
subspace of the orthogonal complement of the
vacuum, this implies that $\scr O|\Om\ra$ must
be proportional to $|\Om\ra$, say
$\scr O|\Om\ra=\lambda|\Om\ra$ for some
$\lambda\in\bb C$.
Consequently, since $\scr O$ commutes with the
Weyl operators,
\be
\scr O W_\a|\Om\ra
= W_\a\scr O|\Om\ra
= \lambda W_\a|\Om\ra.
\ee
Cyclicity of the vacuum then implies that
$\scr O=\lambda 1$ on the entire Hilbert space.
Thus, the commutant of the represented Weyl algebra
consists only of scalar multiples of the identity,
\be
\{W_\a:\a\in\ca F\}' = \bb C\,1.
\ee
Equivalently, the von Neumann algebra generated by
the represented Weyl operators is
\be
\{W_\a:\a\in\ca F\}'' = \ca B(\ca H),
\ee
which proves irreducibility.

\medskip\smallskip
\noindent
\emph{6. Non-superselection of memory.}
\smallskip

\noindent
Finally, let $c\in\ca F$ be a $u$-independent,
purely electric function, identified with an element
of $\ca E$. Its components under the symplectic
splitting are
\be
(Rc;Ec,\Delta c)=(0;c,0),
\ee
so $\G_c=M_c$.
Similarly, for any $\gc\in\ca E$, the Goldstone
probe defined by the label $\chi\gc$ has components
\be
(R(\chi\gc);E(\chi\gc),\Delta(\chi\gc))
=(0;0,\gc),
\ee
so $\G_{\chi\gc}=G_\gc$.

It follows from the Weyl relations that, for any
$s,t\in\bb R$,
\be
e^{isG_\gc} e^{-itM_c} e^{-isG_\gc}
= e^{-4\pi ist(c|\gc)_S}e^{-itM_c}.
\ee
By uniqueness of the self-adjoint generators of
one-parameter unitary groups, this implies
\be
e^{isG_\gc} M_c e^{-isG_\gc}
= M_c + 4\pi s(c|\gc)_S\,1
\ee
as an identity of self-adjoint operators.
For any non-zero $c$, we can choose $\gc\in\ca E$
such that $(c|\gc)_S\ne0$, for example $\gc=c$.
Thus, the spectral distribution of any non-trivial
memory observable on a state can be shifted by
an arbitrary real amount by acting on that state
with the unitary operators generated by an
appropriate Goldstone probe.
\end{proof}

\subsection{Theorem~\ref{ThmGsectionIndep} (Sec.~\ref{subsecUnitaryGchange})}
\label{PThmGsectionIndep}

\emph{Independence of the Goldstone $\chi$-section.}

\begin{proof}
The necessity of the trace-class condition on $C$ is established in Sec.~\ref{subsecTraceCneed}.
To establish sufficiency, let us verify that \eqref{GsectionUnitaryL21} implements the desired
transformations in \eqref{GsectionQuantumTransf}.
To avoid issues concerning the domains of unbounded
operators, it will be convenient to establish these
relations at the level of the corresponding Weyl
operators, from which the relations between their
self-adjoint generators will follow.

\medskip
\noindent
\emph{Memory operators.}\,\,
Since both $\ca L_{21}$ and $e^{-iM_\mc}$ act pointwise
on wavefunctions, and the latter acts by scalar
multiplication within each neutral fiber, it follows
immediately that
\be\label{GsectionMemWeylTransf}
\ca L_{21}e^{-iM_\mc}\ca L_{21}^\dag
=e^{-iM_\mc} .
\ee
As expected, the memory observables are unaffected
by the transformation.

\medskip
\noindent
\emph{Neutral operators.}\,\,
Let us denote the neutral
Weyl operators by
\be
W^0_\r:=e^{-i\Phi_\r} ,
\qquad
\r\in\wt{\ca R} .
\ee
They satisfy the Weyl relations
\be\label{GsectionNeutralWeylRel}
W^0_{\r_1}W^0_{\r_2}
=e^{-i\omega_0(\r_1,\r_2)/2}
W^0_{\r_1+\r_2} .
\ee
In particular, it follows that $W^0_{\r_1}W^0_{\r_2}(W^0_{\r_1})^\dag
=e^{-i\omega_0(\r_1,\r_2)}W^0_{\r_2}$.
Consider the transformation of a neutral Weyl
operator $W^0_\r$, with $\r\in\ca R$.
Since $W^0_\r$ acts pointwise on wavefunctions,
the scalar phase in \eqref{GsectionUnitaryL21}
cancels with the corresponding phase in
$\ca L_{21}^\dag$.
We thus have
\ba
\ca L_{21}W^0_\r\ca L_{21}^\dag\bPsi(m)
&=
W^0_{hm/4\pi}
W^0_\r
W^0_{-hm/4\pi}
|\bPsi(m)\rra \no
&=
e^{-i\omega_0(hm,\r)/4\pi}
W^0_\r|\bPsi(m)\rra .
\ea
Now, by direct evaluation of the symplectic form,
using that $h$ is real and compactly supported,
we obtain for $m\in\ca E$,
\ba
\omega_0(\r,hm)
&=4\pi\re\int\!\eps_\scri\,
  \left(\ol\rho\,m\pu h-hm\pu\ol\rho\right) \no
&=8\pi\re\int_S\!\eps_S\,
  \ol m\int\!du\,\r\pu h \no
&=8\pi(m|\kappa_h(\r))_S .
\ea
This relation extends to all $m\in\wt{\ca E}$ by
continuity, since $m\mapsto hm$ is continuous with
respect to the neutral norm and $\omega_0$ extends
continuously to $\wt{\ca R}$.
Consequently,
\ba
(\ca L_{21}W^0_\r\ca L_{21}^\dag\bPsi)(m)
&=
e^{2i(m|\kappa_h(\r))_S}
W^0_\r|\bPsi(m)\rra \no
&=
\left(e^{2iM_{\kappa_h(\r)}}W^0_\r\bPsi\right)(m) .
\ea
Since the memory and neutral Weyl operators commute,
we obtain
\be\label{GsectionNeutralWeylTransf}
\ca L_{21}e^{-i\Phi_\r}\ca L_{21}^\dag
=e^{-i(\Phi_\r-2M_{\kappa_h(\r)})} .
\ee
This is precisely the desired transformation of the
neutral Weyl operators.

\medskip
\noindent
\emph{Goldstone probe operators.}\,\,
Finally, let us consider the transformation of
$e^{-iG_\gc}$, with $\gc\in\ca E$.
This case is somewhat more involved, since Goldstone
probes act non-trivially on the memory configuration
variable.
Recalling that $e^{-iG_\gc}=V_{-4\pi\gc}$, its action on wavefunctions is, using \eqref{Vdef},
\be\label{GsectionGPshift}
e^{-iG_\gc}\bPsi(m)
=g_\gc(m)|\bPsi(m-4\pi\gc)\rra ,
\ee
where
\be
g_\gc(m):=
\exp\left[
(m|C^{-1}\gc)_S
-2\pi\norm{\gc}_{C^{-1}}^2
\right] .
\ee
It will be convenient to express the intertwiner
\eqref{GsectionUnitaryL21} in the form
\be
(\ca L_{21}\bPsi)(m)
=U_{21}(m)|\bPsi(m)\rra ,
\ee
where
\be
U_{21}(m):=
e^{-i\lambda_{21}\norm{m}_S^2/8\pi}
W^0_{hm/4\pi}
\ee
is a unitary operator on the neutral fiber over $m$.
Using \eqref{GsectionGPshift}, we then have
\be
(\ca L_{21}e^{-iG_\gc}\ca L_{21}^\dag\bPsi)(m)
=
g_\gc(m)U_{21}(m)U_{21}^\dag(m-4\pi\gc)
|\bPsi(m-4\pi\gc)\rra .
\ee
To evaluate the product
$U_{21}(m)U_{21}^\dag(m-4\pi\gc)$, consider first the product of the neutral Weyl
operators appearing in it.
Since $h$ is real, it follows that
\be
\omega_0(hm_1,hm_2)=0
\ee
for any $m_1,m_2\in\ca E$, and hence for all
$m_1,m_2\in\wt{\ca E}$ by continuity.
Therefore, the Weyl relation
\eqref{GsectionNeutralWeylRel} gives
\be
W^0_{hm/4\pi}
W^0_{-h(m-4\pi\gc)/4\pi}
=W^0_{h\gc} .
\ee
In particular, the memory dependence of the neutral
Weyl operators disappears from this product.
On the other hand, the scalar phases in the product
$U_{21}(m)U_{21}^\dag(m-4\pi\gc)$ do not cancel.
Rather, using that
\be
\norm{m}_S^2-\norm{m-4\pi\gc}_S^2
=8\pi(m|\gc)_S-16\pi^2\norm{\gc}_S^2 ,
\ee
we find
\be
\exp\left[
-\frac{i\lambda_{21}}{8\pi}
\left(\norm{m}_S^2-\norm{m-4\pi\gc}_S^2\right)
\right]
=
e^{-i\lambda_{21}(m|\gc)_S
   +2\pi i\lambda_{21}\norm{\gc}_S^2} .
\ee
Combining these results gives
\be
U_{21}(m)U_{21}^\dag(m-4\pi\gc)
=
e^{-i\lambda_{21}(m-2\pi\gc|\gc)_S}
W^0_{h\gc} .
\ee
Consequently,
\be
\ca L_{21}e^{-iG_\gc}\ca L_{21}^\dag\bPsi(m)
=
g_\gc(m)e^{-i\lambda_{21}(m-2\pi\gc|\gc)_S}
W^0_{h\gc}
|\bPsi(m-4\pi\gc)\rra .
\ee
Comparing this expression with the general action of
the Weyl operators in \eqref{WalphaPsim}, we recognize
the Weyl operator associated with the split label
\be
(h\gc;\lambda_{21}\gc,\gc) .
\ee
That is,
\be\label{GsectionGPWeylTransf}
\ca L_{21}e^{-iG_\gc}\ca L_{21}^\dag
=e^{-i(G_\gc+\Phi_{h\gc}+M_{\lambda_{21}\gc})} ,
\ee
which is precisely the desired transformation of
the Goldstone Weyl operators.

Relations \eqref{GsectionMemWeylTransf},
\eqref{GsectionNeutralWeylTransf} and
\eqref{GsectionGPWeylTransf} establish the required
action of $\ca L_{21}$ on the Weyl operators
associated with the three components of the
symplectic decomposition.
Moreover, at the differentiated level, the self-adjoint operators $\Phi_\r$, $M_\mc$ and $G_\gc$ transform under conjugation by $\ca L_{21}$ exactly as in \eqref{GsectionQuantumTransf}. In particular, for any $\a \in \ca F$, conditions \eqref{GsectionIntertwiningCond} and \eqref{GsectionGammaIntertwiningCond} are satisfied.
We have therefore constructed an explicit unitary
intertwiner between the two representations of
the proper observable algebra.
\end{proof}

\addtocontents{toc}{\protect\setcounter{tocdepth}{2}}

\newpage

\bibliographystyle{JHEPs}
\bibliography{biblio}

\providecommand{\href}[2]{#2}\begingroup\raggedright\begin{thebibliography}{10}

\bibitem{Ashtekar:1981sf}
A.~Ashtekar, {\it {Asymptotic Quantization of the Gravitational Field}},  Phys. Rev. Lett. {\bf 46} (1981) 573--576.

\bibitem{Ashtekar84book}
A.~Ashtekar, {\em Asymptotic Quantization: Based on 1984 {Naples} Lectures}.
\newblock No.~2 in Monographs and Textbooks in Physical Science -- Lecture Notes. Bibliopolis, Napoli, 1987.

\bibitem{Strominger:2014pwa}
A.~Strominger and A.~Zhiboedov, {\it {Gravitational Memory, BMS Supertranslations and Soft Theorems}},  JHEP {\bf 2016} (2016), no.~1 86 [\href{http://arXiv.org/abs/1411.5745}{{\tt 1411.5745}}].

\bibitem{Ashtekar:2018lor}
A.~Ashtekar, M.~Campiglia and A.~Laddha, {\it {Null infinity, the BMS group and infrared issues}},  Gen. Rel. Grav. {\bf 50} (2018), no.~11 140 [\href{http://arXiv.org/abs/1808.07093}{{\tt 1808.07093}}].

\bibitem{Prabhu:2022zcr}
K.~Prabhu, G.~Satishchandran and R.~M. Wald, {\it {Infrared finite scattering theory in quantum field theory and quantum gravity}},  Phys. Rev. D {\bf 106} (2022), no.~6 066005 [\href{http://arXiv.org/abs/2203.14334}{{\tt 2203.14334}}].

\bibitem{Zeldovich:1974gvh}
Y.~B. Zel'dovich and A.~G. Polnarev, {\it {Radiation of gravitational waves by a cluster of superdense stars}},  Sov. Astron. {\bf 18} (1974), no.~1 17--23.

\bibitem{Braginsky:1985vlg}
V.~B. Braginsky and L.~P. Grishchuk, {\it {Kinematic resonance and memory effect in free-mass gravitational antennas}},  Sov. Phys. JETP {\bf 62} (1985), no.~3 427--430.

\bibitem{Christodoulou:1991cr}
D.~Christodoulou, {\it {Nonlinear nature of gravitation and gravitational-wave experiments}},  Phys. Rev. Lett. {\bf 67} (1991) 1486--1489.

\bibitem{Hollands:2016oma}
S.~Hollands, A.~Ishibashi and R.~M. Wald, {\it {BMS Supertranslations and Memory in Four and Higher Dimensions}},  Class. Quant. Grav. {\bf 34} (2017), no.~15 155005 [\href{http://arXiv.org/abs/1612.03290}{{\tt 1612.03290}}].

\bibitem{Satishchandran:2019pyc}
G.~Satishchandran and R.~M. Wald, {\it {Asymptotic behavior of massless fields and the memory effect}},  Phys. Rev. D {\bf 99} (2019), no.~8 084007 [\href{http://arXiv.org/abs/1901.05942}{{\tt 1901.05942}}].

\bibitem{Favata2009}
M.~Favata, {\it Nonlinear gravitational-wave memory from binary black hole mergers},  Astrophys. J. Lett. {\bf 696} (2009) L159--L162 [\href{http://arXiv.org/abs/0902.3660}{{\tt 0902.3660}}].

\bibitem{Favata2011}
M.~Favata, {\it The gravitational-wave memory from eccentric binaries},  Phys. Rev. D {\bf 84} (2011), no.~12 124013 [\href{http://arXiv.org/abs/1108.3121}{{\tt 1108.3121}}].

\bibitem{StrocchiWightman1974}
F.~Strocchi and A.~S. Wightman, {\it Proof of the charge superselection rule in local relativistic quantum field theory},  J. Math. Phys. {\bf 15} (1974), no.~12 2198--2224. Erratum, J. Math. Phys. \textbf{17} (1976) 1930--1931.

\bibitem{WickWightmanWigner1952}
G.~C. Wick, A.~S. Wightman and E.~P. Wigner, {\it The intrinsic parity of elementary particles},  Phys. Rev. {\bf 88} (1952) 101--105.

\bibitem{Giulini2009}
D.~Giulini, {\it Superselection rules},  in {\em Compendium of Quantum Physics} (D.~Greenberger, K.~Hentschel and F.~Weinert, eds.), pp.~771--779.
\newblock Springer, Berlin, Heidelberg, 2009.
\newblock \href{http://arXiv.org/abs/0710.1516}{{\tt 0710.1516}}.

\bibitem{Ashtekar:1981hw}
A.~Ashtekar, {\it {Radiative Degrees of Freedom of the Gravitational Field in Exact General Relativity}},  J. Math. Phys. {\bf 22} (1981) 2885--2895.

\bibitem{Ashtekar:1981bq}
A.~Ashtekar and M.~Streubel, {\it {Symplectic Geometry of Radiative Modes and Conserved Quantities at Null Infinity}},  Proc. Roy. Soc. Lond. A {\bf 376} (1981) 585--607.

\bibitem{silva2026algebra}
R.~Andrade~e Silva and S.~Speziale, {\it An algebra of proper observables at null infinity: {Dirac} brackets, memory and {Goldstone} probes},  JHEP {\bf 2026} (2026), no.~11 66 [\href{http://arXiv.org/abs/2605.13804}{{\tt 2605.13804}}].

\bibitem{Isham1984}
C.~J. Isham, {\it Topological and global aspects of quantum theory},  in {\em Relativity, Groups and Topology {II}} (B.~S. DeWitt and R.~Stora, eds.), pp.~1059--1290.
\newblock North-Holland, Amsterdam, 1984.

\bibitem{Isham1989}
C.~J. Isham, {\it Canonical groups and the quantization of general relativity},  Nucl. Phys. B Proc. Suppl. {\bf 6} (1989) 349--356.

\bibitem{NeebSahlmannThiemann2014}
K.-H. Neeb, H.~Sahlmann and T.~Thiemann, {\it Weak {Poisson} structures on infinite dimensional manifolds and {Hamiltonian} actions},  in {\em Lie Theory and Its Applications in Physics} (V.~Dobrev, ed.), vol.~111 of {\em Springer Proceedings in Mathematics \& Statistics}, pp.~105--135.
\newblock Springer, Tokyo, 2014.
\newblock \href{http://arXiv.org/abs/1402.6818}{{\tt 1402.6818}}.

\bibitem{He:2014laa}
T.~He, V.~Lysov, P.~Mitra and A.~Strominger, {\it {BMS supertranslations and Weinberg's soft graviton theorem}},  JHEP {\bf 2015} (2015), no.~5 151 [\href{http://arXiv.org/abs/1401.7026}{{\tt 1401.7026}}].

\bibitem{AlessioArzano2019}
F.~Alessio and M.~Arzano, {\it Note on the symplectic structure of asymptotically flat gravity and {BMS} symmetries},  Phys. Rev. D {\bf 100} (2019), no.~4 044028 [\href{http://arXiv.org/abs/1906.05036}{{\tt 1906.05036}}].

\bibitem{Campiglia:2021bap}
M.~Campiglia and A.~Laddha, {\it {BMS Algebra, Double Soft Theorems, and All That}},  2021.

\bibitem{FlanaganShehzad2023}
{\'E}.~{\'E}. Flanagan and I.~Shehzad, {\it The classical dynamics of gauge theories in the deep infrared},  JHEP {\bf 2023} (2023), no.~5 185 [\href{http://arXiv.org/abs/2210.11585}{{\tt 2210.11585}}].

\bibitem{ChenMyersRaclariu2025}
H.~Z. Chen, R.~C. Myers and A.-M. Raclariu, {\it Entanglement, soft modes, and celestial {CFT}},  JHEP {\bf 2025} (2025), no.~4 74 [\href{http://arXiv.org/abs/2403.13913}{{\tt 2403.13913}}].

\bibitem{AraujoRegadoEtAl2025}
G.~Araujo-Regado, P.~A. H{\"o}hn, F.~Sartini and B.~Tomova, {\it Soft edges: the many links between soft and edge modes},  JHEP {\bf 2025} (2025), no.~7 180 [\href{http://arXiv.org/abs/2412.14548}{{\tt 2412.14548}}].

\bibitem{Chandrasekaran:2023vzb}
V.~Chandrasekaran and E.~E. Flanagan, {\it {Horizon phase spaces in general relativity}},  JHEP {\bf 07} (2024) 017 [\href{http://arXiv.org/abs/2309.03871}{{\tt 2309.03871}}].

\bibitem{Prabhu:2024zwl}
K.~Prabhu and G.~Satishchandran, {\it {Infrared finite scattering theory: scattering states and representations of the BMS group}},  JHEP {\bf 2024} (2024), no.~8 55 [\href{http://arXiv.org/abs/2402.00102}{{\tt 2402.00102}}].

\bibitem{Ashtekar:2014zsa}
A.~Ashtekar, {\it {Geometry and Physics of Null Infinity}},  Surv. Differ. Geom. {\bf 20} (2015), no.~1 99--122 [\href{http://arXiv.org/abs/1409.1800}{{\tt 1409.1800}}].

\bibitem{BekaertDonnayHerfray2025}
X.~Bekaert, L.~Donnay and Y.~Herfray, {\it {Bondi-Metzner-Sachs} particles},  Phys. Rev. Lett. {\bf 135} (2025), no.~13 131602 [\href{http://arXiv.org/abs/2412.06002}{{\tt 2412.06002}}].

\bibitem{Laddha:2020kvp}
A.~Laddha, S.~G. Prabhu, S.~Raju and P.~Shrivastava, {\it {The Holographic Nature of Null Infinity}},  SciPost Phys. {\bf 10} (2021), no.~2 041 [\href{http://arXiv.org/abs/2002.02448}{{\tt 2002.02448}}].

\bibitem{Donnay:2018neh}
L.~Donnay, A.~Puhm and A.~Strominger, {\it {Conformally Soft Photons and Gravitons}},  JHEP {\bf 2019} (2019), no.~1 184 [\href{http://arXiv.org/abs/1810.05219}{{\tt 1810.05219}}].

\bibitem{Himwich:2020rro}
E.~Himwich, S.~A. Narayanan, M.~Pate, N.~Paul and A.~Strominger, {\it {The Soft $\mathcal{S}$-Matrix in Gravity}},  JHEP {\bf 2020} (2020), no.~9 129 [\href{http://arXiv.org/abs/2005.13433}{{\tt 2005.13433}}].

\bibitem{Freidel:2022skz}
L.~Freidel, D.~Pranzetti and A.-M. Raclariu, {\it {A discrete basis for celestial holography}},  JHEP {\bf 2024} (2024), no.~2 176 [\href{http://arXiv.org/abs/2212.12469}{{\tt 2212.12469}}].

\bibitem{Donnay:2026urd}
L.~Donnay and Y.~Herfray, {\it {Infrared physics of QED and gravity from representation theory}},  JHEP {\bf 2026} (2026), no.~11 84 [\href{http://arXiv.org/abs/2603.06297}{{\tt 2603.06297}}].

\bibitem{Strominger:2013jfa}
A.~Strominger, {\it {On BMS Invariance of Gravitational Scattering}},  JHEP {\bf 2014} (2014), no.~7 152 [\href{http://arXiv.org/abs/1312.2229}{{\tt 1312.2229}}].

\bibitem{Weinberg:1965nx}
S.~Weinberg, {\it {Infrared photons and gravitons}},  Phys. Rev. {\bf 140} (1965) B516--B524.

\bibitem{Prabhu:2024lmg}
K.~Prabhu and G.~Satishchandran, {\it {Infrared finite scattering theory: Amplitudes and soft theorems}},  Phys. Rev. D {\bf 110} (2024), no.~8 085022 [\href{http://arXiv.org/abs/2402.18637}{{\tt 2402.18637}}].

\bibitem{Bieri:2013hqa}
L.~Bieri and D.~Garfinkle, {\it {An electromagnetic analogue of gravitational wave memory}},  Class. Quant. Grav. {\bf 30} (2013) 195009 [\href{http://arXiv.org/abs/1307.5098}{{\tt 1307.5098}}].

\bibitem{KulishFaddeev1970}
P.~P. Kulish and L.~D. Faddeev, {\it Asymptotic conditions and infrared divergences in quantum electrodynamics},  Theor. Math. Phys. {\bf 4} (1970) 745--757.

\bibitem{Chung1965}
V.~Chung, {\it Infrared divergence in quantum electrodynamics},  Phys. Rev. {\bf 140} (1965) B1110--B1122.

\bibitem{Kapec:2017tkm}
D.~Kapec, M.~Perry, A.-M. Raclariu and A.~Strominger, {\it {Infrared divergences in QED revisited}},  Phys. Rev. D {\bf 96} (2017), no.~8 085002 [\href{http://arXiv.org/abs/1705.04311}{{\tt 1705.04311}}].

\bibitem{HiraiSugishita2021}
H.~Hirai and S.~Sugishita, {\it {IR} finite {S}-matrix by gauge invariant dressed states},  JHEP {\bf 2021} (2021), no.~2 25 [\href{http://arXiv.org/abs/2009.11716}{{\tt 2009.11716}}].

\bibitem{HiraiSugishita2023}
H.~Hirai and S.~Sugishita, {\it Dress code for infrared safe scattering in {QED}},  PTEP {\bf 2023} (2023), no.~5 053B04 [\href{http://arXiv.org/abs/2209.00608}{{\tt 2209.00608}}].

\bibitem{OertelMoultPasterski2026}
B.~Oertel, I.~Moult and S.~Pasterski, {\it Asymptotic charges as detectors and the memory effect in massive {QED} and perturbative quantum gravity},  2026.

\bibitem{GonzoEtAl2021}
R.~Gonzo, T.~Mc~Loughlin, A.~Spiering and D.~Medrano, {\it Asymptotic charges and coherent states in {QCD}},  Phys. Rev. D {\bf 104} (2021), no.~2 025019 [\href{http://arXiv.org/abs/1906.11763}{{\tt 1906.11763}}].

\bibitem{WareSaotomeAkhoury2013}
J.~Ware, R.~Saotome and R.~Akhoury, {\it Construction of an asymptotic {S} matrix for perturbative quantum gravity},  JHEP {\bf 2013} (2013), no.~10 159 [\href{http://arXiv.org/abs/1308.6285}{{\tt 1308.6285}}].

\bibitem{Choi:2017bna}
S.~Choi, U.~Kol and R.~Akhoury, {\it {Asymptotic Dynamics in Perturbative Quantum Gravity and BMS Supertranslations}},  JHEP {\bf 2018} (2018), no.~1 142 [\href{http://arXiv.org/abs/1708.05717}{{\tt 1708.05717}}].

\bibitem{Ashtekar:1980yw}
A.~Ashtekar and A.~Magnon-Ashtekar, {\it {A Geometrical Approach To External Potential Problems In Quantum Field Theory}},  Gen. Rel. Grav. {\bf 12} (1980) 205--223.

\bibitem{Derezinski2006}
J.~Derezi{\'n}ski, {\it Introduction to representations of the canonical commutation and anticommutation relations},  in {\em Large Coulomb Systems} (J.~Derezi{\'n}ski and H.~Siedentop, eds.), vol.~695 of {\em Lecture Notes in Physics}, pp.~63--143.
\newblock Springer, Berlin, Heidelberg, 2006.
\newblock \href{http://arXiv.org/abs/math-ph/0511030}{{\tt math-ph/0511030}}.

\bibitem{Herdegen1998}
A.~Herdegen, {\it Semidirect product of {CCR} and {CAR} algebras and asymptotic states in quantum electrodynamics},  J. Math. Phys. {\bf 39} (1998) 1788--1817 [\href{http://arXiv.org/abs/hep-th/9711066}{{\tt hep-th/9711066}}].

\bibitem{Herdegen2025}
A.~Herdegen, {\it Undressing the electron},  Ann. Henri Poincar{\'e} {\bf 26} (2025) 1443--1476 [\href{http://arXiv.org/abs/2310.20560}{{\tt 2310.20560}}].

\bibitem{DerezinskiMeissner2006}
J.~Derezi{\'n}ski and K.~A. Meissner, {\it Quantum massless field in 1+1 dimensions},  in {\em Mathematical Physics of Quantum Mechanics} (J.~Asch and A.~Joye, eds.), vol.~690 of {\em Lecture Notes in Physics}, pp.~107--127.
\newblock Springer, Berlin, Heidelberg, 2006.
\newblock \href{http://arXiv.org/abs/math-ph/0408057}{{\tt math-ph/0408057}}.

\bibitem{Fredenhagen2026}
S.~Fredenhagen, S.~Prohazka and R.~Tiefenbacher, {\it {Carrollian} quantum states and flat space holography},  JHEP {\bf 2026} (2026), no.~11 18 [\href{http://arXiv.org/abs/2604.22745}{{\tt 2604.22745}}].

\bibitem{AndradeNullInfinityII}
R.~Andrade~e Silva. \emph{Quantization of gravitational modes at null infinity---Part II: BMS symmetries and ultraviolet regularity}.
\newblock In preparation.

\bibitem{BMS}
H.~Bondi, M.~G.~J. van~der Burg and A.~W.~K. Metzner, {\it {Gravitational waves in general relativity. VII. Waves from axi-symmetric isolated systems}},  Proc. Roy. Soc. Lond. A {\bf 269} (1962) 21--52.

\bibitem{Sachs:1962wk}
R.~K. Sachs, {\it {Gravitational waves in general relativity. VIII. Waves in asymptotically flat space-time}},  Proc. Roy. Soc. Lond. A {\bf 270} (1962) 103--126.

\bibitem{Sachs:1962zza}
R.~Sachs, {\it {Asymptotic symmetries in gravitational theory}},  Phys. Rev. {\bf 128} (1962) 2851--2864.

\bibitem{Madler:2016xju}
T.~M\"adler and J.~Winicour, {\it {Bondi-Sachs Formalism}},  Scholarpedia {\bf 11} (2016) 33528 [\href{http://arXiv.org/abs/1609.01731}{{\tt 1609.01731}}].

\bibitem{Newman:1966ub}
E.~T. Newman and R.~Penrose, {\it {Note on the Bondi-Metzner-Sachs group}},  J. Math. Phys. {\bf 7} (1966) 863--870.

\bibitem{Freidel:2021dfs}
L.~Freidel, D.~Pranzetti and A.-M. Raclariu, {\it {Sub-subleading soft graviton theorem from asymptotic Einstein\textquoteright{}s equations}},  JHEP {\bf 05} (2022) 186 [\href{http://arXiv.org/abs/2111.15607}{{\tt 2111.15607}}].

\bibitem{GoldbergEtAl1967}
J.~N. Goldberg, A.~J. Macfarlane, E.~T. Newman, F.~Rohrlich and E.~C.~G. Sudarshan, {\it Spin-{$s$} spherical harmonics and {$\eth$}},  J. Math. Phys. {\bf 8} (1967), no.~11 2155--2161.

\bibitem{Winicour:2014ska}
J.~Winicour, {\it {Global aspects of radiation memory}},  Class. Quant. Grav. {\bf 31} (2014) 205003 [\href{http://arXiv.org/abs/1407.0259}{{\tt 1407.0259}}].

\bibitem{Groenewold1946}
H.~J. Groenewold, {\it On the principles of elementary quantum mechanics},  Physica {\bf 12} (1946), no.~7 405--460.

\bibitem{VanHove1951}
L.~Van~Hove, {\it Sur certaines repr{\'e}sentations unitaires d'un groupe infini de transformations},  M{\'e}moires de la Classe des Sciences, Acad{\'e}mie royale de Belgique {\bf 26} (1951), no.~6 1--102.

\bibitem{Gotay1999}
M.~J. Gotay, {\it On the {Groenewold-Van Hove} problem for {$\mathbb{R}^{2n}$}},  J. Math. Phys. {\bf 40} (1999), no.~4 2107--2116 [\href{http://arXiv.org/abs/math-ph/9809015}{{\tt math-ph/9809015}}].

\bibitem{ReedSimon1980}
M.~Reed and B.~Simon, {\em Methods of Modern Mathematical Physics}, vol.~1: Functional Analysis.
\newblock Academic Press, revised and enlarged~ed., 1980.

\bibitem{e2023quantization}
R.~Andrade~e Silva, {\it Quantization of causal diamonds in (2+ 1)-dimensional gravity—part ii: Group-theoretic quantization},  arXiv preprint arXiv:2310.03100 (2023).

\bibitem{Moretti2008}
V.~Moretti, {\it Quantum out-states holographically induced by asymptotic flatness: Invariance under spacetime symmetries, energy positivity and {Hadamard} property},  Commun. Math. Phys. {\bf 279} (2008) 31--75 [\href{http://arXiv.org/abs/gr-qc/0610143}{{\tt gr-qc/0610143}}].

\bibitem{BeniniDappiaggiMurro2014}
M.~Benini, C.~Dappiaggi and S.~Murro, {\it Radiative observables for linearized gravity on asymptotically flat spacetimes and their boundary induced states},  J. Math. Phys. {\bf 55} (2014), no.~8 082301 [\href{http://arXiv.org/abs/1404.4551}{{\tt 1404.4551}}].

\bibitem{GerardWrochna2016}
C.~G{\'e}rard and M.~Wrochna, {\it Construction of {Hadamard} states by characteristic {Cauchy} problem},  Anal. PDE {\bf 9} (2016), no.~1 111--149 [\href{http://arXiv.org/abs/1409.6691}{{\tt 1409.6691}}].

\bibitem{Wightman1956}
A.~S. Wightman, {\it Quantum field theory in terms of vacuum expectation values},  Phys. Rev. {\bf 101} (1956), no.~2 860--866.

\bibitem{KhavkineMoretti2015}
I.~Khavkine and V.~Moretti, {\it Algebraic {QFT} in curved spacetime and quasifree {Hadamard} states: An introduction},  in {\em Advances in Algebraic Quantum Field Theory} (R.~Brunetti, C.~Dappiaggi, K.~Fredenhagen and J.~Yngvason, eds.), Mathematical Physics Studies, pp.~191--251.
\newblock Springer, Cham, 2015.
\newblock \href{http://arXiv.org/abs/1412.5945}{{\tt 1412.5945}}.

\bibitem{Bousso:2017dny}
R.~Bousso and M.~Porrati, {\it {Soft Hair as a Soft Wig}},  Class. Quant. Grav. {\bf 34} (2017), no.~20 204001 [\href{http://arXiv.org/abs/1706.00436}{{\tt 1706.00436}}].

\bibitem{Kay1979}
B.~S. Kay, {\it A uniqueness result in the {Segal-Weinless} approach to linear {Bose} fields},  J. Math. Phys. {\bf 20} (1979), no.~8 1712--1713.

\bibitem{Moretti2006}
V.~Moretti, {\it Uniqueness theorem for {BMS}-invariant states of scalar {QFT} on the null boundary of asymptotically flat spacetimes and bulk-boundary observable algebra correspondence},  Commun. Math. Phys. {\bf 268} (2006) 727--756 [\href{http://arXiv.org/abs/gr-qc/0512049}{{\tt gr-qc/0512049}}].

\bibitem{King2009}
F.~W. King, {\em Hilbert Transforms}, vol.~1.
\newblock Cambridge University Press, 2009.

\bibitem{Hormander2003}
L.~H{\"o}rmander, {\em The Analysis of Linear Partial Differential Operators {I}: Distribution Theory and {Fourier} Analysis}.
\newblock Classics in Mathematics. Springer, Berlin, Heidelberg, 2nd~ed., 2003.

\bibitem{LorincziHiroshimaBetz2011}
J.~L{\H{o}}rinczi, F.~Hiroshima and V.~Betz, {\em {Feynman-Kac}-Type Theorems and {Gibbs} Measures on Path Space: With Applications to Rigorous Quantum Field Theory}, vol.~34 of {\em De Gruyter Studies in Mathematics}.
\newblock De Gruyter, Berlin, Boston, 2011.

\bibitem{DaPrato2006}
G.~Da~Prato, {\em An Introduction to Infinite-Dimensional Analysis}.
\newblock Universitext. Springer, Berlin, Heidelberg, 2006.

\bibitem{Fernique1970}
X.~Fernique, {\it Int{\'e}grabilit{\'e} des vecteurs gaussiens},  C. R. Acad. Sci. Paris S{\'e}r. A-B {\bf 270} (1970) A1698--A1699.

\bibitem{HuntSauerYorke1992}
B.~R. Hunt, T.~Sauer and J.~A. Yorke, {\it Prevalence: A translation-invariant ``almost every'' on infinite-dimensional spaces},  Bull. Amer. Math. Soc. (N.S.) {\bf 27} (1992), no.~2 217--238 [\href{http://arXiv.org/abs/math/9210220}{{\tt math/9210220}}].

\bibitem{Rudin1987}
W.~Rudin, {\em Real and Complex Analysis}.
\newblock McGraw-Hill, 3~ed., 1987.

\bibitem{Shale1962}
D.~Shale, {\it Linear symmetries of free boson fields},  Transactions of the American Mathematical Society {\bf 103} (1962), no.~1 149--167.

\bibitem{Derezinski2017}
J.~Derezi{\'n}ski, {\it Bosonic quadratic {Hamiltonians}},  J. Math. Phys. {\bf 58} (2017), no.~12 121101 [\href{http://arXiv.org/abs/1608.03289}{{\tt 1608.03289}}].

\bibitem{ArakiYamagami1982}
H.~Araki and S.~Yamagami, {\it On quasi-equivalence of quasifree states of the canonical commutation relations},  Publ. Res. Inst. Math. Sci. {\bf 18} (1982), no.~2 283--338.

\bibitem{HerrmannEtAl2026}
E.~Herrmann, I.~Moult, B.~Oertel, J.~Parra-Martinez and B.~Sahoo, {\it Gravitational memory correlators and {BMS} symmetry},  2026.

\bibitem{MonteverdiWinstanley2024}
A.~Monteverdi and E.~Winstanley, {\it Some addition theorems for spin-weighted spherical harmonics},  Universe {\bf 10} (2024), no.~12 461 [\href{http://arXiv.org/abs/2410.23201}{{\tt 2410.23201}}].

\bibitem{BahnsFredenhagenRejzner2021}
D.~Bahns, K.~Fredenhagen and K.~Rejzner, {\it Local nets of {von Neumann} algebras in the {Sine-Gordon} model},  Commun. Math. Phys. {\bf 383} (2021) 1--33 [\href{http://arXiv.org/abs/1712.02844}{{\tt 1712.02844}}].

\bibitem{Pasterski:2015zua}
S.~Pasterski, {\it {Asymptotic Symmetries and Electromagnetic Memory}},  JHEP {\bf 09} (2017) 154 [\href{http://arXiv.org/abs/1505.00716}{{\tt 1505.00716}}].

\end{thebibliography}\endgroup
%

\end{document}